\documentclass{article} 
\usepackage{iclr2027_conference,times}

\usepackage{amsmath,amsfonts,bm}

\def\eqref#1{equation~\ref{#1}}

\def\1{\bm{1}}

\DeclareMathAlphabet{\mathsfit}{\encodingdefault}{\sfdefault}{m}{sl}
\SetMathAlphabet{\mathsfit}{bold}{\encodingdefault}{\sfdefault}{bx}{n}

\usepackage{amssymb}
\usepackage{amsthm}
\usepackage{bbm}
\usepackage{caption}
\usepackage{graphicx}
\usepackage{subcaption}
\usepackage{algorithm}
\usepackage{algpseudocode}
\usepackage{hyperref}
\usepackage{url}
\newcommand{\bx}{{\mathbf x}}
\newcommand{\bs}{{\mathbf s}}

\newcommand{\bS}{{\mathbf S}}
\newcommand{\bX}{{\mathbf X}}
\newcommand{\bZ}{{\mathbf Z}}

\newcommand{\eE}{\mathbb{E}}
\newcommand{\eP}{\mathbb{P}}

\newcommand{\cI}{\mathcal{I}}

\newcommand{\cR}{\mathcal{R}}
\newcommand{\cD}{\mathcal{D}}

\newcommand{\indep}{\perp\!\!\!\perp}

\def\T{{\mathrm{\scriptscriptstyle T}}}

\newtheorem{theorem}{Theorem}
\newtheorem{lemma}{Lemma}
\newtheorem{corollary}{Corollary}
\newtheorem{proposition}{Proposition}
\newtheorem{remark}{Remark}
\newtheorem{condition}{Condition}
\newtheorem{assumption}{Assumption}
\theoremstyle{definition}
\newtheorem{example}{Example}

\title{Designing experimental selection correction with multiple secondary outcomes}

\author{Chen Chen\footnotemark[2] \\
Department of Foreign Languages and Literatures\\
Tsinghua University \\
\texttt{cchen23@mails.tsinghua.edu.cn} \\
\And
Zihan Wang\thanks{Corresponding author.}\hspace{0.5em}\thanks{Equal contribution.} \\
Department of ISOM\\
Hong Kong University of Science and Technology \\
\texttt{wangzihan@ust.hk}
\And
Xinghao Qiao \\
Faculty of Business and Economics\\
The University of Hong Kong \\
\texttt{xinghaoq@hku.hk}
\And
Dong Li \\
Department of Statistics and Data Science\\
Tsinghua University \\
\texttt{malidong@tsinghua.edu.cn}
}

\iclrfinalcopy 
\begin{document}

\maketitle

\begin{abstract}
Researchers increasingly have access to observational data containing primary and multiple secondary outcomes, together with randomized experiments in which only secondary outcomes are measured. Experimental selection correction (ESC) leverages experimental evidence to correct selection bias in observational estimation of the primary average treatment effect (ATE). Existing ESC methods, however, typically treat the set of measured secondary outcomes and the treatment-assignment rule as fixed, resulting in potential efficiency loss. We address this limitation by developing a novel experimental design framework that jointly optimizes secondary-outcome selection and treatment assignment under resource constraints, accounting for the tradeoff between the informativeness and measurement costs of secondary outcomes. We characterize the oracle design that minimizes the semiparametric efficiency bound for estimation of the ATE. To learn the design, we propose \textsc{EfficientESC}, a two-stage procedure that uses observational data and a randomized pilot to determine the design for the main experiment. We further extend the procedure to reuse the pilot sample in the final ATE estimation to improve its finite-sample efficiency. We show that the learned design converges to the oracle design, and the proposed ATE estimators are asymptotically normal and attain the minimized semiparametric efficiency bound. Extensive simulations demonstrate the efficiency gains over competing methods in finite samples.
\end{abstract}

\section{Introduction}
\label{sec:intro}
In causal inference, researchers increasingly have access to both observational datasets and randomized experiments. Large observational datasets often contain information on treatment assignments and primary outcomes of interest, but nonrandom treatment assignment can introduce selection bias into estimates of causal effects. Randomized experiments can avoid this bias \citep{rubin1980comment}, yet the primary outcomes of interest may take years to materialize, be expensive to collect, or become unavailable through attrition \citep{hogan2004handling,shi2024surrogates}. Here is a motivating example.

\begin{example}[Class size on test scores and high-school graduation]
\label{ex:class-size}
The application study in \citet{athey2025experimental} combines data from the randomized Tennessee Project STAR experiment \citep{krueger1999experimental} with observational administrative records from New York City public schools. The treatment is assignment to a small class versus a regular class, and the primary outcome is high-school graduation. Both datasets contain multiple post-treatment test scores, which provide a natural set of candidate secondary outcomes \citep[see,][]{biasi2025works}. Pre-treatment covariates include gender, race, and school-level characteristics. This setting motivates the practical need to jointly determine which secondary outcomes to measure and how to allocate treatment under limited resources.
\end{example}

Experimental Selection Correction \citep[ESC,][]{athey2025experimental} uses experimental information on secondary outcomes to correct observational selection bias under latent unconfoundedness. Related work characterizes semiparametric efficiency bounds and constructs efficient estimators \citep{chen2023semiparametric}, while alternative identification strategies exploit sequential short-term outcomes to accommodate persistent unmeasured confounding \citep{imbens2025longterm}. These studies focus on identification and estimation with given secondary outcomes and fixed experimental treatment assignment, without addressing which secondary outcomes to measure or how to assign treatment. Recently, \citet{epanomeritakis2025learning} jointly choose which experiments to conduct, and how to allocate samples using a minimax proportional-regret criterion. This criterion balances estimation variance against unknown bias in the observational sample. However, their work does not aim to minimize the variance of the treatment effect estimator, as is standard in the classical response-adaptive design literature \citep[e.g.,][]{hahn2011adaptive,hu2006theory,zhang2007asymptotic}, and therefore does not attain semiparametric efficiency.

To fill this gap, our objective is instead to jointly select the secondary-outcome set and treatment-assignment rule to minimize the semiparametric efficiency bound of the ATE estimator under a budget constraint. The two design choices are intrinsically coupled through their effects on statistical efficiency. In particular, secondary-outcome selection entails a cost-efficiency tradeoff, where collecting a richer set of secondary outcomes can reduce estimation variance but incurs higher costs, thereby reducing the number of units that can be recruited under a fixed budget. Meanwhile, the treatment-assignment rule directly affects the information contributed by each treatment arm. To achieve this objective, we propose a novel experimental design method, termed \textsc{EfficientESC}, that bridges observational causal inference and adaptive experimental design. 

The main contributions of this paper are as follows.
\textit{First}, we develop a novel experimental design framework for jointly optimizing secondary-outcome selection and treatment assignment under an expected-budget constraint. We characterize the oracle design by minimizing the semiparametric efficiency bound of the ATE estimator over both design choices.

\textit{Second}, we propose a two-stage adaptive experiment that learns the oracle design from observational data and a randomized pilot. We further develop two ATE estimators that combine observational and experimental data for efficient experimental selection correction, with one additionally incorporating the pilot sample to improve finite-sample efficiency.

\textit{Third}, we establish theoretical guarantees for the proposed methods. 
We show that \textsc{EfficientESC} asymptotically recovers the oracle design, and the proposed estimators are asymptotically normal and attain the minimized semiparametric efficiency bound, enabling asymptotically valid inference.

\noindent\textit{Notation.}
We write \([K]=\{1,\ldots,K\}\). For real numbers \(a,b\), let \(a\vee b=\max\{a,b\}\) and \(a\wedge b=\min\{a,b\}\). Let \(\mathbbm 1\{\cdot\}\) denote the indicator function. For a finite set \(I\), \(|I|\) denotes its cardinality. \(\lfloor \cdot\rfloor\) denotes the floor function. For a probability distribution \(P\) and a measurable function \(f\), write \(\|f\|_{P,q}=\{\eE_P(|f|^q)\}^{1/q}\) and \(L_q(P)=\{f:\|f\|_{P,q}<\infty\}\) for \(q\ge1\), and \(\|f\|_\infty=\sup_x|f(x)|\). \(P\text{-a.s.}\) means almost surely under \(P\). \(P\ll Q\) means that \(P\) is absolutely continuous with respect to \(Q\). \(U\indep V\) means that $U$ and $V$ are independent. We use \(\to_p\) and \(\to_d\) for convergence in probability and in distribution, respectively. For a positive deterministic sequence \(a_n\), \(X_n=o_p(a_n)\) means that \(X_n/a_n\) converges to zero in probability, and \(X_n=O_p(a_n)\) means that \(X_n/a_n\) is bounded in probability. For positive sequences \(a_n,b_n\), \(a_n\asymp b_n\) means that their ratio is bounded above and bounded away from zero.

\section{Related work}
\label{sec:related work}

\noindent\textbf{Combining experimental and observational data}.
The surrogate index \citep{athey2026surrogate} uses secondary outcomes to predict the primary outcome and estimates the experimental effect on that prediction. ESC instead uses experimental information to correct selection bias in observational estimates \citep{athey2025experimental}. Semiparametric theory characterizes efficiency bounds and provides efficient estimators for combining these data \citep{chen2023semiparametric}. Alternative identification strategies exploit the sequential structure of multiple secondary outcomes \citep{imbens2025longterm}, equiconfounding or proxy restrictions \citep{ghassami2022combining}, and historical experiments with imperfect surrogates \citep{bibaut2023longterm}. A related but distinct setting concerns primary outcomes that are only partially observed. Here, surrogate outcomes can improve estimation of average treatment effects \citep{kallus2025surrogates} and continuous treatment effects
\citep{zeng2024continuous}. For a broader review of methods combining randomized and observational evidence, see \citet{colnet2024review}.

\noindent\textbf{Adaptive experimental design}.
Adaptive experiments improve estimation efficiency through treatment assignment, recruitment, or both \citep[e.g.,][]{hahn2011adaptive,addanki2022sample}. For sequential experiments, related work on Neyman allocation and adaptive designs establishes regret guarantees \citep{dai2023clip,neopane2025logarithmic,neopane2025optimistic,noarov2025stronger}. Other work develops efficient estimation and valid inference under adaptive treatment sampling \citep{cook2024semiparametric} or improves efficiency through adaptive instrument assignment under noncompliance \citep{oprescu2025efficient}. Recent studies leverage surrogates in adaptive experiments for response-adaptive randomization with delayed outcomes \citep{shi2024surrogates}, efficient treatment allocation and inference \citep{fan2025sloaci}, and online evaluation of surrogate-guided designs \citep{zhang2026online}.

\noindent\textbf{Feature selection and acquisition}.
Feature selection identifies informative variables for prediction \citep{yamada2020feature,yoon2019invase,blumberg2024experimental}, while active acquisition chooses which variables to observe based on available measurements \citep{ma2019eddi,li2021active,covert2023learning,valancius2024acquisition}.
In our setting, the selected variables are post-treatment outcomes used for causal identification and estimation, and the criterion is treatment-effect estimation variance rather than predictive accuracy.

\section{The oracle problem}
\label{sec:ora}
\subsection{Problem setup}
\label{sec:problem_setup}

For each unit \(i\), let \(G_i\in\{O,E\}\) indicate the sample from
which the unit is drawn, with \(G_i=O\) for the observational sample
and \(G_i=E\) for the experimental sample. Let \(W_i\in\{0,1\}\) denote the treatment indicator, with \(W_i=1\) for treatment and \(W_i=0\) for control, and let
\(\bX_i\in\mathbb R^p\) denote pre-treatment covariates. For \(w\in\{0,1\}\), let  \(Y_i(w)\) denote the potential primary outcome and \(\bS_i(w)= \bigl(S_{1,i}(w),\ldots,S_{K,i}(w)\bigr)^{\T}\) denote the vector of potential secondary outcomes. The observed outcomes satisfy \(Y_i=Y_i(W_i)\) and
\(\bS_i=(S_{1,i},\ldots,S_{K,i})^{\T}=\bS_i(W_i)\).

Let \(\mathcal I_O\), \(\mathcal I_P\), and \(\mathcal I_M\) denote the disjoint index sets for the samples, with sample sizes \(n=|\mathcal I_O|\), \(n_P=|\mathcal I_P|\), and \(n_M=|\mathcal I_M|\), respectively, where \(n_P\) and \(n_M\) are determined by the budget in Section~\ref{subsec:budget}. 
We assume that the full data satisfy \((Y_i(0),Y_i(1),W_i,\bX_i,\bS_i(0),\bS_i(1),G_i)\sim P_*,\) where the observational data \(\mathcal D_O=\{(Y_i,W_i,\bX_i,\bS_i)\}_{i\in\mathcal I_O}\) consists of i.i.d. observations  from \(P_O\), whose covariate marginal is denoted by \(P_O^X\). Our target is the primary ATE in the observational population, defined as
\[
\tau=\eE_{P_*}\{Y_i(1)-Y_i(0)\mid G_i=O\}.
\]
For \(A\subseteq[K]\), let \(\bS_{i,A}(w)\) and \(\bS_{i,A}\)
denote the subvectors corresponding to \(A\). We consider a prespecified finite collection \(\mathcal A\) of candidate secondary-outcome sets and assume that their union, \(A_P:=\bigcup_{A\in\mathcal A}A\), also belongs to \(\mathcal A\). For each \(A\in\mathcal A\), let 
\[\varrho_A(\bx)=\eP(W_i=1\mid \bX_i=\bx,G_i=E,A)\]
denote the probability of assigning treatment to an experimental unit with covariates \(\bx\) when the secondary outcomes in \(A\) are measured. Let \(P_E^X\) denote the covariate distribution in the experimental population, and let \(\mathcal R_A\) denote a prespecified class of measurable treatment-assignment rules satisfying \(\epsilon_\varrho\le\varrho_A(\bx)\le1-\epsilon_\varrho\), \(P_E^X\)-a.s., for a fixed \(\epsilon_\varrho\in(0,1/2)\). 
We define the design choice space as \(\mathfrak D:=\{(A,\varrho_A):A\in\mathcal A,\varrho_A\in\mathcal R_A\} =\bigcup_{A\in\mathcal A}\{A\}\times\mathcal R_A .\) A candidate design is an element \((A,\varrho_A)\in \mathfrak D .\)
Write \(P_{E,A}^{\varrho_A}\) for the resulting joint distribution of
\((W_i,\bX_i,\bS_{i,A})\).
Following \citet{chen2023semiparametric,athey2025experimental}, we impose the following identification conditions.
\begin{assumption}[ESC identification conditions]
\label{ass:esc_identification}
For each \(A\in\mathcal A\) and \(w\in\{0,1\}\), we have:\\
(i) experimental unconfoundedness:
\(W_i\indep
(Y_i(w),\bS_{i,A}(w))\mid\bX_i,G_i=E\);\\
(ii) conditional external validity:
\(G_i\indep
(Y_i(w),\bS_{i,A}(w))\mid\bX_i\);\\
(iii) latent unconfoundedness:
\(W_i\indep Y_i(w)
\mid\bS_{i,A}(w),\bX_i,G_i=O\);\\
(iv) overlap and support:
\(P_O^X\ll P_E^X\) and
\(0<\eP\{W_i=w\mid\bS_{i,A}(w),\bX_i,G_i=O\}<1\),
\(P_*\)-a.s.
\end{assumption}
Appendix~\ref{app:e1-validity} examines a setting where the candidate collection also includes sets violating the latent unconfoundedness in part (iii). The results will show the robustness of our method. Moreover, the restriction \(P_O^X\ll P_E^X\) in part (iv) allows us to define the covariate density ratio \(r(\bx)=(dP_O^X/dP_E^X)(\bx)\), \(P_E^X\)-a.s.
We assume that the candidate secondary-outcome collection \(\mathcal A\) is prespecified to contain only the secondary-outcome sets for which Assumption~\ref{ass:esc_identification} is valid. For example, the candidate secondary-outcome collection may be constructed around some substantively justified secondary outcomes, with additional outcomes included to improve efficiency. If only one secondary-outcome set \(A\) satisfies the identification conditions, as in the case of a single secondary outcome, the pilot experiment introduced in Section~\ref{subsec:pbdl} below is used only to learn the optimal treatment-assignment rule within \(\mathcal R_A\). This setting is a special case of our proposed framework. 

\subsection{The efficient influence function}
\label{subsec:oee}

In this section, we present the efficient influence function of the ATE estimation for a fixed candidate design and decompose it into observational and experimental components. For each \(A\in\mathcal A\) and \(w\in\{0,1\}\), define the observational outcome regression \(\mu_{w,A}(\bs,\bx) =\eE(Y_i\mid W_i=w,\bS_{i,A}=\bs,\bX_i=\bx,G_i=O)\). Its conditional mean in the experimental population is \(\overline\mu_{w,A}(\bx)=\eE\{\mu_{w,A}(\bS_{i,A},\bx)\mid W_i=w,\bX_i=\bx,G_i=E\}\). Under Assumption~\ref{ass:esc_identification}, these regressions identify the target effect through \(\tau=\eE_{P_O}\{\overline\mu_{1,A}(\bX)-\overline\mu_{0,A}(\bX)\}\). The influence function also depends on the observational latent propensity \(\rho_{w,A}(\bs,\bx)=\eP\{W_i=w\mid\bS_{i,A}(w)=\bs,\bX_i=\bx,G_i=O\}\) and the covariate density ratio \(r(\bx)\) defined in Section~\ref{sec:problem_setup}. Denote \(\boldsymbol\mu_A=(\mu_{1,A},\mu_{0,A},\overline\mu_{1,A}, \overline\mu_{0,A})^{\T}\), \(\boldsymbol\kappa_A=(\rho_{1,A},\rho_{0,A},r)^{\T}\), and write \(\boldsymbol\eta_A =(\boldsymbol\mu_A^{\T}, \boldsymbol\kappa_A^{\T})^{\T}\).

Under Assumption~\ref{ass:esc_identification}, Theorem~3.1 of \citet{chen2023semiparametric} gives the efficient influence function (EIF) for our investigated model. We first introduce an observational and an experimental component for the formal definition of EIF. The observational component is
\begin{equation}
\label{eq:observational-score}
\begin{aligned}
\psi_{O,A}(Y_i,W_i,\bS_{i,A},\bX_i;\tau,\boldsymbol\eta_A)
=&
\frac{W_i\{Y_i-\mu_{1,A}(\bS_{i,A},\bX_i)\}}
{\rho_{1,A}(\bS_{i,A},\bX_i)}
-\frac{(1-W_i)\{Y_i-\mu_{0,A}(\bS_{i,A},\bX_i)\}}
{\rho_{0,A}(\bS_{i,A},\bX_i)}\\
&+\overline\mu_{1,A}(\bX_i)
-\overline\mu_{0,A}(\bX_i)-\tau.
\end{aligned}
\end{equation}
The experimental component under secondary-outcome set $A$ and treatment-assignment rule \(\varrho_A\) is
\begin{equation}
\label{eq:experimental-score}
\begin{aligned}
\psi_{E,A}(W_i,\bS_{i,A},\bX_i;\boldsymbol\eta_A,\varrho_A)
=r(\bX_i)\Bigg[
&\frac{W_i}{\varrho_A(\bX_i)}
\{\mu_{1,A}(\bS_{i,A},\bX_i)-\overline\mu_{1,A}(\bX_i)\}
\\
&-\frac{1-W_i}{1-\varrho_A(\bX_i)}
\{\mu_{0,A}(\bS_{i,A},\bX_i)-\overline\mu_{0,A}(\bX_i)\}
\Bigg].
\end{aligned}
\end{equation}
Given $(A,\varrho_A)\in\mathfrak D$, it follows from \cite{chen2023semiparametric} that the EIF for \(\tau\) is
\[
\psi(A,\varrho_A)
=
\frac{\mathbbm 1\{G=O\}}{\pi}
\psi_{O,A}(Y,W,\bS_A,\bX;\tau,\boldsymbol\eta_A)
+
\frac{\mathbbm 1\{G=E\}}{1-\pi}
\psi_{E,A}(W,\bS_A,\bX;\boldsymbol\eta_A,\varrho_A),
\]
where \(\pi:=\eP(G=O)\).
Both components in \eqref{eq:observational-score} and \eqref{eq:experimental-score} have mean zero under their respective sampling distributions. 

\subsection{Experimental budget}
\label{subsec:budget}
We conduct a pilot experiment followed by a main experiment under a total experimental budget \(b\). The pilot measures the secondary-outcome set \(A_P\) under the balanced randomization \(\varrho_{\mathrm{pilot}}(\bx)=1/2\). Measuring \(A_P\) in the pilot experiment allows us to evaluate every candidate secondary-outcome set using the same pilot.
We allocate a proportion \(\lambda_{P,b}\in(0,1)\) of the budget $b$ to the pilot, with the remainder reserved for the main experiment. We consider \(b\to\infty\), with \(n/b\to h\in(0,\infty),\) \(\lambda_{P,b}\to0\) and \(\lambda_{P,b}b\to\infty\), i.e., the ratio of the observational sample size to the budget converges to a constant, and the pilot budget diverges while its share of the total budget vanishes. 

Let \(c_w(A,\bx)\) denote the known (conditional) per-unit cost of measuring secondary-outcome set \(A\) for a unit with covariates \(\bx\) assigned to arm \(w\). Such cost heterogeneity naturally arises in practice. The known cost assumption is common in experimental design and resource allocation literature \citep[e.g.,][]{morciano2021optimal,reddy2023constructing,brawand2026active}. In Example~\ref{ex:class-size}, for instance, collecting test scores across multiple grades may incur higher costs than collecting scores from a single grade, while administrative costs may also vary across schools when \(\bx\) includes school-level characteristics. The expected per-unit cost under \((A,\varrho_A)\) is
\[
\overline c_A(\varrho_A)
=
\eE_{P_E^X}[
c_1(A,\bX)\varrho_A(\bX)
+c_0(A,\bX)\{1-\varrho_A(\bX)\}
].
\]
Let $\mathcal I_E$ index  an experimental sample whose covariates are observed before the pilot. We estimate $\overline c_A(\varrho_A)$ by
\(
\widehat{\overline c}_A(\varrho_A)
=
|\mathcal I_E|^{-1}
\sum_{j\in\mathcal I_E}
[
c_1(A,\bX_j)\varrho_A(\bX_j)
+
c_0(A,\bX_j)\{1-\varrho_A(\bX_j)\}
].
\)
Assume $|\mathcal I_E|\to\infty$ as $n\to\infty$, and thus \(\widehat{\overline c}_A(\varrho_A)\to_p\overline c_A(\varrho_A)\).
The pilot sample size is
$n_P=\lfloor \lambda_{P,b}b/\widehat{\overline c}_{A_P}(\varrho_{\mathrm{pilot}})\rfloor$, and for a fixed candidate design $(A,\varrho_A)$, the corresponding main experimental sample size is $n_M(A,\varrho_A)=\lfloor(1-\lambda_{P,b})b/\widehat{\overline c}_A(\varrho_A)\rfloor$. 
The sample sizes are determined by the estimated expected per-unit costs, so the realized total experimental expenditure need not equal $b$ in finite samples. In applications requiring a strict finite-sample budget cap, the sample size must be determined by an upper bound for the realized costs. Expected-budget constraints are also used in related active data-collection methods \citep{zrnic2024active,gligoric2025unconfident}. The pilot sample is \(\mathcal D_P =\{(W_j,\bX_j,\bS_{j,A_P})\}_{j\in\mathcal I_P}\), which are i.i.d. draws from \(P_{E,A_P}^{\varrho_{\mathrm{pilot}}}\), independent of         \(\mathcal D_O\).  

After determining \((A,\varrho_A)\) and the implemented sample size \(n_M\), we recruit \(n_M\) units for the main experiment. We observe
\(\mathcal D_M
=\{(W_j,\bX_j,\bS_{j,A})\}_{j\in\mathcal I_M}\), where \(|\mathcal I_M|=n_M\).
Conditional on the information available before the main experiment, these observations are i.i.d. draws from \(P_{E,A}^{\varrho_A}\). 

\begin{remark}
\label{rem:pilot_allocation_choice}
A larger pilot budget can improve the estimation of the optimal design but leaves less budget for the main experiment. Let \(N_b:=b/\overline c_{A_P}(\varrho_{\mathrm{pilot}}).\) Under additional conditions in Appendix~\ref{app:pilot_rate_proofs}, the estimation error of the design criterion, which is defined in \eqref{eq:population-design-criterion} below, follows \(O_p(n_P^{-\gamma_P})\) for some \(\gamma_P>0\). Since \(n_P/\lambda_{P,b}N_b\to_p1\) by \eqref{eq:planning-cost-consistency}, the estimation error is of order
\(O_p((\lambda_{P,b}N_b)^{-\gamma_P}).\) Allocating a proportion \(\lambda_{P,b}\) of the total experimental budget to the pilot results in an \(O(\lambda_{P,b})\) increase in the asymptotic variance of the ATE estimator. Balancing these two terms gives
\(\lambda_{P,b}\asymp(\lambda_{P,b}N_b)^{-\gamma_P},\)
and hence \(\lambda_{P,b}\asymp N_b^{-\gamma_P/(1+\gamma_P)},\,n_P \asymp
N_b^{1/(1+\gamma_P)}.\) For \(\gamma_P=1/2\), we have \(\lambda_{P,b}\asymp N_b^{-1/3},
\,n_P\asymp N_b^{2/3}.\) The simulations in Appendix~\ref{app:sensi-pilot-alo} will verify that our method proposed in Section~\ref{subsec:pilot-reuse} is insensitive to the constant factor in $\lambda_{P,b}$.
\end{remark}

\subsection{The design objective}
\label{subsec:avoed}

This section first formulates the design objective, based on which we define an oracle design under the expected-budget constraint. 
Define \(V_O(A)=\eE_{P_O}\{\psi_{O,A}(Y,W,\bS_A,\bX;\tau,\boldsymbol\eta_A)^2\}\) and \(V_E(A,\varrho_A)=\eE_{P_{E,A}^{\varrho_A}} \{\psi_{E,A}(W,\bS_A,\bX;\boldsymbol\eta_A,\varrho_A)^2\}\), with their explicit expressions provided in Appendix~\ref{app:observational_variance}. 
For each fixed design \((A,\varrho_A)\), let \(\widehat{\tau}^*(A,\varrho_A)\) denote the infeasible ATE estimator that uses the true nuisance functions, defined in~\eqref{eq:oracle_est}. 
Our design objective is to minimize the variance of $\widehat{\tau}^*(A,\varrho_A)$ over $(A,\varrho_A)\in\mathfrak D$, subject to the constraint \(n_M\,\widehat{\overline c}_A(\varrho_A)\le(1-\lambda_{P,b})b\). 
Corollary~\ref{cor:fixed-design-oracle} establishes that \(\sqrt n\{\widehat{\tau}^*(A,\varrho_A)-\tau\} \to_d\mathcal N\bigl(0,\sigma_h^2(A,\varrho_A)\bigr)\) as $n\to\infty$, where
\begin{equation}
\label{eq:fixed-design-asymptotic-variance}
\sigma_h^2(A,\varrho_A):= V_O(A)+h\,\overline c_A(\varrho_A)V_E(A,\varrho_A),
\end{equation}
which corresponds to the semiparametric efficiency bound \citep{hahn1998role}, since $\widehat{\tau}^*(A,\varrho_A)$ solves the estimating equation induced by the EIF. The asymptotic variance in \eqref{eq:fixed-design-asymptotic-variance} also corresponds to the (asymptotic) design criterion hereafter. We therefore define the oracle design by
\begin{equation}
\label{eq:oracle-design}
(A^*,\varrho_{A^*}^*)
=
\arg\min_{
(A,\varrho_A)\in\mathfrak D}
\sigma_h^2(A,\varrho_A).
\end{equation}
Since \(V_O(A)\) is unaffected by treatment assignment, the oracle design can be equivalently defined as: (i) \(\varrho_A^*=\arg\min_{\varrho_A\in\mathcal R_A} \overline c_A(\varrho_A)V_E(A,\varrho_A)\) for each $A$, and (ii) \(A^*=\arg\min_{A\in\mathcal A}\sigma_h^2(A,\varrho_A^*)\). This optimality is restricted to the prespecified family of estimators and treatment-assignment rules. 

\section{EfficientESC}
\label{sec:eesc}
\subsection{Learning the oracle design using a pilot experiment}
\label{subsec:pbdl}

In this section, we use the observational and pilot samples to estimate the design criterion and learn the oracle design for the main experiment. Ignoring integer rounding in the sample size of the main experiment \(n_M\) (see Appendix~\ref{app:budget_rounding}), the normalized variance under the available main experimental budget gives the finite-sample design criterion
\begin{equation}
\label{eq:population-design-criterion}
V_n(A,\varrho_A)
:=
V_O(A)
+
h_n\,\overline c_A(\varrho_A)V_E(A,\varrho_A),
\end{equation}
where 
\begin{equation}
\label{eq:relative-budget-ratio}
h_n
:=
\frac{n}{(1-\lambda_{P,b})b}
=
\frac{n/b}{1-\lambda_{P,b}}
\to h,\quad{\rm as}\quad n\to\infty.
\end{equation}
Hence, for every fixed \((A,\varrho_A)\),
\(V_n(A,\varrho_A)\to\sigma_h^2(A,\varrho_A)\) as $n\to\infty.$ Using \(K_P\)-fold cross-fitting with fixed \(K_P\ge2\), we obtain \(\widehat V_O^{\mathrm{pilot}}(A)\) and \(\widehat V_E^{\mathrm{pilot}}(A,\varrho_A)\) from cross-fitted estimates of the EIF components; see details in Appendix~\ref{app:pilot-components}. We estimate expected costs by averaging the conditional costs over the pre-treatment covariates of the experimental units, as defined in Section~\ref{subsec:budget}. 

The estimated design criterion is then defined as
\begin{equation}
\label{eq:plan-v}
\widehat V^{\mathrm{pilot}}_n(A,\varrho_A)
=\widehat V_O^{\mathrm{pilot}}(A)
+h_n\widehat{\overline c}_A(\varrho_A)
\widehat V_E^{\mathrm{pilot}}(A,\varrho_A).
\end{equation}
For each secondary-outcome set, we first optimize the treatment-assignment rule,
and then compare the resulting objective values across sets. The learned design is defined as:
\begin{equation}
\label{eq:learned-design}
\widehat\varrho_A
=\arg\min_{\varrho_A\in\mathcal R_A}
\widehat{\overline c}_A(\varrho_A)
\widehat V_E^{\mathrm{pilot}}(A,\varrho_A),
\qquad
\widehat A
=\arg\min_{A\in\mathcal A}
\widehat V^{\mathrm{pilot}}_n(A,\widehat\varrho_A).
\end{equation}
Assumption~\ref{ass:design_learning}(iii) below allows an approximate solution whose optimization error is \(o_p(1)\).

\subsection{Main experiment and treatment effect estimation}
\label{subsec:final_estimation}

In this section, we construct the treatment effect estimator after the main experiment, its variance estimator, and the corresponding confidence interval.
Before recruitment, we fix \((\widehat A,\widehat\varrho_{\widehat A})\) obtained from \eqref{eq:learned-design} and set
\(n_M=\lfloor(1-\lambda_{P,b})b/ \widehat{\overline c}_{\widehat A}
(\widehat\varrho_{\widehat A})\rfloor\) (see Appendix~\ref{app:budget_rounding}). Conditional on the pilot-stage information, we collect
\(n_M\) i.i.d. observations \((W_j,\bX_j,\bS_{j,\widehat A})\), \(j\in\mathcal I_M\), from \(P_{E,\widehat A}^{\widehat\varrho_{\widehat A}}\).

For the treatment effect estimation, we apply cross-fitted learning \citep{chernozhukov2018double} by independently partitioning \(\mathcal D_O\) and \(\mathcal D_M\) into fixed \(K_M\ge2\) approximately equal-sized folds, denoted by \(\{I_{O,k}\}_{k=1}^{K_M}\) and \(\{I_{E,k}\}_{k=1}^{K_M}\), respectively. For each evaluation fold \(k\), estimate
\(\widehat{\boldsymbol\eta}_{\widehat A}^{\mathrm{main},(-k)}\) using the observations indexed by \(\bigcup_{k'\ne k} I_{O,k'}\) and \(\bigcup_{k'\ne k} I_{E,k'}\). 
Our proposed ATE estimator \(\widehat\tau\) solves
\begin{equation}
\label{eq:final-estimator}
\begin{aligned}
0=\frac{1}{K_M}\sum_{k=1}^{K_M}\Bigg\{
&\frac{1}{|I_{O,k}|}\sum_{i\in I_{O,k}}
\psi_{O,\widehat A}\bigl(
Y_i,W_i,\bS_{i,\widehat A},\bX_i;
\widehat\tau,
\widehat{\boldsymbol\eta}_{\widehat A}^{\mathrm{main},(-k)}
\bigr)
\\
&+\frac{1}{|I_{E,k}|}\sum_{j\in I_{E,k}}
\psi_{E,\widehat A}\bigl(
W_j,\bS_{j,\widehat A},
\bX_j;
\widehat{\boldsymbol\eta}_{\widehat A}^{\mathrm{main},(-k)},
\widehat\varrho_{\widehat A}\bigr)
\Bigg\}.
\end{aligned}
\end{equation}
Let \(\widehat V_O^{\mathrm{main}}(\widehat A)\) and \(\widehat V_E^{\mathrm{main}}(\widehat A,\widehat\varrho_{\widehat A})\) denote the estimated variances of the cross-fitted observational and main experimental components, respectively, as defined in Appendix~\ref{app:main-variance}. Then, combining \eqref{eq:fixed-design-asymptotic-variance}, \eqref{eq:relative-budget-ratio} and the definition of $n_M$, the estimated asymptotic variance of               \(\widehat\tau\) is
\begin{equation}
\label{eq:final-variance-estimator}
\widehat\sigma_h^2(\widehat A,\widehat\varrho_{\widehat A})
:=\widehat V_O^{\mathrm{main}}(\widehat A)
+\frac{n}{n_M}\widehat V_E^{\mathrm{main}}(\widehat A,\widehat\varrho_{\widehat A}).
\end{equation}
Under the conditions in Section~\ref{sec:theory}, an asymptotically valid \((1-\alpha)\)-confidence interval is
\begin{equation}
\label{eq:final-confidence-interval}
\widehat\tau\pm z_{1-\alpha/2}
\sqrt{\widehat\sigma_h^2(\widehat A,\widehat\varrho_{\widehat A})/n},
\end{equation}
where \(z_{1-\alpha/2}\) is the \((1-\alpha/2)\)-quantile of the standard normal distribution.
Algorithm~\ref{alg:efficientesc} summarizes the procedures of our method.

\begin{algorithm}[!htbp]
\small
\caption{\textsc{EfficientESC}}
\label{alg:efficientesc}
\begin{algorithmic}[1]

\State \textbf{Input}:
Observational data $\cD_O$, candidate secondary-outcome collection \(\mathcal A\), cost functions \(c_0,c_1\), budget \(b\), pilot budget proportion                  \(\lambda_{P,b}\), the numbers of folds \(K_P\) and \(K_M\), and significance level    \(\alpha\).

\Statex \textbf{Stage 1: Pilot experiment}

\State Estimate the expected cost \(\widehat{\overline c}_A(\varrho_A)\) for a given design $(A,\varrho_A)\in\mathfrak D$.

\State Compute the pilot sample size
\(n_P=\left\lfloor\lambda_{P,b}b/\widehat{\overline c}_{A_P}(\varrho_{\mathrm{pilot}})\right\rfloor.\) Recruit \(n_P\) units from the experimental sample, assign treatment according to \(\varrho_{\mathrm{pilot}}=1/2\), and measure              \(\bS_{A_P}\) to obtain the pilot sample \(\mathcal D_P\).

\For{\(A\in\mathcal A\)}
    \State Estimate the pilot-stage nuisance functions 
    \(\widehat{\boldsymbol\eta}_{A}^{\mathrm{pilot},(-k)}\) by \(K_P\)-fold cross-fitting.
    \State Compute
    \(\widehat V_O^{\mathrm{pilot}}(A)\),
    \(\widehat V_E^{\mathrm{pilot}}(A,\varrho_A)\), and
    \(\widehat{\overline c}_A(\varrho_A)\).
    \State Obtain 
    \(
    \widehat\varrho_A
    =
    \arg\min_{\varrho_A\in\mathcal R_A}
    \widehat{\overline c}_A(\varrho_A)
    \widehat V_E^{\mathrm{pilot}}(A,\varrho_A).
    \)
\EndFor

\State Select
\(
\widehat A
=
\arg\min_{A\in\mathcal A}
\widehat V^{\mathrm{pilot}}_n
(A,\widehat\varrho_A).
\)

\Statex \textbf{Stage 2: Main experiment}

\State Compute the main experimental sample size \(n_M=\left\lfloor
(1-\lambda_{P,b})b/\widehat{\overline c}_{\widehat A}(\widehat\varrho_{\widehat A})\right\rfloor.\)
Recruit \(n_M\) units from the experimental sample, assign treatment according to \(\widehat\varrho_{\widehat A}\), and measure \(\bS_{\widehat A}\).

\State Estimate the main-experiment nuisance functions \(\widehat{\boldsymbol\eta}_{\widehat A}^{\mathrm{main},(-k)}\) by \(K_M\)-fold cross-fitting.

\State \textbf{Output}: \((\widehat A,\widehat\varrho_{\widehat A})\) from \eqref{eq:learned-design}, \(\widehat\tau\) from \eqref{eq:final-estimator}, and the confidence interval from \eqref{eq:final-confidence-interval}.

\end{algorithmic}
\end{algorithm}

\begin{remark}
\label{rem:pilot-use}
The pilot is used to learn the oracle design, but the observations from the pilot are not used for the estimation of $\widehat{\tau}$ in \eqref{eq:final-estimator}. Using a pilot sample for design and a main sample for effect estimation has precedents in two-stage experimental design \citep[e.g.,][]{cai2024neyman,viviano2026network}. This choice is made for theoretical convenience. Specifically, conditional on the pilot-stage information, the main observations are i.i.d. under the learned design. However, excluding the pilot in the effect estimation may worsen the finite-sample efficiency. Related two-stage designs also study extensions combining pilot and main samples \citep[see,][]{bai2022optimality,tabordmeehan2023stratification}. 
\end{remark}

\subsection{Reusing the pilot}
\label{subsec:pilot-reuse}
Excluding the pilot sample from final effect estimation may sacrifice finite-sample efficiency. We thus propose \textsc{EfficientESC+}, which reuses the pilot sample in effect estimation. Specifically, let $\widehat\tau_M=\widehat\tau$ denote the main-stage estimator in \eqref{eq:final-estimator}, based on $(\mathcal D_O,\mathcal D_M)$ with the learned design $(\widehat A,\widehat\varrho_{\widehat A})$. We further construct another estimator $\widehat\tau_P$ as defined in \eqref{eq:taup} , based on $(\mathcal D_O,\mathcal D_P)$ with the pilot design $(A_P,\varrho_{\mathrm{pilot}})$, using an estimating equation analogous to that of $\widehat\tau_M$.
Following the sample-size-weighted pooling construction of \citet[Section~3.2.2]{tabordmeehan2023stratification}, define 
\begin{equation}
    \label{eq:effesc+}
    \widehat\tau_+=(1-\lambda_{P,n})\widehat\tau_M+\lambda_{P,n}\widehat\tau_P,
\end{equation}
where $\lambda_{P,n}:=n_P/(n_P+n_M)$. The asymptotic variance of $\widehat\tau_+$ is estimated by $\widehat\sigma_{h,+}^2$ as in \eqref{eq:plus-variance}. For the theoretical guarantees, incorporating the pilot sample for final effect estimation would require accounting for the post-selection dependence induced by using the same pilot sample for both design learning and effect estimation.

\section{Theoretical Results}
\label{sec:theory}
\subsection{Oracle design recovery}
\label{subsec:design_learning}

In this section, we establish the asymptotic recovery of the oracle design using our method. Notice that the norms used below are defined in \eqref{eq:fixed-design-block-norms} in Appendix~\ref{app:fx}. For each \((A,\varrho_A)\), write \(Q_A(\varrho_A)=\overline c_A(\varrho_A)V_E(A,\varrho_A)\) and \(\widehat Q_A(\varrho_A) =\widehat{\overline c}_A(\varrho_A) \widehat V_E^{\mathrm{pilot}}(A,\varrho_A)\). The following conditions ensure uniform estimation of these objectives and identify their minimizers.
\begin{assumption}
\label{ass:design_learning}
(i) For each \(A\in\mathcal A\) and pilot evaluation fold \(k\in[K_P]\), let
\(\widehat{\boldsymbol\eta}_A^{\mathrm{pilot},(-k)}\) denote the nuisance estimates. Then, \(\max_{A\in\mathcal A}\max_{k\le K_P}
\|\widehat{\boldsymbol\eta}_A^{\mathrm{pilot},(-k)}
-\boldsymbol\eta_A\|_{\eta,2}
=o_p(1),\) where the norm is defined in \eqref{eq:fixed-design-block-norms}\\
(ii) \(\mathcal R_A\subset L_2(P_E^X)\) is a measurable and compact VC-subgraph class. For some constants \(q>2\) and
\(0<\underline c<C<\infty\),
\(
\inf_{(A,\varrho_A)\in\mathfrak D}
\overline c_A(\varrho_A)\ge\underline c,
\)
\(
\max_{A\in\mathcal A,w\in\{0,1\}}
\|c_w(A,\cdot)\|_\infty\le C\), and \(
\max_{A\in\mathcal A}
\|\psi_{O,A}(\,\cdot\,;\tau,\boldsymbol\eta_A)\|_{P_O,q}
+\max_{A\in\mathcal A}\sup_{\varrho_A\in\mathcal R_A}
\|\psi_{E,A}(\,\cdot\,;\boldsymbol\eta_A,\varrho_A)\|
_{P_{E,A}^{\varrho_A},q}\le C.
\)
Moreover, \(Q_A\) is continuous with respect to the \(\|\cdot\|_{P_E^X,2}\)-norm on \(\mathcal R_A\), and has the unique minimizer \(\varrho_A^*\) defined in Section~\ref{subsec:avoed}. \\
(iii) For every \(A\in\mathcal A\), \(\widehat\varrho_A\in\mathcal R_A\) satisfies
\(
\widehat Q_A(\widehat\varrho_A)
\le\inf_{\varrho_A\in\mathcal R_A}\widehat Q_A(\varrho_A)
+\xi_{A,b},\) with \(\max_{A\in\mathcal A}\xi_{A,b}=o_p(1)
\).\\
(iv) If \(\mathcal A\setminus\{A^*\}\neq\varnothing\), then
\(\min_{A\in\mathcal A\setminus\{A^*\}}\{\sigma_h^2(A,\varrho_A^*)
-\sigma_h^2(A^*,\varrho_{A^*}^*)\}>0 .\) \\
(v) There exist constants \(\epsilon\in(0,1/2)\) and \(0<\underline r<\overline r<\infty\), such that for every \(A\in\mathcal A\) and \(w\in\{0,1\}\), 
\(\epsilon<\rho_{w,A}(\bS_A,\bX)<1-\epsilon,P_*\text{-a.s.},\) and \(\underline r<r(\bX)<\overline r,\, P_E^X\text{-a.s.}\) Estimates of \(\rho_{w,A}\) and \(r\) are clipped to \([\epsilon,1-\epsilon]\) and \([\underline r,\overline r]\), respectively, as in \eqref{eq:propensity-clipping} and \eqref{eq:density-ratio-clipping}.
\end{assumption}

Part (ii) in Assumption~\ref{ass:design_learning} imposes regularity conditions on the assignment-rule class and uniform bounds on the costs and influence-function moments. For example, rules that assign a different probability to each of a fixed number of prespecified covariate strata form a compact VC-subgraph class. Such restrictions are commonly used in the policy-learning literature \citep{kitagawa2018treated,athey2021policy}. The optimization tolerance in part~(iii) permits numerical solutions whose error vanishes, while part~(iv) distinguishes a unique oracle secondary-outcome set. Together, these conditions support the usual consistency argument for extremum estimators \citep{newey1994large,vandervaart1998asymptotic}. Part~(v) imposes standard overlap and clipping conditions. 

\begin{theorem}[Recovery of the oracle design]
\label{thm:design_learning}
Suppose that Assumptions~\ref{ass:esc_identification} and
\ref{ass:design_learning} hold,
\(\lambda_{P,b}\to0\), and \(\lambda_{P,b}b\to\infty\). 
Then, as $n\to\infty,$
\[
\eP(\widehat A=A^*)\to1,
\qquad
\|\widehat\varrho_{\widehat A}-\varrho_{A^*}^*\|_{P_E^X,2}=o_p(1).
\]
Moreover,
\(\widehat V^{\mathrm{pilot}}_n
(\widehat A,\widehat\varrho_{\widehat A})
\to_p\sigma_h^2(A^*,\varrho_{A^*}^*)\) as $n\to\infty.$
\end{theorem}

Theorem~\ref{thm:design_learning} implies that the proposed \textsc{EfficientESC} asymptotically recovers the oracle design.

\subsection{Asymptotic properties of the proposed estimators}
\label{subsec:end_to_end}

This section establishes the asymptotic normality and consistent variance estimation for the proposed estimators. Define $\mathcal D_E^X=\{\bX_j:j\in\mathcal I_E\}$ and \(\mathcal U_{\mathrm{pilot}}=(\{\widehat\varrho_A:A\in\mathcal A\},\,\widehat A,\,n_M)\), and let \(\mathcal F_{\mathrm{pilot}} =\sigma(\mathcal D_O,\mathcal D_E^X,\mathcal D_P,\mathcal U_{\mathrm{pilot}})\) denote the information in the observational and pilot samples and the corresponding estimated quantities. 
Conditional on $\mathcal F_{\mathrm{pilot}}$, note that $\mathcal D_O,(\widehat A,\widehat\varrho_{\widehat A})$ and $n_M$ are all regarded as fixed, while the main experimental observations remain i.i.d. under the learned design.

\begin{assumption}
\label{ass:end_to_end}
(i) For some constant \(c>0\), 
\(V_O(A^*)\wedge V_E(A^*,\varrho_{A^*}^*)\ge c\).\\
(ii) On the event \(\{\widehat A=A^*\}\), the nuisance estimates satisfy 
\(
\max_{k\le K_M}
\|\widehat{\boldsymbol\eta}_{A^*}^{\mathrm{main},(-k)}
-\boldsymbol\eta_{A^*}\|_{\eta,2}
=o_p(1),
\)
\(
\max_{k\le K_M}
\|\widehat{\boldsymbol\mu}_{A^*}^{\mathrm{main},(-k)}
-\boldsymbol\mu_{A^*}\|_{\mu,2}\times\|\widehat{\boldsymbol\kappa}_{A^*}^{\mathrm{main},(-k)}
-\boldsymbol\kappa_{A^*}\|_{\kappa,2}
=o_p(n^{-1/2})
\), where the norms are defined in \eqref{eq:fixed-design-block-norms}.\\
(iii) There exists a fixed measurable \(P_O\)-Donsker class \(\mathcal F_O\) with a square-integrable envelope containing
\(\psi_{O,A^*}(\,\cdot\,;\tau,\boldsymbol\eta_{A^*})\). On the event \(\{\widehat A=A^*\}\), with probability tending to one, \(\psi_{O,A^*}(\,\cdot\,;\tau, \widehat{\boldsymbol\eta}_{A^*}^{\mathrm{main},(-k)}) \in\mathcal F_O\) for every \(k\le K_M\).
\end{assumption}

Part (i) ensures a nondegenerate asymptotic variance. In part (ii), the first condition requires consistency of the main-stage nuisance estimates, while the second condition controls the second-order bias remaining after orthogonal correction. In particular, neither nuisance function is required to converge at the parametric \(n^{-1/2}\) rate
\citep{chernozhukov2018double,chen2023semiparametric}. Under mild assumptions, the required rates can be obtained with sparse estimators
\citep{belloni2014pivotal,bickel2009simultaneous}, boosting and forests
\citep{luo2017l2,wager2015adaptive}, or neural networks
\citep{chen1999improved,farrell2021deep}. Reusing the observational sample for both design learning and effect estimation induces post-selection dependence that is not removed by the nuisance-function cross-fitting above \citep{hubbard2016statistical}, and part (iii) controls this dependence through stochastic equicontinuity over a fixed Donsker class \citep{vandervaart1996weak}. This condition can be relaxed by additionally cross-fitting the design-learning stage. However, we refrain from doing so, as sample splitting may yield different treatment-assignment rules across experimental units, raising fairness concerns and potentially reducing the efficiency of treatment assignment. 

\begin{theorem}[Asymptotic properties of \textsc{EfficientESC} estimator]
\label{thm:end_to_end}
Suppose that the assumptions of Theorem~\ref{thm:design_learning} and Assumption \ref{ass:end_to_end} hold. Then, as $n\to\infty$,
\[
\sqrt n(\widehat\tau-\tau)
\to_d\mathcal N\bigl(0,\sigma_h^2(A^*,\varrho_{A^*}^*)\bigr),
\qquad
\widehat\sigma_h^2(\widehat A,\widehat\varrho_{\widehat A})\to_p\sigma_h^2(A^*,\varrho_{A^*}^*).
\]
Moreover, the confidence interval defined in \eqref{eq:final-confidence-interval} has asymptotic \((1-\alpha)\) coverage for any fixed \(\alpha\in(0,1)\).
\end{theorem}
Theorem~\ref{thm:end_to_end} demonstrates that the proposed estimator attains the minimized semiparametric efficiency bound $\sigma_h^2(A^*,\varrho_{A^*}^*)$. 
\begin{corollary}[Asymptotic properties of \textsc{EfficientESC+} estimator]
\label{cor:pilot-reuse}
Suppose that the assumptions of Theorem~\ref{thm:end_to_end} and Condition~\ref{cond:pilot_nuisance} hold. Then, as $n\to\infty$,
\[
\sqrt n(\widehat\tau_+-\tau)
\to_d
\mathcal N\bigl(0,\sigma_h^2(A^*,\varrho_{A^*}^*)\bigr),
\qquad
\widehat\sigma_{h,+}^2
\to_p\sigma_h^2(A^*,\varrho_{A^*}^*).
\]
\end{corollary}
Corollary~\ref{cor:pilot-reuse} establishes the asymptotic properties of the \textsc{EfficientESC+} estimator in \eqref{eq:effesc+}, which is asymptotically normal, with asymptotic variance attaining $\sigma_h^2(A^*,\varrho_{A^*}^*)$. Moreover,
$\widehat\sigma_{h,+}^{\,2}\to_p\sigma_h^2(A^*,\varrho_{A^*}^*)$, which ensures valid asymptotic inference as in Theorem~\ref{thm:end_to_end}.

\section{Simulations}
\label{sec:simulation}

The detailed data generating process is relegated to Appendix~\ref{app:simulation-dgp}. We consider three secondary outcomes: the first captures observational confounding, the second provides additional prognostic information about the primary outcome, and the third is redundant once the second is observed. Thus, the candidate secondary-outcome collection is \(\mathcal A=\{\{1\},\{1,2\},\{1,2,3\}\}\), with expected per-unit costs 1.00, 1.15, and 1.30, respectively. All candidate secondary-outcome sets satisfy the identification conditions in Assumption~\ref{ass:esc_identification}. A binary covariate divides the population into two equally likely strata with different optimal treatment probabilities. Each candidate rule assigns different treatment probabilities in \([0.1,0.9]\) for \(X=0\) and \(X=1\). 
The observational sample size varies over \(n\in\{500,1000,\ldots,10000\}\), with  \(n/b=0.8\). The balanced pilot measures all three secondary outcomes and receives the budget proportion \(\lambda_{P,b}=3(b/1.30)^{-1/3}\). The remaining budget determines the main experimental sample size. All simulation results are based on 5000 replications.

We compare eleven methods under a common pilot budget proportion, including (i) balanced (\(\varrho_A(x)=1/2\)) and adaptive assignment for each of the three fixed secondary-outcome sets, (ii) \textsc{EfficientESC} and \textsc{EfficientESC+}, (iii) a regret-optimal method proposed by \citet{epanomeritakis2025learning}, (iv) the oracle-rule benchmarks Oracle and Oracle+. The fixed-set adaptive designs estimate only the treatment-assignment rule, whereas \textsc{EfficientESC} also selects the secondary-outcome set. Oracle uses the oracle design, while estimating the nuisance functions and treatment effect using only the observational and main-experiment samples. Oracle+ combines the oracle main-stage estimates with the pilot estimates using weights similar to \eqref{eq:effesc+}. For a fair comparison of efficiency in the main experiment, the same pilot expenditure is deducted for all eleven methods, including the prespecified balanced designs, even though these designs do not require a pilot. Appendix~\ref{app:full-budget-fixed} reports the additional comparison in which prespecified balanced designs use the full experimental budget. Our code is available on \href{https://github.com/xueyingtu666/EfficientESC}{GitHub}. 

\begin{figure}[t]
    \centering
    \scriptsize
    \includegraphics[width=1.0\textwidth]
    {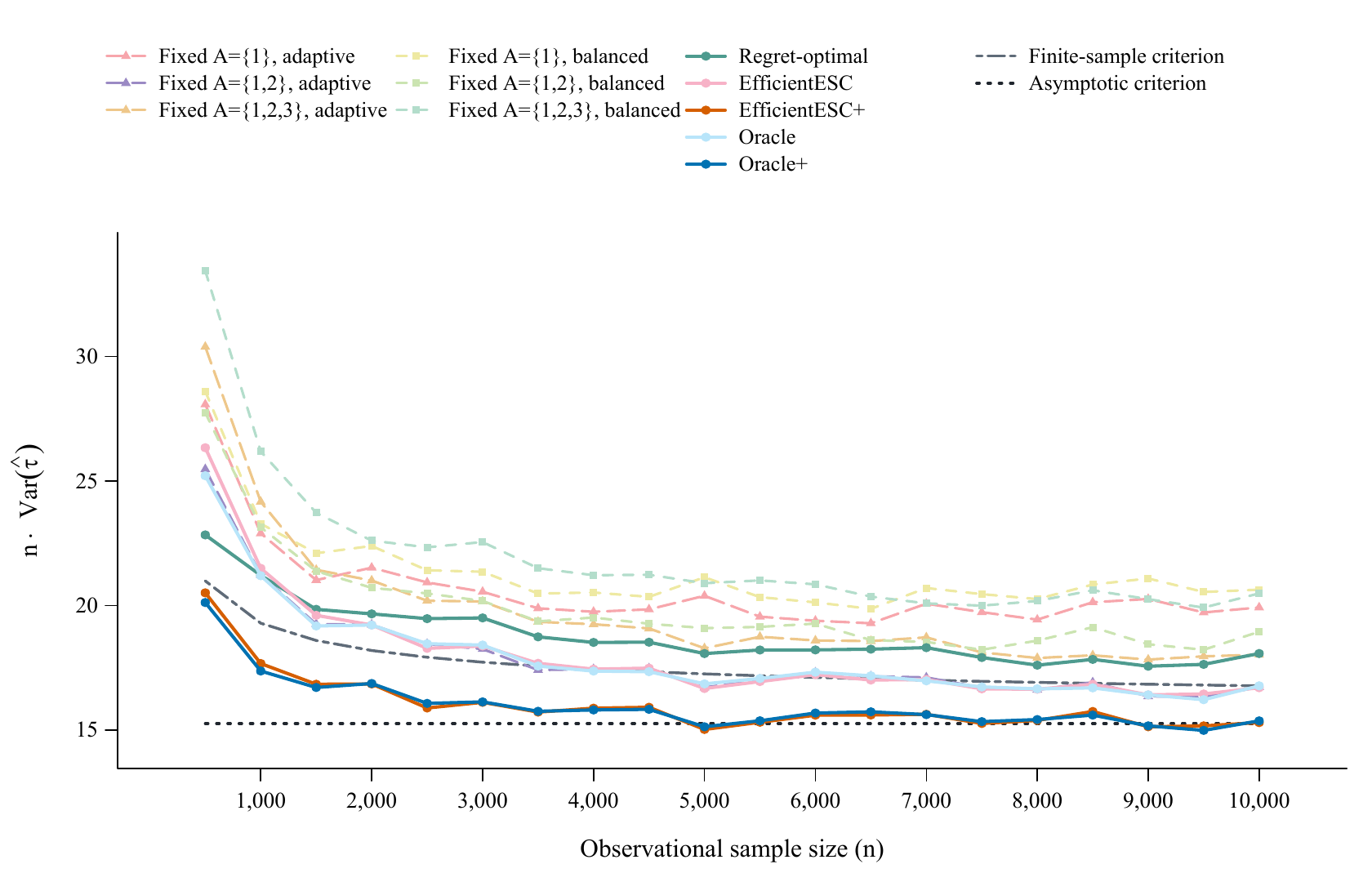}
    \caption{
    Normalized variance across eleven methods under a common pilot budget proportion. The gray dashed curve shows the optimal finite-sample criterion
    $V^*=\inf_{(A,\varrho_A)\in\mathfrak D}V_n(A,\varrho_A)$, and the black dotted line shows the asymptotic criterion $\sigma_{0.8}^2(A^*,\varrho_{A^*}^*)$.}
    \label{fig:normalized-variance}
\end{figure}

Figure~\ref{fig:normalized-variance} reports the normalized variance across observational sample sizes for the eleven methods under the same pilot budget. A few trends are observable.
\textit{First}, \textsc{EfficientESC} closely tracks the oracle-rule benchmark Oracle as \(n\) increases and approaches the optimal asymptotic variance, consistent with Theorem~\ref{thm:end_to_end}. At the budgets considered, its curve also lies close to the finite-sample criterion. \textsc{EfficientESC+} closely tracks Oracle+ throughout the sample size range, and its curve is close to the asymptotic criterion at large \(n\), verifying the results in Corollary~\ref{cor:pilot-reuse}. It achieves smaller normalized variances than \textsc{EfficientESC}, confirming that reusing pilot sample can improve estimation efficiency. For large $n$, \textsc{EfficientESC} consistently achieves smaller normalized variances than the regret-optimal method. This aligns with their respective design objectives, as the regret-optimal method balances variance against sensitivity to observational bias, whereas our method aims at minimizing the semiparametric efficiency bound.
\textit{Second}, for each fixed secondary-outcome set, adaptive assignment yields smaller normalized variance than balanced assignment throughout the sample-size range. The improvement therefore illustrates the value of adjusting treatment probabilities to covariates. 
\textit{Third}, under both adaptive and balanced assignment, the fixed set \(A=\{1,2\}\) yields the smallest normalized variance among the three candidate sets. This result highlights the tradeoff between statistical information and measurement cost in secondary-outcome selection. 

\begin{figure}[t]
    \centering
    \includegraphics[width=0.75\textwidth]
    {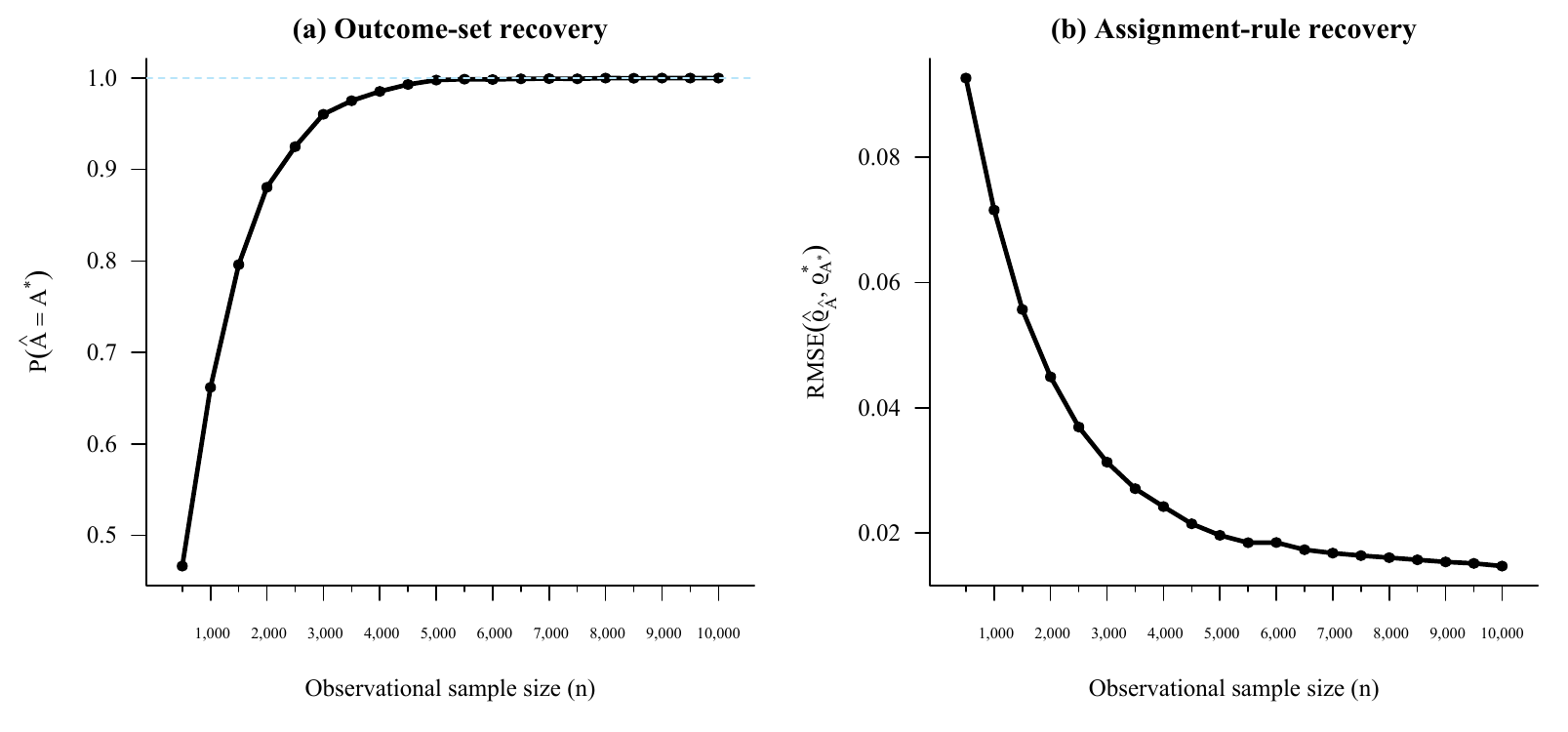}
    \caption{Recovery of the oracle design. Left: empirical probability of selecting \(A^*=\{1,2\}\). Right: root mean squared error of the learned treatment-assignment rule                  \(\widehat\varrho_{\widehat A}\) relative to the oracle treatment-assignment rule \(\varrho_{A^*}^*\).}
    \label{fig:design-recovery}
\end{figure}

Figure~\ref{fig:design-recovery} examines recovery of the oracle design. The left panel reports the empirical estimate of $\eP(\widehat A=A^*)$. The right panel reports the root mean squared error (RMSE) of the treatment-assignment rule learned by \textsc{EfficientESC}, defined as
\(
{\rm RMSE}(\widehat\varrho_{\widehat A},\varrho_{A^*}^*)=\big[\eE\big\{\sum_{x\in\{0,1\}}\bigl(\widehat\varrho_{\widehat A}(x)-\varrho_{A^*}^*(x)\bigr)^2/2\big\}\big]^{1/2}.\) As the sample size increases, the probability of selecting the oracle secondary-outcome set approaches one, while the assignment-rule RMSE decreases. These trends are consistent with the oracle design recovery established in Theorem~\ref{thm:design_learning}.

Extensive additional simulations in Appendix~\ref{app:add-sim} further support the performance of our methods. Appendix~\ref{app:sim-empirical} evaluates test sizes and powers, confirming the statistical validity of our inference procedures. Appendices~\ref{app:sensi-pilot-alo} and~\ref{app:sensi-stb-rat} examine the sensitivity of our methods to the pilot budget proportions and the observation-to-budget ratios, demonstrating the robustness of our methods to these design choices. Appendix~\ref{app:full-budget-fixed} compares our methods with full-budget balanced designs, highlighting the efficiency gains from adaptive design learning and pilot reuse. Appendices~\ref{app:e1-validity} and~\ref{app:e3-tie} incorporate invalid candidate sets and tied optimal candidate sets, respectively, demonstrating robustness to violations of latent unconfoundedness and uniqueness of the optimal candidate set. Appendix~\ref{app:e4-cost-budget} investigates alternative cost and budget settings, including strict-budget recruitment and estimated costs. Appendices~\ref{app:e5-four-outcomes} and~\ref{app:e6-continuous-x} extend the evaluation to more complex scenarios, including those with four secondary outcomes and a continuous covariate.
See the discussion for the limitations and potential future work for the paper in Appendix~\ref{sec:discussion}

\clearpage
\section*{Generative artificial intelligence (AI) use statement}

After completing the full manuscript draft and core research, the authors used generative AI tools (e.g., ChatGPT) for auxiliary tasks such as language refinement, formatting, and minor code editing. The authors reviewed, tested, and verified all AI-assisted outputs and take full responsibility for the content of the publication.

\section*{Ethics statement}

Our work adheres to the ICLR Code of Ethics. It is methodological and uses only synthetic simulation data. It does not involve human subjects or personally identifiable information.

\section*{Reproducibility statement}

We provide complete proofs and additional methodological details in the appendix. The simulation data generating processes, implementation details, and evaluation procedures are also documented there. Code for reproducing the numerical experiments will be included in the supplementary materials.

\bibliography{iclr2027_conference}
\bibliographystyle{iclr2027_conference}

\clearpage
\appendix

\setcounter{lemma}{0}
\renewcommand{\thelemma}{\Alph{section}.\arabic{lemma}}
\renewcommand{\theHlemma}{\Alph{section}.\arabic{lemma}}
\setcounter{equation}{0}
\renewcommand{\theequation}{\Alph{section}.\arabic{equation}}
\renewcommand{\theHequation}{\Alph{section}.\arabic{equation}}
\setcounter{theorem}{0}
\renewcommand{\thetheorem}{\Alph{section}.\arabic{theorem}}
\renewcommand{\theHtheorem}{\Alph{section}.\arabic{theorem}}
\setcounter{remark}{0}
\renewcommand{\theremark}{\Alph{section}.\arabic{remark}}
\renewcommand{\theHremark}{\Alph{section}.\arabic{remark}}
\setcounter{proposition}{0}
\renewcommand{\theproposition}{\Alph{section}.\arabic{proposition}}
\renewcommand{\theHproposition}{\Alph{section}.\arabic{proposition}}
\setcounter{figure}{0}
\renewcommand{\thefigure}{\Alph{section}.\arabic{figure}}
\renewcommand{\theHfigure}{\Alph{section}.\arabic{figure}}
\setcounter{table}{0}
\renewcommand{\thetable}{\Alph{section}.\arabic{table}}
\renewcommand{\theHtable}{\Alph{section}.\arabic{table}}
\setcounter{condition}{0}
\renewcommand{\thecondition}{\Alph{section}.\arabic{condition}}
\renewcommand{\theHcondition}{\Alph{section}.\arabic{condition}}
\setcounter{assumption}{0}
\renewcommand{\theassumption}{\Alph{section}.\arabic{assumption}}
\renewcommand{\theHassumption}{\Alph{section}.\arabic{assumption}}
\setcounter{corollary}{0}
\renewcommand{\thecorollary}{\Alph{section}.\arabic{corollary}}
\renewcommand{\theHcorollary}{\Alph{section}.\arabic{corollary}}

\section*{Appendix}

We first introduce some definitions and notation. For each candidate set \(A\in\mathcal A\), define
\[
\bZ_{O,A,i}
=
(Y_i,W_i,\bS_{i,A}^\T,\bX_i^\T)^\T,
\qquad
\bZ_{E,A,j}
=
(W_j,\bS_{j,A}^\T,\bX_j^\T)^\T .
\]

For a measurable function \(f\) defined on the corresponding space, we use the same notation \(f\) for generic functions whose arguments are determined by the input under consideration. 
For index sets \(I_O\) and \(I_E\), define the empirical measures:
\[
\widehat P_{O,A,I_O}
=
\frac{1}{|I_O|}
\sum_{i\in I_O}\delta_{\bZ_{O,A,i}},
\qquad
\widehat P_{E,A,I_E}
=
\frac{1}{|I_E|}
\sum_{j\in I_E}\delta_{\bZ_{E,A,j}},
\]
where \(\delta_{\bZ_{O,A,i}}\) and \(\delta_{\bZ_{E,A,j}}\) denote the corresponding Dirac probability measures. The observational and pilot experimental samples are further divided into cross-fitting folds, whose index sets are defined in Appendix~\ref{app:planning-nuisance}. The observational and experimental samples in the main stage are also divided into cross-fitting folds, defined in Section~\ref{subsec:final_estimation}. Then, for any measurable function \(f\), let \(\eE_{\widehat P_{O,A}}(f):=n^{-1}\sum_{i\in\mathcal I_O} f(\bZ_{O,A,i})\). Define the notation below:
\[
\begin{array}{ll}
\eE_{\widehat P_{E,A_P}^{\mathrm{pilot}}}(f)
=
\dfrac{1}{n_P}
\displaystyle\sum_{j\in \mathcal I_P}
f(\bZ_{E,A_P,j}^{\mathrm{pilot}}),
&
\eE_{\widehat P_{E,A}^{\mathrm{main}}}(f)
=
\dfrac{1}{n_M}
\displaystyle\sum_{j\in \mathcal I_M}
f(\bZ_{E,A,j}^{\mathrm{main}}),
\\[1.5em]

\eE_{\widehat P_{O,A_P,k}^{\mathrm{pilot}}}(f)
=
\dfrac{1}{|I_{O,k}^{P}|}
\displaystyle\sum_{i\in I_{O,k}^{P}}
f(\bZ_{O,A_P,i}),
&
\eE_{\widehat P_{O,A,k}^{\mathrm{main}}}(f)
=
\dfrac{1}{|I_{O,k}|}
\displaystyle\sum_{i\in I_{O,k}}
f(\bZ_{O,A,i}),
\\[1.5em]

\eE_{\widehat P_{E,A_P,k}^{\mathrm{pilot}}}(f)
=
\dfrac{1}{|I_{E,k}^{P}|}
\displaystyle\sum_{j\in I_{E,k}^{P}}
f(\bZ_{E,A_P,j}^{\mathrm{pilot}}),
&
\eE_{\widehat P_{E,A,k}^{\mathrm{main}}}(f)
=
\dfrac{1}{|I_{E,k}|}
\displaystyle\sum_{j\in I_{E,k}}
f(\bZ_{E,A,j}^{\mathrm{main}}).
\end{array}
\]
For a sequence of random vectors \(X_n\), we write \(\mathcal L(X_n\mid\mathcal F)\rightsquigarrow_p\mathcal L(X)\) if, for every bounded continuous function \(g:\mathbb R^d\rightarrow\mathbb R\), \(\eE\{g(X_n)\mid\mathcal F\}\to_p \eE\{g(X)\}.\)

\section{Additional theoretical results}
\label{app:ap1}

This section establishes the fixed-design asymptotic normality of the infeasible ATE estimator \(\widehat{\tau}^*(A,\varrho_A)\) and derives its asymptotic variance, which corresponds to the semiparametric efficiency bound used to define the design objective and oracle design in Section~\ref{subsec:avoed}.

\subsection{Asymptotic properties of the estimator under fixed design}
\label{app:fx}

For a fixed design \((A,\varrho_A)\), let \(n_M=n_M(A,\varrho_A)\) and consider the observational sample together with an independent main experimental sample
\(\mathcal D_M(A,\varrho_A;n_M)\). We first define the infeasible ATE estimator        \(\widehat{\tau}^*(A,\varrho_A)\), which uses the true nuisance functions              \(\boldsymbol\eta_A\), as the solution to
\begin{equation}
\label{eq:oracle_est}
\begin{aligned}
0=&\frac{1}{n}\sum_{i\in\mathcal I_O}
\psi_{O,A}\bigl(
Y_i,W_i,\bS_{i,A},\bX_i;
\widehat{\tau}^*(A,\varrho_A),\boldsymbol\eta_A\bigr)\\
&+\frac{1}{n_M}\sum_{j\in\mathcal I_M}
\psi_{E,A}\bigl(
W_j,\bS_{j,A},
\bX_j;
\boldsymbol\eta_A,\varrho_A\bigr).
\end{aligned}
\end{equation}
To state the required rates, recall the nuisance vector
\(\boldsymbol\eta_A=(\boldsymbol\mu_A^\T,\boldsymbol\kappa_A^\T)^\T\) from Section~\ref{subsec:oee}. Let
\begin{equation}
\label{eq:tildeeta}
\widetilde{\boldsymbol\eta}_A=(\widetilde{\boldsymbol\mu}_A^\T,\widetilde{\boldsymbol\kappa}_A^\T)^\T
\end{equation}
denote a generic candidate nuisance vector, where
\[
\widetilde{\boldsymbol\mu}_A
=
(\widetilde\mu_{1,A},
\widetilde\mu_{0,A},
\widetilde{\overline\mu}_{1,A},
\widetilde{\overline\mu}_{0,A})^\T,
\qquad
\widetilde{\boldsymbol\kappa}_A
=
(\widetilde\rho_{1,A},
\widetilde\rho_{0,A},
\widetilde r)^\T.
\]
Each component is an arbitrary measurable function with the same domain and codomain as its corresponding component in \(\boldsymbol\eta_A\). For each scalar component     \(f\) of \(\boldsymbol\eta_A\), write \(\Delta f=\widetilde f-f\).

For a fixed design \((A,\varrho_A)\) and \(q\ge1\), define
\begin{align}
\|\widetilde{\boldsymbol\mu}_A-\boldsymbol\mu_A\|_{\mu,q}
&:=
\max_{w\in\{0,1\}}
\Bigl(
\|\Delta\mu_{w,A}\|_{P_O,q}
\vee
\|\Delta\mu_{w,A}\|_{P_{E,A}^{\varrho_A},q}
\notag\\
&\hspace{28mm}\vee
\|\Delta\overline\mu_{w,A}\|_{P_O^X,q}
\vee
\|\Delta\overline\mu_{w,A}\|_{P_E^X,q}
\Bigr),
\\
\|\widetilde{\boldsymbol\kappa}_A-\boldsymbol\kappa_A\|_{\kappa,q}
&:=
\left(
\max_{w\in\{0,1\}}
\|\Delta\rho_{w,A}\|_{P_O,q}
\right)
\vee
\|\Delta r\|_{P_E^X,q},
\\
\|\widetilde{\boldsymbol\eta}_A-\boldsymbol\eta_A\|_{\eta,q}
&:=
\|\widetilde{\boldsymbol\mu}_A-\boldsymbol\mu_A\|_{\mu,q}
\vee
\|\widetilde{\boldsymbol\kappa}_A-\boldsymbol\kappa_A\|_{\kappa,q}.
\label{eq:fixed-design-block-norms}
\end{align}

For a fixed candidate design \((A,\varrho_A)\), we impose the following conditions.
\begin{assumption}
\label{ass:fixed_design}
(i) For some constants \(q>2\) and \(0<c<C<\infty\),
\(\|\psi_{O,A}(\,\cdot\,;\tau,\boldsymbol\eta_A)\|_{P_O,q}+
\|\psi_{E,A}(\,\cdot\,;\boldsymbol\eta_A,\varrho_A)\|_{P_{E,A}^{\varrho_A},q}
\le C,\) and \(V_O(A)\wedge V_E(A,\varrho_A)\ge c.\)\\
(ii) There exist constants \(\epsilon\in(0,1/2)\) and
\(0<\underline r<\overline r<\infty\) such that, for \(w\in\{0,1\}\), \(\epsilon<\rho_{w,A}(\bS_A,\bX)<1-\epsilon,\,P_*\text{-a.s.},\) and \(\underline r<r(\bX)<\overline r,\,P_E^X\text{-a.s.}\)
The main-stage estimates of \(\rho_{w,A}\) and \(r\) are clipped to
\([\epsilon,1-\epsilon]\) and \([\underline r,\overline r]\), respectively. \\
(iii) The nuisance estimates satisfy
\(\max_{k\le K_M}\|\widehat{\boldsymbol\eta}_A^{\mathrm{main},(-k)}
-\boldsymbol\eta_A\|_{\eta,2}=o_p(1),\) and
\(\max_{k\le K_M}\|\widehat{\boldsymbol\mu}_A^{\mathrm{main},(-k)}
-\boldsymbol\mu_A\|_{\mu,2}\times
\|\widehat{\boldsymbol\kappa}_A^{\mathrm{main},(-k)}
-\boldsymbol\kappa_A\|_{\kappa,2}=o_p(n^{-1/2}),\) where the norms are defined in \eqref{eq:fixed-design-block-norms}.
\end{assumption}
Assumption~\ref{ass:fixed_design} is the fixed-design counterpart of the corresponding conditions in Assumptions~\ref{ass:design_learning} and~\ref{ass:end_to_end}. Part~(i) imposes similar moment and nondegeneracy conditions, part~(ii) uses similar bounds and clipping, and part~(iii) imposes similar main-stage nuisance estimation convergence conditions.

Let \(\widehat\tau(A,\varrho_A)\) denote the cross-fitted estimator in \eqref{eq:final-estimator} evaluated at the fixed design \((A,\varrho_A)\), and let  \(\widehat\sigma_h^2(A,\varrho_A)\) denote the corresponding variance estimator similar to \eqref{eq:final-variance-estimator}. We have the following results.

\begin{lemma}[Consistency of the estimated expected cost]
\label{lem:fixed-design-cost-consistency}
For any fixed candidate design \((A,\varrho_A)\), if $|\cI_E|\to\infty$ as $n\to\infty$, then
\(
\widehat{\overline c}_A(\varrho_A)
\to_p
\overline c_A(\varrho_A)
\) as $n\to\infty.$
\end{lemma}

\begin{proof}
Since \(\{\bX_j:j\in\mathcal I_E\}\) are i.i.d. draws from \(P_E^X\), \(|\mathcal I_E|\to\infty\), and the cost functions are bounded, the law of large numbers gives
\(
\widehat{\overline c}_A(\varrho_A)
\to_p
\overline c_A(\varrho_A).
\)
\end{proof}

\begin{theorem}
\label{thm:fixed_design}
Suppose Assumptions~\ref{ass:esc_identification} and \ref{ass:fixed_design} hold,
\(\lambda_{P,b}\to0\), and \(\lambda_{P,b}b\to\infty\). Then, as $n\to\infty$,
\[
\sqrt n\{\widehat\tau(A,\varrho_A)-\tau\}
\to_d\mathcal N\bigl(0,\sigma_h^2(A,\varrho_A)\bigr),
\qquad
\frac{\widehat\sigma_h^2(A,\varrho_A)}{\sigma_h^2(A,\varrho_A)}
\to_p 1.
\]
\end{theorem}

\begin{corollary}
\label{cor:fixed-design-oracle}
Under the conditions of Theorem~\ref{thm:fixed_design}, as \(n\to\infty\),
\[
\sqrt n\{\widehat\tau^*(A,\varrho_A)-\tau\}
\to_d
\mathcal N\bigl(0,\sigma_h^2(A,\varrho_A)\bigr).
\]
\end{corollary}
Corollary~\ref{cor:fixed-design-oracle} follows directly from Theorem~\ref{thm:fixed_design}, and its proof is therefore omitted.

\subsection{Proof of Theorem~\ref{thm:fixed_design}}
\label{app:fixed_design_proofs}
Fix a candidate design \((A,\varrho_A)\), and write \(n_M=n_M(A,\varrho_A), \, P_E=P_{E,A}^{\varrho_A}, \, \varrho_{1,A}(\bX)=\varrho_A(\bX),\), and \(\varrho_{0,A}(\bX)=1-\varrho_A(\bX).\) By the uniform overlap condition imposed on \(\mathcal R_A\), both assignment probabilities are bounded away from zero. By the definition of the implemented sample size, \(n_M(A,\varrho_A)=\left\lfloor(1-\lambda_{P,b})b/\widehat{\overline c}_A(\varrho_A)\right\rfloor .\)

Lemma~\ref{lem:fixed-design-cost-consistency} implies
\(\widehat{\overline c}_A(\varrho_A)/\overline c_A(\varrho_A)\to_p1.\) Since the integer rounding error is negligible,
\[
\frac{n_M(A,\varrho_A)}
{(1-\lambda_{P,b})b}
\to_p
\frac1{\overline c_A(\varrho_A)}.
\]

Therefore,
\[
\frac n{n_M(A,\varrho_A)}
\to_p
h\overline c_A(\varrho_A).
\]
Let
\[
\mathcal F_C
=
\sigma(\mathcal D_E^X,\mathcal F_{\mathrm{pilot}})
\]
denote the sigma-field containing the information used to determine the implemented design and main-experiment sample size. Since $\mathcal F_C$ contains the full observational sample $\mathcal D_O$, it is used for conditional arguments involving the main experimental observations, but not for conditioning the observational empirical-process remainder. Define
\[
\phi_{O,A}(\bZ_{O,A})
=
\psi_{O,A}(\bZ_{O,A};\tau,\boldsymbol\eta_A),
\qquad
\phi_{E,A}(\bZ_{E,A}^{\mathrm{main}})
=
\psi_{E,A}
\left(
\bZ_{E,A}^{\mathrm{main}};\boldsymbol\eta_A,\varrho_A
\right).
\]
Then
\[
\eE_{P_O}(\phi_{O,A})=0,
\qquad
\eE_{P_E}(\phi_{E,A})=0,
\]
and
\[
\eE_{P_O}(\phi_{O,A}^2)=V_O(A),
\qquad
\eE_{P_E}(\phi_{E,A}^2)=V_E(A,\varrho_A).
\]

The following bias and continuity bounds control the effect of nuisance estimation.

\begin{lemma}
\label{lem:fixed-design-bias}
Let \(\widetilde{\boldsymbol\eta}_A\) be a nuisance-function vector as defined in \eqref{eq:tildeeta}. Suppose \(\epsilon \le \rho_{w,A},\widetilde\rho_{w,A} \le 1-\epsilon\) and \(\underline r \le r,\widetilde r \le \overline r.\) Then
\begin{equation}
\label{eq:fixed-design-bias-bound}
\begin{aligned}
\big|
\eE_{P_O}\{
\psi_{O,A}
\left(
\tau,\widetilde{\boldsymbol\eta}_A
\right)\}
+
\eE_{P_E}\{
\psi_{E,A}
\left(
\widetilde{\boldsymbol\eta}_A,\varrho_A
\right)\}
\big|
\le
C
\left\|
\widetilde{\boldsymbol\mu}_A-\boldsymbol\mu_A
\right\|_{\mu,2}
\left\|
\widetilde{\boldsymbol\kappa}_A-\boldsymbol\kappa_A
\right\|_{\kappa,2},
\end{aligned}
\end{equation}
where \(C<\infty\) may depend on \(A\), \(\varrho_A\), and the clipping bounds
but not on \(\widetilde{\boldsymbol\eta}_A\).
\end{lemma}

\begin{proof}
Define
\(\mathcal M_A \left( \widetilde{\boldsymbol\mu}_A, \widetilde{\boldsymbol\kappa}_A \right) = \eE_{P_O} \{\psi_{O,A} \left( \tau,\widetilde{\boldsymbol\eta}_A \right)\} + \eE_{P_E} \{\psi_{E,A} \left( \widetilde{\boldsymbol\eta}_A,\varrho_A \right)\}.\)
The ESC moment and its double-robust structure imply
\(\mathcal M_A \left( \boldsymbol\mu_A,\boldsymbol\kappa_A \right) = \mathcal M_A \left( \widetilde{\boldsymbol\mu}_A,\boldsymbol\kappa_A \right) = \mathcal M_A \left( \boldsymbol\mu_A,\widetilde{\boldsymbol\kappa}_A \right) =0.\)

Let \(\Delta\mu_{w,A} = \widetilde\mu_{w,A}-\mu_{w,A}\) and                            \(\Delta\overline\mu_{w,A} = \widetilde{\overline\mu}_{w,A}-\overline\mu_{w,A}.\) Subtracting the preceding zero-valued moments gives
\[
\begin{aligned}
&
\mathcal M_A
\left(
\widetilde{\boldsymbol\mu}_A,
\widetilde{\boldsymbol\kappa}_A
\right)
\\
=&
\sum_{w=0}^1
(2w-1)
\eE_{P_O}
\left[
\mathbbm 1\{W=w\}
\Delta\mu_{w,A}
\left(
\frac{1}{\rho_{w,A}}
-
\frac{1}{\widetilde\rho_{w,A}}
\right)
\right]
\\
&+
\sum_{w=0}^1
(2w-1)
\eE_{P_E}
\left[
(\widetilde r-r)
\frac{\mathbbm 1\{W=w\}}{\varrho_{w,A}(\bX)}
\left(
\Delta\mu_{w,A}
-
\Delta\overline\mu_{w,A}
\right)
\right].
\end{aligned}
\]
The weighting bounds imply \(\left| \rho_{w,A}^{-1} - \widetilde\rho_{w,A}^{-1} \right| \le C \left| \widetilde\rho_{w,A}-\rho_{w,A} \right|,\) while                  \(\varrho_{w,A}^{-1}\) is bounded by the uniform overlap condition imposed on \(\mathcal R_A\). The result follows from the Cauchy-Schwarz inequality and the norm definitions in \eqref{eq:fixed-design-block-norms}.
\end{proof}

\begin{lemma}
\label{lem:fixed-design-score-continuity}
Under Assumption~\ref{ass:fixed_design}(i), suppose a possibly random nuisance collection \(\widetilde{\boldsymbol\eta}_A\) satisfies the weighting bounds in Lemma~\ref{lem:fixed-design-bias} and \(\left\| \widetilde{\boldsymbol\eta}_A-\boldsymbol\eta_A \right\|_{\eta,2} = o_p(1).\)
Then
\[
\left\|
\psi_{O,A}
\left(
\tau,\widetilde{\boldsymbol\eta}_A
\right)
-
\psi_{O,A}
\left(
\tau,\boldsymbol\eta_A
\right)
\right\|_{P_O,2}+
\left\|
\psi_{E,A}
\left(
\widetilde{\boldsymbol\eta}_A,\varrho_A
\right)
-
\psi_{E,A}
\left(
\boldsymbol\eta_A,\varrho_A
\right)
\right\|_{P_E,2}
=
o_p(1).
\]
\end{lemma}

\begin{proof}
For \(w\in\{0,1\}\), define
\(R_{O,w} = \mathbbm 1\{W=w\}\{Y-\mu_{w,A}(\bS_A,\bX)\}/\rho_{w,A}(\bS_A,\bX),\)
and \(B_A(\bX) = \overline\mu_{1,A}(\bX) - \overline\mu_{0,A}(\bX) -\tau.\) The observational oracle score satisfies \(\phi_{O,A}=R_{O,1}-R_{O,0}+B_A.\) Since the residual terms have conditional mean zero given \(\bX\), \(B_A(\bX) = \eE_{P_O} \left( \phi_{O,A}\mid\bX \right).\) Conditional Jensen's inequality, mutual exclusivity of the treatment arms, and Assumption~\ref{ass:fixed_design}(i) imply
\begin{equation}
\label{eq:fixed-design-observational-arm-moments}
\max_{w\in\{0,1\}}
\|R_{O,w}\|_{P_O,q}
\le 2C.
\end{equation}

Similarly, define
\(R_{E,w} = r(\bX) \mathbbm 1\{W=w\}\varrho_{w,A}(\bX)^{-1} \left\{\mu_{w,A}(\bS_A,\bX) - \overline\mu_{w,A}(\bX) \right\}.\) Since \(\phi_{E,A}=R_{E,1}-R_{E,0}\), mutual exclusivity and Assumption~\ref{ass:fixed_design}(i) give
\begin{equation}
\label{eq:fixed-design-experimental-arm-moments}
\max_{w\in\{0,1\}}
\|R_{E,w}\|_{P_E,q}
\le C.
\end{equation}

For the observational score, the armwise perturbation satisfies
\begin{equation}
\label{eq:fixed-design-observational-perturbation}
\begin{aligned}
&
\mathbbm 1\{W=w\}
\left(
\frac{Y-\widetilde\mu_{w,A}}
{\widetilde\rho_{w,A}}
-
\frac{Y-\mu_{w,A}}
{\rho_{w,A}}
\right)
\\
=&
-
\frac{
\mathbbm 1\{W=w\}
(\widetilde\mu_{w,A}-\mu_{w,A})
}{
\widetilde\rho_{w,A}
}
\\
&+
\mathbbm 1\{W=w\}
(Y-\mu_{w,A})
\left(
\frac1{\widetilde\rho_{w,A}}
-
\frac1{\rho_{w,A}}
\right).
\end{aligned}
\end{equation}
The first term is \(o_p(1)\) in \(L_2(P_O)\) by nuisance consistency and bounded inverse weights.

Let \(a=2q/(q-2)\), so that \(1/2=1/q+1/a\). Because the clipped weighting differences are uniformly bounded and converge to zero in \(L_2\), interpolation gives convergence to zero in \(L_a\). H{\"o}lder's inequality and
\eqref{eq:fixed-design-observational-arm-moments} then show that the second term in \eqref{eq:fixed-design-observational-perturbation} is \(o_p(1)\) in \(L_2(P_O)\). The perturbations involving \(\overline\mu_{w,A}\) are controlled by
\eqref{eq:fixed-design-block-norms}.

For the experimental score,
\begin{equation}
\label{eq:fixed-design-experimental-perturbation}
\begin{aligned}
&
\widetilde r
\frac{\mathbbm 1\{W=w\}}{\varrho_{w,A}}
\left(
\widetilde\mu_{w,A}
-
\widetilde{\overline\mu}_{w,A}
\right)
-
r
\frac{\mathbbm 1\{W=w\}}{\varrho_{w,A}}
\left(
\mu_{w,A}
-
\overline\mu_{w,A}
\right)
\\
=&
\widetilde r
\frac{\mathbbm 1\{W=w\}}{\varrho_{w,A}}
\left\{
(\widetilde\mu_{w,A}-\mu_{w,A})
-
(\widetilde{\overline\mu}_{w,A}
-\overline\mu_{w,A})
\right\}
\\
&+
(\widetilde r-r)
\frac{\mathbbm 1\{W=w\}}{\varrho_{w,A}}
\left(
\mu_{w,A}-\overline\mu_{w,A}
\right).
\end{aligned}
\end{equation}
The first term is \(o_p(1)\) in \(L_2(P_E)\) by nuisance consistency and bounded weights. The lower bound on \(r\), together with \eqref{eq:fixed-design-experimental-arm-moments}, gives \(\left\| \mathbbm 1\{W=w\}\varrho_{w,A}^{-1} \left( \mu_{w,A}-\overline\mu_{w,A} \right) \right\|_{P_E,q} \le C.\)
The same interpolation and H{\"o}lder argument therefore controls the second term in \eqref{eq:fixed-design-experimental-perturbation}. Summing over the two arms proves the claimed \(L_2\)-continuity.
\end{proof}

\begin{proof}[Proof of Theorem~\ref{thm:fixed_design}]
Let \(I_{O,k}\) and \(I_{E,k}\) denote the observational and experimental evaluation folds, and write \(\widehat{\boldsymbol\eta}_{A,k}= \widehat{\boldsymbol\eta}_A^{\mathrm{main},(-k)}.\)

The weighting components of \(\widehat{\boldsymbol\eta}_{A,k}\) satisfy the bounds in Lemma~\ref{lem:fixed-design-bias} by \eqref{eq:propensity-clipping} and
\eqref{eq:density-ratio-clipping}. Assumption \ref{ass:fixed_design}(ii) ensures that clipping does not alter the population nuisance functions.

For clarity, suppose first that the folds have equal sizes. For approximately equal folds whose sizes differ by at most one, replacing fold-size-weighted averages by the \(K_M^{-1}\)-weighted averages in \eqref{eq:final-estimator} contributes         \(O_p(n^{-1}+n_M^{-1}) = o_p(n^{-1/2}),\) because \(n/n_M\) converges to a finite positive constant.

Since the observational score is affine in \(\tau\) with derivative \(-1\), the estimating equation gives
\[
\widehat\tau(A,\varrho_A)-\tau
=
\frac1{K_M}
\sum_{k=1}^{K_M}
\Big[
\eE_{\widehat P_{O,A,k}^{\mathrm{main}}}
\{\psi_{O,A}
\left(
\tau,\widehat{\boldsymbol\eta}_{A,k}
\right)\}
+
\eE_{\widehat P_{E,A,k}^{\mathrm{main}}}
\{\psi_{E,A}
\left(
\widehat{\boldsymbol\eta}_{A,k},\varrho_A
\right)\}
\Big]
+
o_p(n^{-1/2}).
\]

Define
\[
\Delta_{O,k}
=
\psi_{O,A}
\left(
\tau,\widehat{\boldsymbol\eta}_{A,k}
\right)
-\phi_{O,A},
\qquad
\Delta_{E,k}
=
\psi_{E,A}
\left(
\widehat{\boldsymbol\eta}_{A,k},\varrho_A
\right)
-\phi_{E,A}.
\]
Adding and subtracting their population expectations yields
\[
\begin{aligned}
\widehat\tau(A,\varrho_A)-\tau
=&
\eE_{\widehat P_{O,A}}(\phi_{O,A})
+
\eE_{\widehat P_{E,A}^{\mathrm{main}}}(\phi_{E,A})
\\
&+
\frac1{K_M}
\sum_{k=1}^{K_M}
\left\{
\eE_{\widehat P_{O,A,k}^{\mathrm{main}}}(\Delta_{O,k}) - \eE_{P_O}(\Delta_{O,k})
+
\eE_{\widehat P_{E,A,k}^{\mathrm{main}}}(\Delta_{E,k}) - \eE_{P_E}(\Delta_{E,k})
\right\}
\\
&+
\frac1{K_M}
\sum_{k=1}^{K_M}
\left\{
\eE_{P_O}(\Delta_{O,k})
+
\eE_{P_E}(\Delta_{E,k})
\right\}
+
o_p(n^{-1/2}).
\end{aligned}
\]
Let $\mathcal T_k^{\mathrm{main}}$ denote the main-stage training samples used to construct $\widehat{\boldsymbol\eta}_{A,k}$, consisting of the observational and main-experimental observations outside the corresponding evaluation folds $I_{O,k}$ and $I_{E,k}$.
For the observational empirical remainder, condition on \(
\mathcal G_{O,k}
=
\sigma(\mathcal D_E^X,\mathcal T_k^{\mathrm{main}}).
\)
This sigma-field fixes the implemented sample size $n_M(A,\varrho_A)$ through $\mathcal D_E^X$ and makes the nuisance estimates fixed, while leaving the observational evaluation fold unconditioned. Since the observational sample is independent of the experimental samples, the observations in $I_{O,k}$ remain i.i.d. from $P_O$ under this conditioning. Conditional Chebyshev inequalities and
Lemma~\ref{lem:fixed-design-score-continuity} therefore give
\[
\eE_{\widehat P_{O,A,k}^{\mathrm{main}}}(\Delta_{O,k})
-\eE_{P_O}(\Delta_{O,k})
=o_p(n^{-1/2}).
\]
For the experimental empirical remainder, condition on $\mathcal F_C$ and the main-experimental training observations outside $I_{E,k}$. The observations in $I_{E,k}$ remain conditionally i.i.d. under $P_{E,A}^{\varrho_A}$, while the implemented sample
size and corresponding nuisance estimates are fixed. Conditional Chebyshev inequalities and Lemma~\ref{lem:fixed-design-score-continuity} consequently give
\[
\eE_{\widehat P_{E,A,k}^{\mathrm{main}}}(\Delta_{E,k})
-\eE_{P_E}(\Delta_{E,k})
=o_p(n_M^{-1/2}).
\]
Since \(n/n_M(A,\varrho_A)\to_p h\overline c_A(\varrho_A),\) we have \(n_M\asymp n\) in probability. The entire empirical-process term is \(o_p(n^{-1/2})\).

Lemma~\ref{lem:fixed-design-bias} and Assumption~\ref{ass:fixed_design}(iii) imply, uniformly over \(k\le K_M\), \(\left|\eE_{P_O}(\Delta_{O,k})+
\eE_{P_E}(\Delta_{E,k})\right|=o_p(n^{-1/2}).\)
Consequently,
\begin{equation}
\label{eq:fixed-design-asymptotic-expansion}
\widehat\tau(A,\varrho_A)-\tau
=
\frac1n
\sum_{i\in\mathcal I_O}
\phi_{O,A}(\bZ_{O,A,i})
+
\frac1{n_M}
\sum_{j\in\mathcal I_M}
\phi_{E,A}(\bZ_{E,A,j}^{\mathrm{main}})
+
o_p(n^{-1/2}).
\end{equation}
\begingroup

The two leading averages in \eqref{eq:fixed-design-asymptotic-expansion} equal $\widehat\tau^*(A,\varrho_A)-\tau$, and hence
\[
\sqrt n\{
\widehat\tau(A,\varrho_A)
-\widehat\tau^*(A,\varrho_A)
\}=o_p(1).
\]
Define
\[
U_n=\frac1{\sqrt n}
\sum_{i\in\mathcal I_O}\phi_{O,A}(\bZ_{O,A,i}),
\qquad
T_n=\frac{\sqrt n}{n_M}
\sum_{j\in\mathcal I_M}
\phi_{E,A}(\bZ_{E,A,j}^{\mathrm{main}}).
\]
The observational observations are i.i.d., and Assumption~\ref{ass:fixed_design}(i) gives \(U_n\to_d\mathcal N\bigl(0,V_O(A)\bigr).\)

Conditional on $\mathcal F_C$, $n_M$ is fixed and the main-experiment observations are i.i.d. under $P_{E,A}^{\varrho_A}$. Their oracle scores have conditional mean zero and variance $V_E(A,\varrho_A)$. The conditional Lyapunov ratio is
\[
n_M^{1-q/2}
\frac{
\eE_{P_E}\bigl|\phi_{E,A}\bigr|^q
}{
V_E(A,\varrho_A)^{q/2}
}
\to_p0,
\]
since $q>2$, $n_M\to_p\infty$, and $V_E(A,\varrho_A)$ is bounded away from zero.
Together with $n/n_M\to_p h\overline c_A(\varrho_A)$, the conditional central limit theorem implies that, for every $t\in\mathbb R$,
\[
\eE\bigl\{\exp(itT_n)\mid\mathcal F_C\bigr\}
\to_p
\exp\left\{
-\frac{t^2}{2}
h\overline c_A(\varrho_A)V_E(A,\varrho_A)
\right\}.
\]
These conditional characteristic functions are bounded in absolute value by one, so the convergence also holds in $L_1$.

Because $U_n$ is $\mathcal F_C$-measurable, iterated expectations give
\[
\begin{aligned}
\eE\bigl[\exp\{it(U_n+T_n)\}\bigr]
&=
\eE\left[
\exp(itU_n)
\eE\bigl\{\exp(itT_n)\mid\mathcal F_C\bigr\}
\right]\\
&\longrightarrow
\exp\left\{
-\frac{t^2}{2}
\left[
V_O(A)
+h\overline c_A(\varrho_A)V_E(A,\varrho_A)
\right]
\right\}.
\end{aligned}
\]
Thus, $U_n+T_n\to_d\mathcal N\bigl(0,\sigma_h^2(A,\varrho_A)\bigr)$ as $n\to\infty$. Combining this limit with \eqref{eq:fixed-design-asymptotic-expansion}
and Slutsky's theorem yields
\[
\sqrt n\{\widehat\tau(A,\varrho_A)-\tau\}
\to_d
\mathcal N\bigl(0,\sigma_h^2(A,\varrho_A)\bigr).
\]

\endgroup

It remains to establish consistency of the variance estimator. First,
\eqref{eq:fixed-design-asymptotic-expansion} implies \(\widehat\tau(A,\varrho_A)-\tau=o_p(1).\) Let \(\widehat\psi_{O,i}^{\mathrm{main}}\) and
\(\widehat\psi_{E,j}^{\mathrm{main}}\) denote the cross-fitted estimates of the EIF components for this fixed pair, evaluated at \(\widehat\tau(A,\varrho_A)\) and the corresponding nuisance fits, as in Appendix~\ref{app:main-variance}.

For \(i\in I_{O,k}\), define \(\widetilde\psi_{O,i}^{\mathrm{main}} = \psi_{O,A} \left( \bZ_{O,A,i};\tau,\widehat{\boldsymbol\eta}_{A,k} \right).\) Because the observational score is affine in \(\tau\), \(\widehat\psi_{O,i}^{\mathrm{main}} - \phi_{O,A}(\bZ_{O,A,i}) = \widetilde\psi_{O,i}^{\mathrm{main}} - \phi_{O,A}(\bZ_{O,A,i}) - \{\widehat\tau(A,\varrho_A)-\tau\}.\) For the observational component, conditional Markov inequalities are applied conditional on $\mathcal D_E^X$ and the corresponding main-stage training samples, excluding the observational evaluation fold. Lemma~\ref{lem:fixed-design-score-continuity} and cross-fitting then give \(n^{-1} \sum_{i\in\mathcal I_O} \left\{ \widehat\psi_{O,i}^{\mathrm{main}} - \phi_{O,A}(\bZ_{O,A,i}) \right\}^2 = o_p(1).\) For the experimental component, we condition on $\mathcal F_C$ and the corresponding main-experimental training samples, excluding the experimental evaluation fold. The analogous argument gives \(n_M^{-1} \sum_{j\in\mathcal I_M} \left\{ \widehat\psi_{E,j}^{\mathrm{main}} - \phi_{E,A}(\bZ_{E,A,j}^{\mathrm{main}}) \right\}^2 = o_p(1).\)

The Cauchy-Schwarz inequality, the laws of large numbers for the oracle scores, and the preceding approximations together imply that
\begin{equation}
\label{eq:fixed-design-component-variance-consistency}
\widehat V_O^{\mathrm{main}}(A)
\to_p
V_O(A),
\qquad
\widehat V_E^{\mathrm{main}}(A,\varrho_A)
\to_p
V_E(A,\varrho_A).
\end{equation}
Using \eqref{eq:final-variance-estimator}, \eqref{eq:fixed-design-component-variance-consistency}, and Lemma~\ref{lem:fixed-design-cost-consistency},
we have \(n/n_M(A,\varrho_A)\to_p h\overline c_A(\varrho_A).\)
\[
\begin{aligned}
&
\widehat\sigma_h^2(A,\varrho_A)
-
\sigma_h^2(A,\varrho_A)
\\
={}&
\{
\widehat V_O^{\mathrm{main}}(A)-V_O(A)
\}
\\
&+
\frac n{n_M(A,\varrho_A)}
\{
\widehat V_E^{\mathrm{main}}(A,\varrho_A)
-
V_E(A,\varrho_A)
\}
\\
&+
\left\{
\frac n{n_M(A,\varrho_A)}
-
h\overline c_A(\varrho_A)
\right\}
V_E(A,\varrho_A).
\end{aligned}
\]
Since Assumption~\ref{ass:fixed_design}(i) implies \(\sigma_h^2(A,\varrho_A)\ge V_O(A)\ge c\), \(\widehat\sigma_h^2(A,\varrho_A)/\sigma_h^2(A,\varrho_A) \to_p 1.\) 
\end{proof}

\section{Proofs of main theoretical results}
\label{app:proof}
\subsection{Proof of Theorem~\ref{thm:design_learning}}
\label{app:design_learning_proofs}

Under the conditions of Theorem~\ref{thm:design_learning}, recall that                 \(Q_A(\varrho_A) = \overline c_A(\varrho_A)V_E(A,\varrho_A)\) and \(\widehat Q_A(\varrho_A) = \widehat{\overline c}_A(\varrho_A) \widehat V_E^{\mathrm{pilot}}(A,\varrho_A).\) By \eqref{eq:population-design-criterion} and \eqref{eq:plan-v},
\(V_n(A,\varrho_A) = V_O(A)+h_nQ_A(\varrho_A),\) and                                   \(\widehat V^{\mathrm{pilot}}_n(A,\varrho_A) = \widehat V_O^{\mathrm{pilot}}(A) + h_n\widehat Q_A(\varrho_A).\) 

\begin{lemma}[Consistency of the estimated design criterion]
\label{lem:planning_component_consistency}
Under the conditions of Theorem~\ref{thm:design_learning},
\begin{equation}
\label{eq:planning-vo-consistency}
\max_{A\in\mathcal A}
\left|
\widehat V_O^{\mathrm{pilot}}(A)-V_O(A)
\right|
=
o_p(1),
\end{equation}
\begin{equation}
\label{eq:planning-cost-consistency}
\max_{A\in\mathcal A}
\sup_{\varrho_A\in\mathcal R_A}
\left|
\widehat{\overline c}_A(\varrho_A)
-
\overline c_A(\varrho_A)
\right|
=
o_p(1),
\end{equation}
and
\begin{equation}
\label{eq:planning-ve-consistency}
\max_{A\in\mathcal A}
\sup_{\varrho_A\in\mathcal R_A}
\left|
\widehat V_E^{\mathrm{pilot}}(A,\varrho_A)
-
V_E(A,\varrho_A)
\right|
=
o_p(1).
\end{equation}
Consequently,
\begin{equation}
\label{eq:planning-q-consistency}
\max_{A\in\mathcal A}
\sup_{\varrho_A\in\mathcal R_A}
\left|
\widehat Q_A(\varrho_A)-Q_A(\varrho_A)
\right|
=
o_p(1).
\end{equation}
\end{lemma}

\begin{proof}
Because \(\mathcal A\) and \(K_P\) are finite, it suffices to prove the claims for a fixed \(A\in\mathcal A\) and \(k\le K_P\).

For \(w\in\{0,1\}\), define \(U_{w,A}(\bs,\bx) = r(\bx) \left\{ \mu_{w,A}(\bs,\bx) - \overline\mu_{w,A}(\bx) \right\},\) and abbreviate \(U_{w,A} = U_{w,A}(\bS_A,\bX)\) when evaluated on a pilot unit.

Under a candidate treatment-assignment rule \(\varrho_A\), treatment-arm mutual exclusivity and \eqref{eq:experimental-score} together give that
\[
\begin{aligned}
\eE_{P_{E,A}^{\varrho_A}}
\{
|
\psi_{E,A}(\,\cdot\,;\boldsymbol\eta_A,\varrho_A)
|^q
\}
=&
\eE_{P_*}
[
\varrho_A(\bX)^{1-q}
|
U_{1,A}\bigl(\bS_A(1),\bX\bigr)
|^q
\\
&+
\{1-\varrho_A(\bX)\}^{1-q}
|
U_{0,A}\bigl(\bS_A(0),\bX\bigr)
|^q\mid G=E
].
\end{aligned}
\]
Under the balanced pilot assignment,
\[\eE_{P_{E,A}^{\varrho_{\mathrm{pilot}}}}\left[\mathbbm 1\{W=1\}|U_{1,A}|^q\right]=\eE_{P_*}\left\{\left|U_{1,A}\bigl(\bS_A(1),\bX\bigr)\right|^q\mid G=E\right\}/2,\] and the analogous identity holds for the control arm. Assumption \ref{ass:design_learning}(ii) therefore implies
\begin{equation}
\label{eq:planning-arm-residual-moments}
\max_{A\in\mathcal A,\,w\in\{0,1\}}
\left\|
\mathbbm 1\{W=w\}U_{w,A}
\right\|_{P_{E,A}^{\varrho_{\mathrm{pilot}}},q}
\le C.
\end{equation}

For an evaluation fold \(k\), define \(\widehat U_{w,A,k} = \widehat r^{\mathrm{pilot},(-k)}(\bX) \left\{ \widehat\mu_{w,A}^{\mathrm{pilot},(-k)} (\bS_A,\bX) - \widehat{\overline\mu}_{w,A}^{\mathrm{pilot},(-k)} (\bX) \right\}.\) Assumption~\ref{ass:design_learning}(i) and (v), the score perturbation identities in \eqref{eq:fixed-design-observational-perturbation} and \eqref{eq:fixed-design-experimental-perturbation}, and \eqref{eq:planning-arm-residual-moments} imply
\begin{equation}
\label{eq:planning-score-continuity}
\begin{aligned}
&
\max_{A\in\mathcal A,\,k\le K_P}
\left\|
\psi_{O,A}
\left(
\,\cdot\,;
\tau,
\widehat{\boldsymbol\eta}_A^{\mathrm{pilot},(-k)}
\right)
-
\psi_{O,A}
\left(
\,\cdot\,;
\tau,\boldsymbol\eta_A
\right)
\right\|_{P_O,2}
=
o_p(1),
\\
&
\max_{
A\in\mathcal A,\,
k\le K_P,
w\in\{0,1\}
}
\left\|
\mathbbm 1\{W=w\}
\left(
\widehat U_{w,A,k}-U_{w,A}
\right)
\right\|_{P_{E,A}^{\varrho_{\mathrm{pilot}}},2}
=
o_p(1).
\end{aligned}
\end{equation}
Indeed, if \(a=2q/(q-2), \, 1/2=1/q+1/a,\) then interpolation between \(L_2\) and      \(L_\infty\) gives convergence of the clipped weighting errors in \(L_a\). H{\"o}lder's inequality and the \(L_q\) bounds above then establish
\eqref{eq:planning-score-continuity}.

Use the pilot target estimate \(\widehat\tau_A^{\mathrm{pilot}}\) and the cross-fitted observational components \(\widehat\psi_{O,A,i}^{\mathrm{pilot}}\) from Appendix~\ref{app:planning-nuisance}. An overbar denotes their sample average.
We first prove \eqref{eq:planning-vo-consistency}. For \(i\in I_{O,k}^{P}\), define \(\widetilde\psi_{O,A,i}^{\mathrm{pilot}} = \psi_{O,A} \left( Y_i,W_i,\bS_{i,A},\bX_i; \tau, \widehat{\boldsymbol\eta}_A^{\mathrm{pilot},(-k)} \right).\) Because the observational score is affine in its target argument,
\(\widehat\psi_{O,A,i}^{\mathrm{pilot}} = \widetilde\psi_{O,A,i}^{\mathrm{pilot}} - \left( \widehat\tau_A^{\mathrm{pilot}}-\tau \right).\)
The last term remains the same for all observations and disappears under
empirical centering:
\(\widehat\psi_{O,A,i}^{\mathrm{pilot}} - \overline{\widehat\psi}_{O,A}^{\mathrm{pilot}} = \widetilde\psi_{O,A,i}^{\mathrm{pilot}} - \overline{\widetilde\psi}_{O,A}^{\mathrm{pilot}}.\)

Conditional on the corresponding training observations, cross-fitting makes the evaluation observations independent of the fold-specific nuisance estimates. Therefore, \eqref{eq:planning-score-continuity} and conditional Markov inequalities imply that replacing the oracle observational score by the cross-fitted score changes its empirical first and second moments by \(o_p(1)\). The law of large numbers and the definition of \(V_O(A)\) then give \(\widehat V_O^{\mathrm{pilot}}(A) = V_O(A)+o_p(1).\) Finiteness of \(\mathcal A\) proves \eqref{eq:planning-vo-consistency}.

The expected cost per unit conditional on $\bX$ is \(c_0(A,\bX)+\{c_1(A,\bX)-c_0(A,\bX)\}\varrho_A(\bX).\) For each $A\in\mathcal A$, the VC-subgraph condition on
$\mathcal R_A$ and boundedness of the cost functions imply that the corresponding class is Glivenko--Cantelli under $P_E^X$. Since $\mathcal A$ is finite,
$\{\bX_j:j\in\mathcal I_E\}$ are i.i.d. from $P_E^X$, and $|\mathcal I_E|\to\infty$, the uniform law of large numbers gives \eqref{eq:planning-cost-consistency}.

It remains to establish \eqref{eq:planning-ve-consistency}. Under the balanced pilot randomization, define \(H_{A,\varrho_A} = 2W U_{1,A}^2/\varrho_A(\bX) + 2(1-W) U_{0,A}^2/\{1-\varrho_A(\bX)\}.\) A change of assignment measure gives
\(\eE_{P_{E,A}^{\varrho_{\mathrm{pilot}}}}\left(H_{A,\varrho_A}\right)=\eE_{P_{E,A}^{\varrho_A}}\left\{
\psi_{E,A}^2\left(\,\cdot\,;\boldsymbol\eta_A,\varrho_A\right)\right\}=V_E(A,\varrho_A).\) By the uniform overlap condition imposed on \(\mathcal R_A\),
\(\sup_{\varrho_A\in\mathcal R_A} |H_{A,\varrho_A}| \le 2\epsilon_\varrho^{-1} \left\{ WU_{1,A}^2+(1-W)U_{0,A}^2 \right\}.\) \eqref{eq:planning-arm-residual-moments} implies that this envelope belongs to \(L_{q/2}\), where \(q/2>1\). The inverse maps appearing in \(H_{A,\varrho_A}\) are Lipschitz on \([\epsilon_\varrho,1-\epsilon_\varrho]\). Hence \(\{H_{A,\varrho_A}:\varrho_A\in\mathcal R_A\}\) is a measurable Glivenko-Cantelli class, and \(\sup_{\varrho_A\in\mathcal R_A} \left| \eE_{\widehat P_{E,A_P}^{\mathrm{pilot}}}(H_{A,\varrho_A}) - V_E(A,\varrho_A) \right| = o_p(1).\)

To bound the error from nuisance-function estimation, define
\(D_{A,k} = \epsilon_\varrho^{-1} \sum_{w=0}^1 \mathbbm 1\{W=w\} \left| \widehat U_{w,A,k}-U_{w,A} \right|.\) The second relation in \eqref{eq:planning-score-continuity} gives 
\[
\max_{A\in\mathcal A,\,k\le K_P} \|D_{A,k}\|_{P_{E,A}^{\varrho_{\mathrm{pilot}}},2} = o_p(1).
\]
For fold \(k\), write \(\widehat\psi_{E,A,k}^{\mathrm{pilot}}(\,\cdot\,;\varrho_A)=\psi_{E,A}(\,\cdot\,;\widehat{\boldsymbol\eta}_A^{\mathrm{pilot},(-k)},\varrho_A)\). Uniformly over \(\varrho_A\in\mathcal R_A\), we have \(\left| \widehat\psi_{E,A,k}^{\mathrm{pilot}}(\varrho_A) - \psi_{E,A}(\boldsymbol\eta_A,\varrho_A) \right| \le D_{A,k}.\) Moreover,                       \(\sup_{\varrho_A\in\mathcal R_A} \left| \psi_{E,A}(\boldsymbol\eta_A,\varrho_A) \right| \le \epsilon_\varrho^{-1} \left\{ W|U_{1,A}|+(1-W)|U_{0,A}| \right\} =: G_A,\)
where \(\|G_A\|_{P_{E,A}^{\varrho_{\mathrm{pilot}}},2}\le C\).

For a generic pilot observation \((W,\bX,\bS_A)\), define \(\omega_A^{\mathrm{pilot}}(\varrho_A) =2[W\varrho_A(\bX)+(1-W)\{1-\varrho_A(\bX)\}]\). These importance weights are uniformly bounded over \(\varrho_A\in\mathcal R_A\). Using \(|a^2-b^2| \le |a-b|(|a|+|b|),\) the Cauchy-Schwarz inequality, and conditional Markov inequalities, we obtain
\[
\max_{A\in\mathcal A,\,k\le K_P}
\sup_{\varrho_A\in\mathcal R_A}
\eE_{\widehat P_{E,A_P,k}^{\mathrm{pilot}}}
\left\{
\omega_A^{\mathrm{pilot}}(\varrho_A)
\left|
\widehat\psi_{E,A,k}^{\mathrm{pilot}}(\varrho_A)^2
-
\psi_{E,A}(\boldsymbol\eta_A,\varrho_A)^2
\right|
\right\}
=
o_p(1).
\]
Combining this relation with the preceding uniform law of large numbers proves
\eqref{eq:planning-ve-consistency}.

Finally, the cost and experimental variance components are uniformly bounded under Assumption~\ref{ass:design_learning}(ii). Since
\[
\widehat Q_A(\varrho_A)-Q_A(\varrho_A)
=
\left\{
\widehat{\overline c}_A(\varrho_A)
-
\overline c_A(\varrho_A)
\right\}
\widehat V_E^{\mathrm{pilot}}(A,\varrho_A)
+
\overline c_A(\varrho_A)
\left\{
\widehat V_E^{\mathrm{pilot}}(A,\varrho_A)
-
V_E(A,\varrho_A)
\right\},
\]
equations \ref{eq:planning-cost-consistency} and \ref{eq:planning-ve-consistency} prove \eqref{eq:planning-q-consistency}.
\end{proof}

\begin{lemma}
\label{lem:planning-criterion-consistency}
Under the conditions of Theorem~\ref{thm:design_learning},
\begin{equation*}
\max_{A\in\mathcal A}
\sup_{\varrho_A\in\mathcal R_A}
\left|
\widehat V^{\mathrm{pilot}}_n(A,\varrho_A)
-
\sigma_h^2(A,\varrho_A)
\right|
=
o_p(1).
\end{equation*}
\end{lemma}

\begin{proof}
By \eqref{eq:plan-v}, \eqref{eq:population-design-criterion}, and \eqref{eq:fixed-design-asymptotic-variance},
\[
\left|
\widehat V^{\mathrm{pilot}}_n(A,\varrho_A)
-
\sigma_h^2(A,\varrho_A)
\right|
\le
\left|
\widehat V_O^{\mathrm{pilot}}(A)-V_O(A)
\right|
+
h_n
\left|
\widehat Q_A(\varrho_A)-Q_A(\varrho_A)
\right|
+
|h_n-h|\,Q_A(\varrho_A).
\]
Assumption~\ref{ass:design_learning}(ii) implies
\(\max_{A\in\mathcal A} \sup_{\varrho_A\in\mathcal R_A} Q_A(\varrho_A) <\infty.\)
Since \(h_n\to h\), the sequence \(h_n\) is bounded. The result therefore follows from \eqref{eq:planning-vo-consistency}, \eqref{eq:planning-q-consistency}, and
\eqref{eq:relative-budget-ratio}.
\end{proof}

\begin{lemma}[Consistency of the treatment-assignment rules]
\label{lem:planning-rule-consistency}
Under the conditions of Theorem~\ref{thm:design_learning},
\begin{equation}
\label{eq:planning-rule-consistency}
\max_{A\in\mathcal A}
\left\|
\widehat\varrho_A-\varrho_A^*
\right\|_{P_E^X,2}
=
o_p(1).
\end{equation}
\end{lemma}

\begin{proof}
Fix \(A\in\mathcal A\), and define
\(s_{A,b} = \sup_{\varrho_A\in\mathcal R_A} \left| \widehat Q_A(\varrho_A)-Q_A(\varrho_A) \right|.\) By \eqref{eq:planning-q-consistency},
\(\max_{A\in\mathcal A}s_{A,b}=o_p(1).\) Assumption~\ref{ass:design_learning}(iii) implies \(Q_A(\widehat\varrho_A)-Q_A(\varrho_A^*) \le 2s_{A,b}+\xi_{A,b}.\)

For every \(\varepsilon>0\), compactness of \(\mathcal R_A\), continuity of \(Q_A\), and uniqueness of \(\varrho_A^*\) imply
\[
\Delta_A(\varepsilon)
:=
\inf_{
\varrho_A\in\mathcal R_A,
\|\varrho_A-\varrho_A^*\|_{P_E^X,2}
\ge\varepsilon
}
\left\{
Q_A(\varrho_A)-Q_A(\varrho_A^*)
\right\}
>0.
\]
Consequently,
\(\eP \left( \left\| \widehat\varrho_A-\varrho_A^* \right\|_{P_E^X,2} \ge\varepsilon \right) \le \eP \left( 2s_{A,b}+\xi_{A,b} \ge \Delta_A(\varepsilon) \right) \to0.\) Because \(\mathcal A\) is finite and \(\max_A\xi_{A,b}=o_p(1)\), the convergence is uniform over \(A\in\mathcal A\), proving \eqref{eq:planning-rule-consistency}.
\end{proof}

\begin{proof}[Proof of Theorem~\ref{thm:design_learning}]
Let
\(e_b = \max_{A\in\mathcal A} \sup_{\varrho_A\in\mathcal R_A} \left| \widehat V^{\mathrm{pilot}}_n(A,\varrho_A) - \sigma_h^2(A,\varrho_A) \right|.\)
Lemma~\ref{lem:planning-criterion-consistency} gives \(e_b=o_p(1)\).

By Lemma~\ref{lem:planning-rule-consistency}, continuity of \(Q_A\), and finiteness of \(\mathcal A\), \(\max_{A\in\mathcal A} \left| Q_A(\widehat\varrho_A)-Q_A(\varrho_A^*) \right| = o_p(1).\) Because \(\sigma_h^2(A,\varrho_A) = V_O(A)+hQ_A(\varrho_A),\) it follows that \(\max_{A\in\mathcal A} \left| \sigma_h^2(A,\widehat\varrho_A) - \sigma_h^2(A,\varrho_A^*) \right| = o_p(1).\)
Therefore,
\begin{equation}
\label{eq:planning-profiled-criterion-consistency}
\max_{A\in\mathcal A}
\left|
\widehat V^{\mathrm{pilot}}_n
\left(
A,\widehat\varrho_A
\right)
-
\sigma_h^2
\left(
A,\varrho_A^*
\right)
\right|
=
o_p(1).
\end{equation}

Because \(\mathcal A\) is finite and \(A^*\) is the unique minimizer, Assumption~\ref{ass:design_learning}(iv) implies
\(\min_{A\in\mathcal A\setminus\{A^*\}} \left\{ \sigma_h^2(A,\varrho_A^*) - \sigma_h^2(A^*,\varrho_{A^*}^*) \right\} >0.\) Together with
\eqref{eq:planning-profiled-criterion-consistency}, this implies that, with probability approaching one,
\(\widehat V^{\mathrm{pilot}}_n \left( A,\widehat\varrho_A \right) > \widehat V^{\mathrm{pilot}}_n \left( A^*,\widehat\varrho_{A^*} \right), \text{for every }A\ne A^*.\) By the definition of \(\widehat A\) in \eqref{eq:learned-design},\[\eP(\widehat A=A^*) \to1.\] Since \(\widehat\varrho_{\widehat A}=\widehat\varrho_{A^*}\) on the event \(\{\widehat A=A^*\}\), \eqref{eq:planning-rule-consistency} further implies
\[
\|\widehat\varrho_{\widehat A}-\varrho_{A^*}^*\|_{P_E^X,2}
=o_p(1).
\]
This proves the first two conclusions of Theorem~\ref{thm:design_learning}.

Finally, on \(\{\widehat A=A^*\}\),
\[\left| \widehat V^{\mathrm{pilot}}_n \left( \widehat A,\widehat\varrho_{\widehat A} \right) - \sigma_h^2(A^*,\varrho_{A^*}^*) \right| \le e_b + \left| \sigma_h^2 \left( A^*,\widehat\varrho_{A^*} \right) - \sigma_h^2 \left( A^*,\varrho_{A^*}^* \right) \right| = o_p(1).\]
Since \(\eP(\widehat A=A^*)\to1\), the same convergence holds
unconditionally, completing the proof.
\end{proof}

\subsection{Proof of Theorem~\ref{thm:end_to_end}}
\label{app:end_to_end_proofs}

The main experiment depends on data from the pilot stage, including the observational sample reused in the main stage. The proof below controls the observational empirical remainder by stochastic equicontinuity and handles the main experimental sample conditional on the pilot-stage information. For the proof of Theorem~\ref{thm:end_to_end}, write \(\varrho^* = \varrho_{A^*}^*.\)

\begin{lemma}
\label{lem:end-to-end-localization}
Under the conditions of Theorem~\ref{thm:end_to_end}, there exists a deterministic sequence \(a_b\downarrow0\) such that the event
\begin{equation*}
\mathcal E_b
=
\left\{
\widehat A=A^*,
\quad
\left\|
\widehat\varrho_{A^*}-\varrho^*
\right\|_{P_E^X,2}
\le a_b
\right\}
\end{equation*}
satisfies \(\eP(\mathcal E_b)\to1.\) Moreover, on \(\mathcal E_b\),
\begin{equation}
\label{eq:end-to-end-normalized-size}
\frac{n}{n_M}
\to_p
h\,
\overline c_{A^*}(\varrho^*),
\end{equation}
\(V_E \left( A^*,\widehat\varrho_{A^*} \right) \to_p V_E(A^*,\varrho^*),\)
and
\begin{equation}
\label{eq:end-to-end-selected-variance-equivalence}
\sigma_h^2(\widehat A,\widehat\varrho_{\widehat A})
\to_p
\sigma_h^2(A^*,\varrho_{A^*}^*).
\end{equation}
\end{lemma}

\begin{proof}
Theorem~\ref{thm:design_learning} gives \(\eP(\widehat A=A^*)\to1\) and \(\left\| \widehat\varrho_{A^*}-\varrho^* \right\|_{P_E^X,2} = o_p(1).\) For every random sequence \(X_b=o_p(1)\), there exists a deterministic sequence \(a_b\downarrow0\) such that \(\eP(|X_b|>a_b)\to0\). Applying this result to the preceding norm proves \(\eP(\mathcal E_b)\to1\).

By \eqref{eq:planning-cost-consistency},
\(\sup_{\varrho\in\mathcal R_{A^*}} \left| \widehat{\overline c}_{A^*}(\varrho) - \overline c_{A^*}(\varrho) \right| = o_p(1).\) Moreover, boundedness of the cost functions gives \(\left| \overline c_{A^*}(\varrho) - \overline c_{A^*}(\varrho^*) \right| \le \left\| c_1(A^*,\cdot)-c_0(A^*,\cdot) \right\|_{P_E^X,2} \left\| \varrho-\varrho^* \right\|_{P_E^X,2}.\)
Consequently, on \(\mathcal E_b\),
\(\widehat{\overline c}_{A^*} \left( \widehat\varrho_{A^*} \right) - \overline c_{A^*}(\varrho^*) = o_p(1).\)

By the definition of \(n_M\), we have \(n_M = (1-\lambda_{P,b})b/\widehat{\overline c}_{A^*}(\widehat\varrho_{A^*}) + O_p(1)\) on \(\mathcal E_b\). Because the main budget diverges and the expected cost is bounded away from zero, \(n_M\,\overline c_{A^*}(\widehat\varrho_{A^*})/\{(1-\lambda_{P,b})b\} \to_p 1.\) It follows from \eqref{eq:relative-budget-ratio} that     \((n/n_M) = h_n\, \overline c_{A^*} \left( \widehat\varrho_{A^*} \right) + o_p(1) \to_p h\, \overline c_{A^*}(\varrho^*),\) which proves \eqref{eq:end-to-end-normalized-size}. In particular, \(n_M\to_p\infty\) and \(n_M/n\to_p\{h\,\overline c_{A^*}(\varrho^*)\}^{-1}\).

The function \(Q_{A^*}(\varrho) = \overline c_{A^*}(\varrho) V_E(A^*,\varrho)\) is continuous at \(\varrho^*\) by Assumption~\ref{ass:design_learning}(ii). The expected cost is also continuous there and is bounded away from zero. Hence
\(V_E(A^*,\varrho) = Q_{A^*}(\varrho)/\overline c_{A^*}(\varrho)\) is continuous at    \(\varrho^*\). Therefore, \(V_E \left( A^*,\widehat\varrho_{A^*} \right) \to_p V_E(A^*,\varrho^*).\)

Finally, on \(\mathcal E_b\),
\(\sigma_h^2(\widehat A,\widehat\varrho_{\widehat A}) = V_O(A^*) + h\, Q_{A^*} \left( \widehat\varrho_{A^*} \right).\) Continuity of \(Q_{A^*}\) and convergence of \(\widehat\varrho_{A^*}\) to \(\varrho^*\) in \(\|\cdot\|_{P_E^X,2}\) imply that \[\sigma_h^2(\widehat A,\widehat\varrho_{\widehat A}) \to_p V_O(A^*)+hQ_{A^*}(\varrho^*) = \sigma_h^2(A^*,\varrho_{A^*}^*),\] proving \eqref{eq:end-to-end-selected-variance-equivalence}.
\end{proof}

\begin{lemma}
\label{lem:end-to-end-score-continuity}
On \(\mathcal E_b\) defined in Lemma~\ref{lem:end-to-end-localization}, define
\[
\begin{aligned}
\Delta_{O,k}
&=
\psi_{O,A^*}
\left(
\tau,
\widehat{\boldsymbol\eta}_{A^*}^{\mathrm{main},(-k)}
\right)
-
\psi_{O,A^*}
\left(
\tau,\boldsymbol\eta_{A^*}
\right),
\\
\Delta_{E,k}
&=
\psi_{E,A^*}
\left(
\widehat{\boldsymbol\eta}_{A^*}^{\mathrm{main},(-k)},
\widehat\varrho_{A^*}
\right)
-
\psi_{E,A^*}
\left(
\boldsymbol\eta_{A^*},
\widehat\varrho_{A^*}
\right).
\end{aligned}
\]
Under the conditions of Theorem~\ref{thm:end_to_end},
\begin{equation}
\label{eq:end-to-end-score-continuity}
\max_{k\le K_M}
\|\Delta_{O,k}\|_{P_O,2}
=
o_p(1),
\qquad
\max_{k\le K_M}
\|\Delta_{E,k}\|_{
P_{E,A^*}^{\widehat\varrho_{A^*}},2
}
=
o_p(1).
\end{equation}
\end{lemma}

\begin{proof}
On \(\mathcal E_b\), \(\widehat\varrho_{A^*}\in\mathcal R_{A^*}\), so the uniform overlap bounds apply to the main experimental distribution. The estimated weighting functions satisfy the clipping bounds in \eqref{eq:propensity-clipping} and \eqref{eq:density-ratio-clipping}.

Assumption~\ref{ass:design_learning}(ii), conditional Jensen's inequality, and treatment-arm mutual exclusivity give the armwise \(q\)-moment bounds in \eqref{eq:fixed-design-observational-arm-moments} and \eqref{eq:fixed-design-experimental-arm-moments}, uniformly over the candidate treatment-assignment rule class.

Let \(a=2q/(q-2), \, 1/2=1/q+1/a.\) The clipped weighting errors are uniformly bounded and converge to zero in \(L_2\) under Assumption~\ref{ass:end_to_end}(ii). Interpolation therefore gives convergence in \(L_a\). Applying H{\"o}lder's inequality to \eqref{eq:fixed-design-observational-perturbation} and
\eqref{eq:fixed-design-experimental-perturbation}, together with the regression-nuisance consistency in Assumption~\ref{ass:end_to_end}(ii), proves
\eqref{eq:end-to-end-score-continuity}.
\end{proof}

Define the oracle scores
\[
\phi_{O,i}
=
\psi_{O,A^*}
\left(
Y_i,W_i,\bS_{i,A^*},\bX_i;
\tau,\boldsymbol\eta_{A^*}
\right),
\qquad
\phi_{E,j}(\varrho)
=
\psi_{E,A^*}
\left(
W_j,
\bS_{j,A^*},
\bX_j;
\boldsymbol\eta_{A^*},\varrho
\right).
\]

\begin{lemma}
\label{lem:end-to-end-linearity}
Under the conditions of Theorem~\ref{thm:end_to_end}, on \(\mathcal E_b\) defined in Lemma~\ref{lem:end-to-end-localization},
\begin{equation}
\label{eq:end-to-end-linear-expansion}
\widehat\tau-\tau
=
\frac1n
\sum_{i\in\mathcal I_O}
\phi_{O,i}
+
\frac1{n_M}
\sum_{j\in\mathcal I_M}
\phi_{E,j}
\left(
\widehat\varrho_{A^*}
\right)
+
o_p(n^{-1/2}).
\end{equation}
\end{lemma}

\begin{proof}
On \(\mathcal E_b\), write
\(\widehat{\boldsymbol\eta}_{k} = \widehat{\boldsymbol\eta}_{A^*}^{\mathrm{main},(-k)}.\) Approximately equal fold sizes contribute \(O_p(n^{-1}+n_M^{-1}) = o_p(n^{-1/2}),\) because \(n/n_M\) converges in probability to a finite, positive constant by \eqref{eq:end-to-end-normalized-size}.

The estimating equation and the affine dependence of the observational score on        \(\tau\) give
\[
\widehat\tau-\tau
=
\frac1{K_M}
\sum_{k=1}^{K_M}
\Big[
\eE_{\widehat P_{O,A^*,k}^{\mathrm{main}}}
\{\psi_{O,A^*}
\left(
\tau,\widehat{\boldsymbol\eta}_{k}
\right)\}
+
\eE_{\widehat P_{E,A^*,k}^{\mathrm{main}}}
\{\psi_{E,A^*}
\left(
\widehat{\boldsymbol\eta}_{k},
\widehat\varrho_{A^*}
\right)\}
\Big]
+
o_p(n^{-1/2}).
\]
Adding and subtracting the oracle scores yields
\[
\widehat\tau-\tau
=
\frac1n
\sum_{i\in\mathcal I_O}\phi_{O,i}
+
\frac1{n_M}
\sum_{j\in\mathcal I_M}
\phi_{E,j}
\left(
\widehat\varrho_{A^*}
\right)
+
R_{\mathrm{bias}}
+
R_{O,\mathrm{emp}}
+
R_{E,\mathrm{emp}}
+
o_p(n^{-1/2}),
\]
where
\[
\begin{aligned}
R_{\mathrm{bias}}
&=
\frac1{K_M}
\sum_{k=1}^{K_M}
\left\{
\eE_{P_O}(\Delta_{O,k})
+
\eE_{P_{E,A^*}^{\widehat\varrho_{A^*}}}
(\Delta_{E,k})
\right\},
\\
R_{O,\mathrm{emp}}
&=
\frac1{K_M}
\sum_{k=1}^{K_M}
\left\{
\eE_{\widehat P_{O,A^*,k}^{\mathrm{main}}}(\Delta_{O,k})
-
\eE_{P_{O}}(\Delta_{O,k})
\right\},
\\
R_{E,\mathrm{emp}}
&=
\frac1{K_M}
\sum_{k=1}^{K_M}
\left\{
\eE_{\widehat P_{E,A^*,k}^{\mathrm{main}}}(\Delta_{E,k})
-
\eE_{P_{E,A^*}^{\widehat\varrho_{A^*}}}
(\Delta_{E,k})
\right\}.
\end{aligned}
\]

Under Assumption~\ref{ass:design_learning}(v), the second-order bound in \eqref{eq:fixed-design-bias-bound} is uniform over \(\varrho\in\mathcal R_{A^*}\). Assumption \ref{ass:end_to_end}(ii) therefore implies \(R_{\mathrm{bias}} = o_p(n^{-1/2}).\)

For the observational empirical remainder, the score perturbations belong to differences of functions in the fixed Donsker class \(\mathcal F_O\) with probability approaching one. The first relation in \eqref{eq:end-to-end-score-continuity} and stochastic equicontinuity imply \(R_{O,\mathrm{emp}} = o_p(n^{-1/2}).\) This step does not require the score perturbation to be independent of the observational evaluation fold. Indeed, such independence is generally unavailable here because the learned design \((\widehat A,\widehat\varrho_{\widehat A})\) is learned using the full observational sample \(\mathcal D_O\), including the \(k\)-th evaluation fold, and determines the main experimental data entering \(\widehat{\boldsymbol\eta}_k\). The stochastic equicontinuity argument controls this remaining dependence directly.

For the experimental empirical remainder, condition on \(\mathcal F_{\mathrm{pilot}}\), the main-stage fold assignment, and the main experimental observations used to train \(\widehat{\boldsymbol\eta}_{k}\). The observations in the experimental evaluation fold remain conditionally independent under                    \(P_{E,A^*}^{\widehat\varrho_{A^*}}\). Conditional Chebyshev inequalities and the second relation in \eqref{eq:end-to-end-score-continuity} give \(R_{E,\mathrm{emp}} = o_p(n_M^{-1/2}) = o_p(n^{-1/2}).\) Combining the three remainder bounds proves \eqref{eq:end-to-end-linear-expansion}.
\end{proof}

\begin{lemma}
\label{lem:end-to-end-conditional-clt}
Under the conditions of Theorem~\ref{thm:end_to_end}, on \(\mathcal E_b\) defined in Lemma~\ref{lem:end-to-end-localization}, we have
\[
\mathcal L
\left(
\frac{
n_M^{-1/2}
\sum_{j\in\mathcal I_M}
\phi_{E,j}(\widehat\varrho_{A^*})
}{
V_E(A^*,\widehat\varrho_{A^*})^{1/2}
}
\middle|
\mathcal F_{\mathrm{pilot}}
\right)
\rightsquigarrow_p
\mathcal N(0,1).
\]
\end{lemma}
\begin{proof}
Conditional on \(\mathcal F_{\mathrm{pilot}}\), \(\widehat\varrho_{A^*}\) and \(n_M\) are fixed, and the main experimental observations are i.i.d. under
\(P_{E,A^*}^{\widehat\varrho_{A^*}}\). Their oracle scores have conditional mean zero and conditional variance \(V_E \left( A^*,\widehat\varrho_{A^*} \right).\)

The uniform \(q\)-moment bound in Assumption~\ref{ass:design_learning}(ii) implies that the conditional Lyapunov ratio is bounded by
\(C n_M^{\,1-q/2} V_E \left( A^*,\widehat\varrho_{A^*} \right)^{-q/2}.\) By Assumption~\ref{ass:end_to_end}(i), continuity of \(V_E\), and \(n_M\to_p\infty\), this expression converges to zero in probability. The conditional Lyapunov central limit theorem gives the result.
\end{proof}

\begin{proof}[Proof of Theorem~\ref{thm:end_to_end}]
Because \(\eP(\mathcal E_b)\to1\), it suffices to establish the result on         \(\mathcal E_b\).

Multiplying \eqref{eq:end-to-end-linear-expansion} by \(\sqrt n\) gives
\[
\sqrt n(\widehat\tau-\tau)
=
\frac1{\sqrt n}
\sum_{i\in\mathcal I_O}\phi_{O,i}
+
\frac{\sqrt n}{n_M}
\sum_{j\in\mathcal I_M}
\phi_{E,j}
\left(
\widehat\varrho_{A^*}
\right)
+
o_p(1).
\]

The observational leading term satisfies
\(n^{-1/2} \sum_{i\in\mathcal I_O}\phi_{O,i} \to_d \mathcal N\bigl(0,V_O(A^*)\bigr)\) by the Lyapunov central limit theorem.

Conditional on \(\mathcal F_{\mathrm{pilot}}\), the variance of the experimental leading term is \((n/n_M) V_E \left( A^*,\widehat\varrho_{A^*} \right).\) By Lemma~\ref{lem:end-to-end-localization},
\((n/n_M) V_E \left( A^*,\widehat\varrho_{A^*} \right) \to_p h\, \overline c_{A^*}(\varrho^*) V_E(A^*,\varrho^*).\) Lemma~\ref{lem:end-to-end-conditional-clt} therefore implies that, for every \(t\in\mathbb R\),
\[
\eE
\left[
\left.
\exp
\left\{
it
\frac{\sqrt n}{n_M}
\sum_{j\in\mathcal I_M}
\phi_{E,j}
\left(
\widehat\varrho_{A^*}
\right)
\right\}
\right|
\mathcal F_{\mathrm{pilot}}
\right]
\to_p
\exp
\left\{
-\frac{t^2}{2}
h\,
\overline c_{A^*}(\varrho^*)
V_E(A^*,\varrho^*)
\right\}.
\]
The conditional characteristic functions are bounded by one, so this convergence also holds in \(L_1\).

The observational leading term is \(\mathcal F_{\mathrm{pilot}}\)-measurable. Iterated expectations therefore give
\begin{equation}
\label{eq:end-to-end-joint-clt}
\frac1{\sqrt n}
\sum_{i\in\mathcal I_O}\phi_{O,i}
+
\frac{\sqrt n}{n_M}
\sum_{j\in\mathcal I_M}
\phi_{E,j}
\left(
\widehat\varrho_{A^*}
\right)
\to_d
\mathcal N\bigl(0,\sigma_h^2(A^*,\varrho_{A^*}^*)\bigr).
\end{equation}
Combining \eqref{eq:end-to-end-linear-expansion} and \eqref{eq:end-to-end-joint-clt} proves \(\sqrt n(\widehat\tau-\tau) \to_d \mathcal N\bigl(0,\sigma_h^2(A^*,\varrho_{A^*}^*)\bigr).\)

It remains to prove variance consistency. Empirical centering in
\(\widehat V_O^{\mathrm{main}}(\widehat A)\) removes the additive difference between evaluating the observational score at \(\widehat\tau\) and at \(\tau\). Assumption~\ref{ass:end_to_end}(iii) implies that the relevant observational score class is Glivenko-Cantelli after squaring and centering. Together with the first relation in \eqref{eq:end-to-end-score-continuity}, this yields
\(\widehat V_O^{\mathrm{main}}(\widehat A) - V_O(A^*) = o_p(1).\)

For the experimental component, condition on \(\mathcal F_{\mathrm{pilot}}\) and the fold-specific main-stage training observations. The uniform \(q\)-moment bound, the conditional law of large numbers, and the second relation in
\eqref{eq:end-to-end-score-continuity} give \(\widehat V_E^{\mathrm{main}}(\widehat A,\widehat\varrho_{\widehat A}) - V_E \left( A^*,\widehat\varrho_{A^*} \right) = o_p(1).\)

Using \eqref{eq:final-variance-estimator},
\[
\begin{aligned}
&
\widehat\sigma_h^2(\widehat A,\widehat\varrho_{\widehat A})
-
\sigma_h^2(A^*,\varrho_{A^*}^*)
\\
=&
\left\{
\widehat V_O^{\mathrm{main}}(\widehat A)
-
V_O(A^*)
\right\}
+
\frac{n}{n_M}
\left\{
\widehat V_E^{\mathrm{main}}(\widehat A,\widehat\varrho_{\widehat A})
-
V_E
\left(
A^*,\widehat\varrho_{A^*}
\right)
\right\}
\\
&+
\left\{
\frac{n}{n_M}
V_E
\left(
A^*,\widehat\varrho_{A^*}
\right)
-
h\,
\overline c_{A^*}(\varrho^*)
V_E(A^*,\varrho^*)
\right\}=o_p(1).
\end{aligned}
\]
Assumption~\ref{ass:end_to_end}(i) implies \(\sigma_h^2(A^*,\varrho_{A^*}^*)\ge V_O(A^*)\ge c.\) Therefore, \(\widehat\sigma_h^2(\widehat A,\widehat\varrho_{\widehat A})/\sigma_h^2(A^*,\varrho_{A^*}^*) \to_p 1.\)

Combining variance consistency with the preceding central limit theorem, Slutsky's theorem gives asymptotic \((1-\alpha)\) coverage for the confidence interval in \eqref{eq:final-confidence-interval}.
\end{proof}

\subsection{Proof of Corollary~\ref{cor:pilot-reuse}}
\label{app:plus-inference}
The pilot estimator and the weighted scores are defined in Appendix~\ref{app:plus-implementation}. We impose Condition~\ref{cond:pilot_nuisance} below.
\begin{condition}[Pilot nuisance estimation]
\label{cond:pilot_nuisance}
(i) The pilot nuisance estimates satisfy
\(
\max_{k\leq K_M}
\big\|
\widehat{\boldsymbol\eta}_{A_P}^{\mathrm{pilot},(-k)}
-\boldsymbol\eta_{A_P}
\big\|_{\eta,2}
=o_p(1),
\)
where the estimated propensity-score and density-ratio components are clipped as in Assumption~\ref{ass:design_learning} (v).
(ii) The pilot nuisance estimates satisfy
\(
\max_{k\leq K_M}
\big\|
\boldsymbol{\widehat\mu_{A_P}}^{\mathrm{pilot},(-k)}
-\boldsymbol \mu_{A_P}
\big\|_{\mu,2}
\times
\big\|
\boldsymbol{\widehat\kappa_{A_P}}^{\mathrm{pilot},(-k)}
-\boldsymbol \kappa_{A_P}
\big\|_{\kappa,2}
=o_p(\sqrt{n}/n_P),
\)
where the norms are defined in \eqref{eq:fixed-design-block-norms} and evaluated at $(A_P,\varrho_{\mathrm{pilot}})$.
\end{condition}

\begin{proof}

Cost consistency and the budget conditions imply that $n_M/n$ is bounded above and bounded away from zero in probability, while $n_P/n\to_p0$, $n_P\to_p\infty$, and
$\lambda_{P,n}=O_p(n_P/n)$. Define
\(
B_{P,b}
:=
\max_{k\leq K_M}
\left[
\left\|
\boldsymbol{\widehat\mu_{A_P}}^{\mathrm{pilot},(-k)}
-\boldsymbol \mu_{A_P}
\right\|_{\mu,2}
\times
\left\|
\boldsymbol{\widehat\kappa_{A_P}}^{\mathrm{pilot},(-k)}
-\boldsymbol \kappa_{A_P}
\right\|_{\kappa,2}
\right],
\) we have \(\frac{n_P}{\sqrt n}B_{P,b}=o_p(1).\) Because the pilot set $A_P$ and assignment rule $\varrho_{\mathrm{pilot}}=1/2$ are prespecified, the fixed-design bias and score-continuity bounds in Lemmas~\ref{lem:fixed-design-bias} and \ref{lem:fixed-design-score-continuity} yield
\[
\widehat\tau_P-\tau
=
\frac1n\sum_{i\in\mathcal I_O}
\psi_{O,A_P,i}
+
\frac1{n_P}\sum_{j\in\mathcal I_P}
\psi_{E,A_P,j}
+
R_{P,b},
\]
where the scores are the oracle versions of the corresponding influence-function components at $(A_P,\varrho_{\mathrm{pilot}})$, and \(R_{P,b}=o_p(n_P^{-1/2})+O_p(B_{P,b}).\) Approximately equal fold sizes contribute $O_p(n^{-1}+n_P^{-1})$, which is absorbed in
$R_{P,b}$.

The oracle scores have finite second moments under Assumption~\ref{ass:design_learning}(ii). The pilot moment bound follows by bounded reweighting from a candidate assignment rule. Consequently,
\[
\widehat\tau_P-\tau
=
O_p(n^{-1/2}+n_P^{-1/2})
+O_p(B_{P,b}).
\]
Since Theorem~\ref{thm:end_to_end} gives
$\widehat\tau_M-\tau=O_p(n^{-1/2})$, we have
\[
\begin{aligned}
\sqrt n(\widehat\tau_+-\widehat\tau_M)
&=
\sqrt n\,\lambda_{P,n}(\widehat\tau_P-\widehat\tau_M)
\\
&=
O_p\left(
\sqrt{\frac{n_P}{n}}+\frac{n_P}{n}
\right)
+
O_p\left(
\frac{n_P}{\sqrt n}B_{P,b}
\right)=o_p(1).
\end{aligned}
\]
Thus, asymptotic normality follows from Theorem~\ref{thm:end_to_end}.

We next establish consistency of the variance estimator. Condition~\ref{cond:pilot_nuisance} implies
$\widehat V_O^{\mathrm{pilot}}(A_P)=O_p(1),$ and $\widehat V_E^{\mathrm{pilot}}(A_P,\varrho_{\mathrm{pilot}})=O_p(1).$
The corresponding main-stage variance components $\widehat V_O^{\mathrm{main}}(\widehat A)$ and
$\widehat V_E^{\mathrm{main}}(\widehat A,\widehat\varrho_{\widehat A})$ are also $O_p(1)$. By Cauchy-Schwarz inequality, the observational covariance $\widehat C_O$ defined in Appendix~\ref{app:plus-implementation} satisfies
$\widehat C_O=O_p(1)$.

Because $K_M$ is fixed and the fold sizes differ by at most one, the fold-mean weights converge uniformly to one. Consequently, the observational contribution to the variance estimator admits the decomposition
\[
\begin{aligned}
&\frac1n\sum_{i\in\mathcal I_O}
\left\{
(1-\lambda_{P,n})\widehat\psi_{O,\widehat A,i}^{\mathrm{main}}
+\lambda_{P,n}\widehat\psi_{O,A_P,i}^{\mathrm{pilot}}
\right\}^2
\\
={}&
(1-\lambda_{P,n})^2\widehat V_O^{\mathrm{main}}(\widehat A)
+2\lambda_{P,n}(1-\lambda_{P,n})\widehat C_O
+\lambda_{P,n}^2\widehat V_O^{\mathrm{pilot}}(A_P)
+o_p(1).
\end{aligned}
\]
Together with the experimental contributions, this gives
\[
\begin{aligned}
\widehat\sigma_{h,+}^{\,2}
={}&
(1-\lambda_{P,n})^2
\left(
\widehat V_O^{\mathrm{main}}(\widehat A)
+\frac n{n_M}\widehat V_E^{\mathrm{main}}(\widehat A,\widehat\varrho_{\widehat A})
\right)
\\
&+2\lambda_{P,n}(1-\lambda_{P,n})\widehat C_O
+\lambda_{P,n}^2\widehat V_O^{\mathrm{pilot}}(A_P)
\\
&+\frac n{n_P}\lambda_{P,n}^2
\widehat V_E^{\mathrm{pilot}}(A_P,\varrho_{\mathrm{pilot}})
+o_p(1).
\end{aligned}
\]
By \eqref{eq:final-variance-estimator}, the main-stage variance component equals
$\widehat\sigma_h^2
(\widehat A,\widehat\varrho_{\widehat A})$.
Moreover, $\lambda_{P,n}=o_p(1)$ and
\[
\frac n{n_P}\lambda_{P,n}^2
=
\frac{n\,n_P}{(n_P+n_M)^2}
=O_p(n_P/n)=o_p(1).
\]
Since all variance components and their covariance are $O_p(1)$, it follows that
\[
\widehat\sigma_{h,+}^{\,2}
-
\widehat\sigma_h^2
(\widehat A,\widehat\varrho_{\widehat A})
=o_p(1).
\]
Variance consistency therefore follows from
Theorem~\ref{thm:end_to_end}.

\end{proof}

\section{Additional Methodological Details}
\label{app:ap3}
This section provides additional methodological details underlying the proposed \textsc{EfficientESC} procedure. Appendix~\ref{app:pilot_rate_proofs} studies the pilot-budget tradeoff and derives conditions and an allocation rate for the pilot-budget proportion. Appendix~\ref{app:planning-nuisance} describes the construction and cross-fitted estimation of the nuisance functions, score components, and variance estimators used for design learning and final treatment effect inference. Appendix~\ref{app:observational_variance} derives explicit expressions for the observational and experimental variance components underlying the design criterion. Finally, Appendix~\ref{app:budget_rounding} establishes that integer rounding of the main experiment sample size has an asymptotically negligible effect on the normalized variance.

\subsection{Pilot budget proportion}
\label{app:pilot_rate_proofs}

This section formalizes the pilot-budget tradeoff as discussed in Remark~\ref{rem:pilot_allocation_choice} by deriving conditions and a rate for         \(\lambda_{P,b}\) that balances pilot-stage design estimation against the budget remaining for the main experiment.

The pilot must supply enough observations to estimate the design criterion without using a nonvanishing share of the budget. Under the conditions for design criterion consistency, \(\lambda_{P,b}\to0\) and \(\lambda_{P,b}b\to\infty\) suffice for recovery of the oracle design. A more specific allocation rate requires balancing the loss of budget for the main experiment against the error in estimating the design criterion. We derive this balance under an additional rate condition.

For \((A,\varrho_A)\), write \(Q_A(\varrho_A) = \overline c_A(\varrho_A) V_E(A,\varrho_A).\) For a generic pilot budget proportion \(0\le\lambda<1\), define
\begin{equation}
\label{eq:generic-pilot-criterion}
V_n(A,\varrho_A;\lambda)
:=
V_O(A)
+
\frac{n}{(1-\lambda)b}
Q_A(\varrho_A).
\end{equation}
Here \(n\) and \(b\) are held fixed when different values of \(\lambda\) are compared. Their dependence is suppressed in the notation. The finite-sample design criterion in \eqref{eq:population-design-criterion} is therefore
\(V_n(A,\varrho_A) = V_n(A,\varrho_A;\lambda_{P,b}).\) The corresponding full budget benchmark is \(V_n(A,\varrho_A;0) = V_O(A) + (n/b) Q_A(\varrho_A).\)

For each \(\lambda\in[0,1)\), define
\[
v^*(\lambda)
:=
\inf_{
(A,\varrho_A)\in\mathfrak D}
V_n(A,\varrho_A;\lambda).
\]
These optimized values compare alternative pilot budget proportions at a given \(n\) and \(b\). They do not redefine the oracle design                     \(A^*,\varrho_{A^*}^*\) in \eqref{eq:oracle-design}, which is determined by the fixed asymptotic design criterion \(\sigma_h^2(A,\varrho_A)\).

\begin{proposition}
\label{prop:pilot_allocation}
Suppose Assumptions~\ref{ass:esc_identification} and \ref{ass:design_learning} hold, and \(\lambda_{P,b}\to0\),                          \(\lambda_{P,b}b\to\infty\), and the relative-budget condition in \eqref{eq:relative-budget-ratio} hold. Then
\[
\max_{A\in\mathcal A}
\sup_{\varrho_A\in\mathcal R_A}
\left|
\widehat V^{\mathrm{pilot}}_n(A,\varrho_A)
-
\sigma_h^2(A,\varrho_A)
\right|
=
o_p(1).
\]
No additional rate restriction on \(\lambda_{P,b}\) is required for this first-order conclusion.

Moreover, for every \(0\le\lambda<1\),
\begin{equation}
\label{eq:pilot-V-sandwich}
v^*(0)
\le
v^*(\lambda)
\le
\frac{1}{1-\lambda}
v^*(0).
\end{equation}
If \(v^*(0)>0\), then
\begin{equation}
\label{eq:relative-pilot-opportunity}
0
\le
\frac{v^*(\lambda)}{v^*(0)}
-1
\le
\frac{\lambda}{1-\lambda}.
\end{equation}
\end{proposition}

\begin{proof}
By \eqref{eq:plan-v},
\(\widehat V^{\mathrm{pilot}}_n(A,\varrho_A) = \widehat V_O^{\mathrm{pilot}}(A) + h_n \widehat Q_A(\varrho_A),\) where \(\widehat Q_A(\varrho_A) = \widehat{\overline c}_A(\varrho_A) \widehat V_E^{\mathrm{pilot}}(A,\varrho_A).\) By \eqref{eq:fixed-design-asymptotic-variance}, \(\sigma_h^2(A,\varrho_A) = V_O(A) + hQ_A(\varrho_A).\)
Therefore,
\[
\left|
\widehat V^{\mathrm{pilot}}_n(A,\varrho_A)
-
\sigma_h^2(A,\varrho_A)
\right|
\le
\left|
\widehat V_O^{\mathrm{pilot}}(A)
-
V_O(A)
\right|
+
h_n
\left|
\widehat Q_A(\varrho_A)
-
Q_A(\varrho_A)
\right|
+
|h_n-h|Q_A(\varrho_A).
\]
Lemma~\ref{lem:planning_component_consistency} gives uniform consistency of the estimated components. Moreover, \(h_n\to h\), and \(Q_A\) is uniformly bounded under Assumption~\ref{ass:design_learning}(ii). This proves the first conclusion.

By \eqref{eq:generic-pilot-criterion}, for every fixed candidate design
\((A,\varrho_A)\), nonnegativity of \(V_O(A)\) and \(Q_A(\varrho_A)\) gives
\(V_n(A,\varrho_A;0) \le V_n(A,\varrho_A;\lambda) \le (1-\lambda)^{-1} V_n(A,\varrho_A;0).\) Taking infima over the candidate designs proves \eqref{eq:pilot-V-sandwich}. If \(v^*(0)>0\), division by \(v^*(0)\) gives
\eqref{eq:relative-pilot-opportunity}.
\end{proof}

For the remainder of this analysis of the pilot budget proportion, assume              \(v^*(0)>0\). The positivity condition in \eqref{eq:relative-pilot-opportunity} is needed only for the relative comparison. A sufficient condition is
\(\min_{A\in\mathcal A}V_O(A)>0,\) because \(v^*(0) \ge \min_{A\in\mathcal A}V_O(A).\) The sandwich in \eqref{eq:pilot-V-sandwich} does not require this condition.

Define
\[
c_P
:=
\overline c_{A_P}(\varrho_{\mathrm{pilot}}),
\qquad
\widehat c_P
:=
\widehat{\overline c}_{A_P}(\varrho_{\mathrm{pilot}}),
\qquad
N_b
:=
\frac{b}{c_P}.
\]
By \eqref{eq:planning-cost-consistency},
\(\widehat c_P/c_P\to_p1.\)
Since
\[
n_P
=
\left\lfloor
\frac{\lambda_{P,b}b}{\widehat c_P}
\right\rfloor
=
\lambda_{P,b}N_b
\frac{c_P}{\widehat c_P}
+O(1),
\]
the condition \(\lambda_{P,b}N_b\to\infty\) implies
\[
\frac{n_P}{\lambda_{P,b}N_b}\to_p1.
\]
Moreover, \(\lambda_{P,b}b=c_P\lambda_{P,b}N_b.\) Hence the regime for the pilot budget proportion is equivalently
\begin{equation}
\label{eq:pilot-allocation-effective-budget}
\lambda_{P,b}\to0,
\qquad
\lambda_{P,b}N_b\to\infty.
\end{equation}
This representation is invariant to a common rescaling of the units used to measure the budget and expected per-unit costs.

For example, if \(\lambda_{P,b}=N_b^{-\beta}\), \(0<\beta<1\), then                    \(\lambda_{P,b}\to0\) and \(\lambda_{P,b}N_b=N_b^{1-\beta}\to\infty\). Thus, every     \(0<\beta<1\) satisfies \eqref{eq:pilot-allocation-effective-budget}. First-order consistency alone therefore does not determine a unique pilot budget proportion.

All estimator-based statements below are understood along deterministic sequences      \(\lambda=\lambda_b\) satisfying \(\lambda_b\to0\) and \(\lambda_bN_b\to\infty.\) 
For \(0<\lambda<1\), define the implemented pilot sample size by
\(n_P(\lambda):=\left\lfloor\lambda b/\widehat c_P\right\rfloor.\)
Then, along every such sequence,
\[
\frac{n_P(\lambda_b)}{\lambda_bN_b}\to_p1,
\qquad
n_P(\lambda_b)\to_p\infty.
\]
Hence the pilot sample accommodates the fixed number \(K_P\) of folds with probability tending to one. Let
\[
\widehat V^{\mathrm{pilot}}_n
(A,\varrho_A;\lambda)
=
\widehat V_{O,\lambda}^{\mathrm{pilot}}(A)
+
\frac{n}{(1-\lambda)b}
\widehat Q_{A,\lambda}(\varrho_A),
\]
where
\[
\widehat Q_{A,\lambda}(\varrho_A)
=
\widehat{\overline c}_{A,\lambda}(\varrho_A)
\widehat V_{E,\lambda}^{\mathrm{pilot}}(A,\varrho_A).
\]
The subscript \(\lambda\) indicates that all pilot-stage nuisance functions and criterion components are constructed using a pilot sample of size \(n_P(\lambda)\).

Define
\[
(\widehat A_\lambda,
\widehat\varrho_{\widehat A_\lambda,\lambda})
=
\arg\min_{(A,\varrho_A)\in\mathfrak D}
\widehat V^{\mathrm{pilot}}_n
(A,\varrho_A;\lambda).
\]
For this auxiliary calculation, assume that a measurable exact minimizer exists. 

Define the relative total criterion gap by
\begin{equation}
\label{eq:total-pilot-allocation-gap}
\begin{aligned}
\mathcal G_{P,b}(\lambda)
&:=
\frac{
V_n(\widehat A_\lambda,
  \widehat\varrho_{\widehat A_\lambda,\lambda};\lambda)
-
v^*(0)
}{
v^*(0)
}
\\
&=
\underbrace{
\frac{
v^*(\lambda)
-
v^*(0)
}{
v^*(0)
}
}_{\displaystyle
\mathcal G_{F,b}(\lambda)}
+
\underbrace{
\frac{
V_n(\widehat A_\lambda,
  \widehat\varrho_{\widehat A_\lambda,\lambda};\lambda)
-
v^*(\lambda)
}{
v^*(0)
}
}_{\displaystyle
\mathcal G_{\mathrm{main},b}(\lambda)}.
\end{aligned}
\end{equation}
The term \(\mathcal G_{F,b}(\lambda)\) measures the increase in the design criterion caused by reserving a proportion \(\lambda\) of the budget for the pilot experiment. The term \(\mathcal G_{\mathrm{main},b}(\lambda)\) measures the error from estimating the criterion.

By Proposition~\ref{prop:pilot_allocation},
\begin{equation}
\label{eq:pilot-opportunity-bound}
0
\le
\mathcal G_{F,b}(\lambda)
\le
\frac{\lambda}{1-\lambda}
=
\lambda+O(\lambda^2).
\end{equation}

Define the uniform criterion estimation error by
\[
\Delta_{P,b}(\lambda)
:=
\frac{2}{v^*(0)}
\sup_{(A,\varrho_A)\in\mathfrak D}
\left|
\widehat V^{\mathrm{pilot}}
_n(A,\varrho_A;\lambda)
-
V_n(A,\varrho_A;\lambda)
\right|.
\]
This quantity includes every error arising from pilot-stage criterion estimation. In particular, it includes the effect of pilot-based nuisance estimation on both          \(\widehat V_{O,\lambda}^{\mathrm{pilot}}\) and \(\widehat Q_{A,\lambda}\).

The empirical-minimization inequality gives
\[
V_n(\widehat A_\lambda,
  \widehat\varrho_{\widehat A_\lambda,\lambda};\lambda)
-
v^*(\lambda)
\le
2
\sup_{(A,\varrho_A)\in\mathfrak D}
\left|
\widehat V^{\mathrm{pilot}}_n
(A,\varrho_A;\lambda)
-
V_n(A,\varrho_A;\lambda)
\right|.
\]
Consequently,
\begin{equation}
\label{eq:relative-design-learning-bound}
0
\le
\mathcal G_{\mathrm{main},b}(\lambda)
\le
\Delta_{P,b}(\lambda).
\end{equation}
Combining \eqref{eq:total-pilot-allocation-gap}, \eqref{eq:pilot-opportunity-bound}, and \eqref{eq:relative-design-learning-bound} yields \(0 \le \mathcal G_{P,b}(\lambda) \le \lambda/(1-\lambda) + \Delta_{P,b}(\lambda).\)

Suppose additionally that, for some \(\gamma_P>0\), every deterministic sequence       \(\lambda=\lambda_b\) satisfying \(\lambda_b\to0\) and \(\lambda_bN_b\to\infty\) obeys
\begin{equation}
\label{eq:pilot-criterion-illustrative-rate}
\Delta_{P,b}(\lambda_b)
=
O_p
\left\{
\left(
n_P(\lambda_b)
\right)^{-\gamma_P}
\right\}
=
O_p
\left\{
\left(
\lambda_bN_b
\right)^{-\gamma_P}
\right\}.
\end{equation}
In particular, this condition applies to the implemented sequence
\(\lambda_{P,b}\).

Under \eqref{eq:pilot-criterion-illustrative-rate}, the comparison across pilot budget proportion is between \(\lambda/(1-\lambda),\) which represents the reduction in the main experimental budget, and \((\lambda N_b)^{-\gamma_P},\) which represents the order of the pilot-stage criterion estimation error. A deterministic proxy for these two components is
\begin{equation}
\label{eq:pilot-finite-sample-proxy}
\mathcal U_b(\lambda)
=
C_F
\frac{\lambda}{1-\lambda}
+
C_P
\left(
\lambda N_b
\right)^{-\gamma_P},
\qquad
0<\lambda<1,
\end{equation}
where \(C_F,C_P>0\). The proxy is not asserted to equal \(\mathcal G_{P,b}(\lambda)\). It is used only to determine the order of the pilot budget proportion.

The proxy is strictly convex because \(\mathcal U_b''(\lambda) = 2C_F/(1-\lambda)^3 + \gamma_P(1+\gamma_P)C_P N_b^{-\gamma_P} \lambda^{-(2+\gamma_P)} > 0.\) It also diverges as \(\lambda\downarrow0\) or \(\lambda\uparrow1\), and therefore has a unique interior minimizer \(\lambda_{P,b}^*\). Its first-order condition is \(C_F/(1-\lambda_{P,b}^*)^2 = \gamma_PC_P N_b^{-\gamma_P} \left(\lambda_{P,b}^* \right)^{-(1+\gamma_P)}.\) Equivalently, \((\lambda_{P,b}^*)^{1+\gamma_P}/(1-\lambda_{P,b}^*)^2 = (\gamma_PC_P/C_F) N_b^{-\gamma_P}.\) The right-hand side converges to zero, so \(\lambda_{P,b}^*\to0\). It follows that
\begin{equation}
\label{eq:pilot-rate-optimal-allocation}
\lambda_{P,b}^*
=
\left(
\frac{\gamma_PC_P}{C_F}
\right)^{1/(1+\gamma_P)}
N_b^{-\gamma_P/(1+\gamma_P)}
\{1+o(1)\}.
\end{equation}
Therefore, \(\lambda_{P,b}^* \asymp N_b^{-\gamma_P/(1+\gamma_P)}\). Moreover,
\(n_P(\lambda_{P,b}^*)/\lambda_{P,b}^* N_b\to_p1,\) so the implemented pilot sample size has stochastic order \(N_b^{1/(1+\gamma_P)}\). In particular,
\(\lambda_{P,b}^*\to0\) and \(\lambda_{P,b}^* N_b\to\infty,\) so the rate-balancing allocation satisfies \eqref{eq:pilot-allocation-effective-budget}.

For \(\gamma_P=1/2\), \eqref{eq:pilot-rate-optimal-allocation} gives
\[
\lambda_{P,b}^*
=
\left(
\frac{C_P}{2C_F}
\right)^{2/3}
N_b^{-1/3}
\{1+o(1)\},
\qquad
n_P(\lambda_{P,b}^*)
\asymp
N_b^{2/3}.
\]
When the leading constants are unknown, this calculation motivates the rate class      \(\lambda_{P,b} \asymp N_b^{-1/3}.\) In Section~\ref{sec:simulation}, we use           \(\lambda_{P,b} = 3N_b^{-1/3}.\) The multiplier \(3\) changes the finite-sample pilot budget proportion but not the exponent \(1/3\). Thus, the exponent follows from the rate proxy in \eqref{eq:pilot-finite-sample-proxy} under \eqref{eq:pilot-criterion-illustrative-rate}, but it is not asserted to be a universal finite-sample optimum. 

\subsection{The construction and estimation of nuisance functions}
\label{app:planning-nuisance}

This section provides the cross-fitted nuisance-function, score, and variance constructions used to estimate the pilot design criterion in Section~\ref{subsec:pbdl} and to conduct final treatment effect inference in Section~\ref{subsec:final_estimation}.

Partition the observational and pilot index sets into a fixed \(K_P\ge2\) approximately equal-sized folds, \(\{I_{O,k}^{P}\}_{k=1}^{K_P}\) and \(\{I_{E,k}^{P}\}_{k=1}^{K_P}\), respectively, using the same partitions for every candidate secondary-outcome set. Here \(I_{O,-k}^{P}=\mathcal I_O\setminus I_{O,k}^{P}\) and \(I_{E,-k}^{P}=\mathcal I_P\setminus I_{E,k}^{P}\). We provide the nuisance-function and score construction used in Section~\ref{subsec:pbdl}.  For each candidate \(A\in\mathcal A\), treatment arm \(w\in\{0,1\}\), and pilot-stage fold \(k\), nuisance functions used on the evaluation folds \(I_{O,k}^{P}\) and \(I_{E,k}^{P}\) are estimated using the samples \(I_{O,-k}^{P}\) and \(I_{E,-k}^{P}\). We suppress the superscript \((-k)\) on individual nuisance estimates below when no confusion arises. The $K_P$-fold construction described here is used for design learning. For pilot effect estimation in \textsc{EfficientESC+}, we apply the same nuisance-function construction to new $K_M$-fold partitions of the observational and pilot samples. All nuisance functions are refitted on the corresponding training folds, without reusing the design-learning fits; see Appendix~\ref{app:plus-implementation}.

First, we fit the primary outcome regression \(\mu_{w,A}\) on the observational training sample, yielding \(\widehat\mu_{w,A}(\bs,\bx).\)

The latent propensity score \(\rho_{w,A}\) admits an observed-data representation \citep{chen2023semiparametric}. Define
\[
\begin{aligned}
a_{w,A}(\bs,\bx)
&=
\eP
\left(
G=O
\mid
\bS_A=\bs,\,
W=w,\,
\bX=\bx
\right),
\\
b_w(\bx)
&=
\eP
\left(
G=O
\mid
W=w,\,
\bX=\bx
\right),
\\
e_{O,w}(\bx)
&=
\eP
\left(
W=w
\mid
\bX=\bx,\,
G=O
\right).
\end{aligned}
\]
Then
\[
\rho_{w,A}(\bs,\bx)
=
\frac{a_{w,A}(\bs,\bx)}
{1-a_{w,A}(\bs,\bx)}
\frac{1-b_w(\bx)}
{b_w(\bx)}
e_{O,w}(\bx).
\]

For each \(w\in\{0,1\}\), we estimate \(a_{w,A}\) and \(b_w\) using the observations indexed by \(\{i\in I_{O,-k}^{P}\cup I_{E,-k}^{P}: W_i=w\},\) and estimate \(e_{O,w}\) using the observations indexed by \(I_{O,-k}^{P}\). Let \(\widetilde a_{w,A}\),        \(\widetilde b_w\), and \(\widetilde e_{O,w}\) denote the corresponding raw estimates.

Let \(\nu_b=n_P/n\). Since \(\nu_b\to0\), the observational sample accounts for an asymptotically dominant proportion of \(I_{O,-k}^{P}\cup I_{E,-k}^{P}\). Consequently, \(a_{w,A}(\bs,\bx)\) and \(b_w(\bx)\) approach one. We therefore choose a common clipping level \(\delta_b\in(0,1/2)\) satisfying \(\delta_b/\nu_b\to0\). Under fixed overlap and density-ratio bounds for all candidate secondary-outcome sets, this restriction ensures that clipping leaves the true membership probabilities unchanged for sufficiently large \(b\). Here, membership probabilities refer to the pooled training distribution, with mixing proportions determined by the training sample sizes. Let \(\epsilon\in(0,1/2)\) be the clipping level for the observational treatment probabilities.

For \(z\in\mathbb R\) and \(l<u\), define \(\textsc{Clip}(z;l,u)=l\vee(z\wedge u)\). Define
\[
\begin{aligned}
\widehat a_{w,A}(\bs,\bx)
&=
\textsc{Clip}
\left(
\widetilde a_{w,A}(\bs,\bx);
\delta_b,1-\delta_b
\right),
\\
\widehat b_w(\bx)
&=
\textsc{Clip}
\left(
\widetilde b_w(\bx);
\delta_b,1-\delta_b
\right),
\\
\widehat e_{O,w}(\bx)
&=
\textsc{Clip}
\left(
\widetilde e_{O,w}(\bx);
\epsilon,1-\epsilon
\right).
\end{aligned}
\]
Substituting these estimates into the observed-data representation gives
\[
\widetilde\rho_{w,A}(\bs,\bx)
=
\frac{
\widehat a_{w,A}(\bs,\bx)
}{
1-\widehat a_{w,A}(\bs,\bx)
}
\frac{
1-\widehat b_w(\bx)
}{
\widehat b_w(\bx)
}
\widehat e_{O,w}(\bx),
\]
which we stabilize by
\begin{equation}
\label{eq:propensity-clipping}
\widehat\rho_{w,A}(\bs,\bx)
=
\textsc{Clip}
\left(
\widetilde\rho_{w,A}(\bs,\bx);
\epsilon,1-\epsilon
\right).
\end{equation}

For the covariate density ratio, under the pooled observational-pilot distribution define
\[
\pi=\eP(G=O),
\qquad
t(\bx)=\eP(G=O\mid\bX=\bx).
\]
Then
\[
r(\bx)
=
\frac{1-\pi}{\pi}
\frac{t(\bx)}{1-t(\bx)}.
\]
Let \(\widetilde t(\bx)\) denote the raw estimate of \(t(\bx)\) from the pooled training sample and set
\[
\widehat\pi
=
\frac{
|I_{O,-k}^{P}|
}{
|I_{O,-k}^{P}|+|I_{E,-k}^{P}|
},
\qquad
\widehat t(\bx)
=
\textsc{Clip}
\left(
\widetilde t(\bx);
\delta_b,1-\delta_b
\right).
\]
Define
\[
\widetilde r(\bx)
=
\frac{1-\widehat\pi}{\widehat\pi}
\frac{\widehat t(\bx)}
{1-\widehat t(\bx)}.
\]
For prespecified bounds
\(0<\underline r<\overline r<\infty\), set
\begin{equation}
\label{eq:density-ratio-clipping}
\widehat r(\bx)
=
\textsc{Clip}
\left(
\widetilde r(\bx);
\underline r,\overline r
\right).
\end{equation}
The restriction on \(\delta_b\) prevents clipping from altering the population membership probabilities. It does not by itself establish consistency of the fitted nuisance functions. The resulting estimates must still satisfy Assumption~\ref{ass:design_learning}(i).

It is noteworthy that, in finite samples, the pooled observational-experimental classification problem can be highly imbalanced when \(n_P/n\) is small. Balanced subsampling, class-weighted fitting, or direct density-ratio estimation may therefore be useful computational safeguards. When the class proportions are altered during fitting, the resulting membership odds must be recalibrated to the original sampling proportion before being used in the formulas above.

Finally, we estimate the projected regression \(\overline\mu_{w,A}\) using the pilot training sample. Within treatment arm \(w\), we regress
\[
\widehat\mu_{w,A}
\left(
\bS_{j,A},
\bX_j
\right),
\qquad
j\in I_{E,-k}^{P},
\quad
W_j=w,
\]
on \(\bX_j\), yielding \(\widehat{\overline\mu}_{w,A}(\bx)\). Together, these estimates form \(\widehat{\boldsymbol\eta}_A^{\mathrm{pilot},(-k)}.\)

For each candidate \(A\), define the cross-fitted pilot target estimate
\[
\widehat\tau_A^{\mathrm{pilot}}
=
\frac{1}{n}
\sum_{k=1}^{K_P}
\sum_{i\in I_{O,k}^{P}}
\left\{
\widehat{\overline\mu}_{1,A}^{(-k)}(\bX_i)
-
\widehat{\overline\mu}_{0,A}^{(-k)}(\bX_i)
\right\}.
\]
For \(i\in I_{O,k}^{P}\), define
\[
\widehat\psi_{O,A,i}^{\mathrm{pilot}}
=
\psi_{O,A}
\left(
Y_i,W_i,\bS_{i,A},\bX_i;
\widehat\tau_A^{\mathrm{pilot}},
\widehat{\boldsymbol\eta}_A^{\mathrm{pilot},(-k)}
\right),
\]
and for \(j\in I_{E,k}^{P}\),
\[
\widehat\psi_{E,A,j}^{\mathrm{pilot}}(\varrho_A)
=
\psi_{E,A}
\left(
W_j,
\bS_{j,A},
\bX_j;
\widehat{\boldsymbol\eta}_A^{\mathrm{pilot},(-k)},
\varrho_A
\right).
\]
These cross-fitted estimates of the influence-function components are used to construct
\(\widehat V_O^{\mathrm{pilot}}(A)\) and \(\widehat V_E^{\mathrm{pilot}}(A,\varrho_A)\).

\subsubsection{Estimation of the pilot criterion}
\label{app:pilot-components}
The pilot uses balanced randomization, whereas each candidate rule induces a different treatment distribution. We account for this difference using the importance weights
\[
\omega_{A,j}(\varrho_A)=2\left[W_j\varrho_A(\bX_j)+(1-W_j)\{1-\varrho_A(\bX_j)\}
\right],\, j\in\mathcal I_P.
\] 
These weights allow the same pilot sample to estimate the experimental variance under every candidate rule. We estimate \(V_O(A)\) by the empirical variance of the observational components, \(V_E(A,\varrho_A)\) by the weighted second moment of the experimental components, and \(\overline c_A(\varrho_A)\) using \(\widehat{\overline c}_A(\varrho_A)\), obtained by averaging the known conditional costs over the prescreening covariates \(\mathcal D_E^X\), as defined in Section~\ref{subsec:budget}.
Let 
\[
\begin{aligned}
&\overline{\widehat\psi}_{O,A}^{\mathrm{pilot}}
=
\frac1n
\sum_{i\in\mathcal I_O}
\widehat\psi_{O,A,i}^{\mathrm{pilot}},\qquad
\widehat V_O^{\mathrm{pilot}}(A)
=
\frac1n
\sum_{i\in\mathcal I_O}
\left(
\widehat\psi_{O,A,i}^{\mathrm{pilot}}
-
\overline{\widehat\psi}_{O,A}^{\mathrm{pilot}}
\right)^2,
\\
&\widehat V_E^{\mathrm{pilot}}(A,\varrho_A)
=
\frac1{n_P}
\sum_{j\in\mathcal I_P}
\omega_{A,j}(\varrho_A)
\left\{
\widehat\psi_{E,A,j}^{\mathrm{pilot}}(\varrho_A)
\right\}^2.
\end{aligned}
\]
We use a weighted second moment because the true experimental component has mean zero under the candidate rule. Using \(W_j(1-W_j)=0\), the importance weight cancels one power of the assignment probability in the squared experimental score. Thus, conditional on the fitted nuisance functions, \(\widehat V_E^{\mathrm{pilot}}(A,\varrho_A)\) depends on the assignment rule through terms proportional to \(1/\varrho_A(\bX_j)\) and \(1/\{1-\varrho_A(\bX_j)\}\), and is convex in the pointwise assignment probabilities. When the expected per-unit cost is independent of the assignment rule, this also yields a convex assignment optimization problem. With arm-specific costs, however, \(\widehat{\bar c}_A(\varrho_A)\widehat V_E^{\mathrm{pilot}}(A,\varrho_A)\) need not be convex, and our theory therefore does not require \(\mathcal R_A\) to be convex and only imposes the approximate optimization condition in Assumption~\ref{ass:design_learning}(iii).

\subsubsection{Covariance estimation for the pilot- and main-stage estimators}
\label{app:plus-implementation}

For the pilot estimator $\widehat\tau_P$, we partition $\mathcal D_O$ and $\mathcal D_P$ into $K_M$ approximately equal-sized evaluation folds, using new partitions separate from those used for design learning. All nuisance functions are refitted using only the complementary observational and pilot training folds. Here, $\widehat{\boldsymbol\eta}_{A_P}^{\mathrm{pilot},(-k)}$ denotes these refitted nuisance functions. The resulting held-out influence function components are denoted by $\widehat\psi_{O,A_P,i}^{\mathrm{pilot}}$ and $\widehat\psi_{E,A_P,j}^{\mathrm{pilot}}
(\varrho_{\mathrm{pilot}})$.

The pilot estimator $\widehat\tau_P$ solves
\begin{equation}
\label{eq:taup}
\begin{aligned}
0=\frac1{K_M}\sum_{k=1}^{K_M}\Bigg\{
&\frac1{|I_{O,k}|}
\sum_{i\in I_{O,k}}
\psi_{O,A_P}\left(
Y_i,W_i,\bS_{i,A_P},\bX_i;
\widehat\tau_P,
\widehat{\boldsymbol\eta}_{A_P}^{\mathrm{pilot},(-k)}
\right)
\\
&+\frac1{|I_{P,k}|}
\sum_{j\in I_{P,k}}
\psi_{E,A_P}\left(
W_j,\bS_{j,A_P},\bX_j;
\widehat{\boldsymbol\eta}_{A_P}^{\mathrm{pilot},(-k)},
\varrho_{\mathrm{pilot}}
\right)
\Big\}.
\end{aligned}
\end{equation}

The pilot variance components are obtained from the corresponding cross-fitted scores using the definitions in Appendix~\ref{app:pilot-components}, evaluated at $(A_P,\varrho_{\mathrm{pilot}})$. In particular, under balanced randomization,
\(\omega_{A,j}(\varrho_{\mathrm{pilot}})=
2\left\{W_j/2+(1-W_j)/2\right\}=1.\) The main-stage variance components are $\widehat V_O^{\mathrm{main}}(\widehat A)$ and
$\widehat V_E^{\mathrm{main}}(\widehat A,\widehat\varrho_{\widehat A})$, as defined in Appendix~\ref{app:main-variance}.

We estimate the covariance between $\widehat\psi_{O,A_P,i}^{\mathrm{pilot}}$ and $\widehat\psi_{O,\widehat A,i}^{\mathrm{main}}$ by
\begin{equation*}
\widehat C_O
=
\frac{1}{n}\sum_{i\in\mathcal I_O}
\left(
\widehat\psi_{O,A_P,i}^{\mathrm{pilot}}
-
\widehat{\bar\psi}_{O,A_P}^{\mathrm{pilot}}
\right)
\left(
\widehat\psi_{O,\widehat A,i}^{\mathrm{main}}
-
\widehat{\bar\psi}_{O,\widehat A}^{\mathrm{main}}
\right).
\end{equation*}

\subsubsection{Variance estimation for the main experiment}
\label{app:main-variance}

Let \(\widehat\psi_{O,\widehat A,i}^{\mathrm{main}}\) and \(\widehat\psi_{E,\widehat A,j}^{\mathrm{main}}\) denote estimates of the two influence-function components in \eqref{eq:final-estimator}, evaluated at \(\widehat\tau\) and the nuisance estimates fitted without the corresponding evaluation fold. Write their sample means as          \(\overline{\widehat\psi}_{O,\widehat A}^{\mathrm{main}}\) and                         \(\overline{\widehat\psi}_{E,\widehat A}^{\mathrm{main}}\). We estimate the variance components by
\[
\widehat V_O^{\mathrm{main}}(\widehat A)
=\frac{1}{n}\sum_{i\in\mathcal I_O}
\bigl(\widehat\psi_{O,\widehat A,i}^{\mathrm{main}}
-\overline{\widehat\psi}_{O,\widehat A}^{\mathrm{main}}\bigr)^2,
\quad
\widehat V_E^{\mathrm{main}}(\widehat A,\widehat\varrho_{\widehat A})
=\frac{1}{n_M}\sum_{j\in\mathcal I_M}
\bigl(\widehat\psi_{E,\widehat A,j}^{\mathrm{main}}
-\overline{\widehat\psi}_{E,\widehat A}^{\mathrm{main}}\bigr)^2.
\]
Define
\begin{align*}
\widehat V_{O,+}
&=
(1-\lambda_{P,n})^2
\widehat V_O^{\mathrm{main}}(\widehat A)
+
\lambda_{P,n}^2
\widehat V_O^{\mathrm{pilot}}(A_P),
\\
\widehat V_{C,+}
&=
2\lambda_{P,n}(1-\lambda_{P,n})\widehat C_O,
\\
\widehat V_{E,+}
&=
\frac{n}{n_P}\lambda_{P,n}^2
\widehat V_E^{\mathrm{pilot}}(A_P,\varrho_{\mathrm{pilot}})
+
\frac{n}{n_M}(1-\lambda_{P,n})^2
\widehat V_E^{\mathrm{main}}(\widehat A,\widehat\varrho_{\widehat A}).
\end{align*}
Here, $\widehat V_{O,+}$ collects the observational variance contributions from the pilot and main estimators, $\widehat V_{C,+}$ accounts for their covariance arising
from the shared observational sample, and $\widehat V_{E,+}$ collects the experimental variance contributions from the pilot and main experiments. We estimate the asymptotic variance of $\widehat\tau_+$ by
\begin{equation}
\label{eq:plus-variance}
\widehat{\sigma}_{h,+}^{\,2}
=
\widehat V_{O,+}
+
\widehat V_{C,+}
+
\widehat V_{E,+}.
\end{equation}

\subsection{Variance decomposition of the two components}
\label{app:observational_variance}

This section derives explicit expressions for the observational and experimental variance components \(V_O(A)\) and \(V_E(A,\varrho_A)\), which are introduced in Section~\ref{subsec:avoed} and form the basis of the design criterion.

For \(w\in\{0,1\}\), define the conditional outcome variance
\[
\sigma_{w,A}^2(\bs,\bx)
=
\mathrm{Var}
\left(
Y_i
\mid
W_i=w,\,
\bS_{i,A}=\bs,\,
\bX_i=\bx,\,
G_i=O
\right).
\]
Using the conditional mean-zero property of \(Y_i-\mu_{w,A}(\bS_{i,A},\bX_i)\), together with \(W_i(1-W_i)=0\), the observational variance component satisfies
\[
\begin{aligned}
V_O(A)
=
\eE_{P_O}\Bigg[
&
\frac{
W_i\sigma_{1,A}^2(\bS_{i,A},\bX_i)
}{
\rho_{1,A}^2(\bS_{i,A},\bX_i)
}
+
\frac{
(1-W_i)\sigma_{0,A}^2(\bS_{i,A},\bX_i)
}{
\rho_{0,A}^2(\bS_{i,A},\bX_i)
}
\\
&+
\left\{
\overline\mu_{1,A}(\bX_i)
-
\overline\mu_{0,A}(\bX_i)
-
\tau
\right\}^2
\Bigg].
\end{aligned}
\]

Since \(W_i^2=W_i\), \((1-W_i)^2=1-W_i\), and \(W_i(1-W_i)=0\), the experimental variance component can be written as
\[
\begin{aligned}
V_E(A,\varrho_A)
=
\eE_{P_{E,A}^{\varrho_A}}
\Bigg[
r^2(\bX_i)
\Bigg\{
&
\frac{W_i}{
\varrho_A^2(\bX_i)
}
\left[
\mu_{1,A}(\bS_{i,A},\bX_i)
-
\overline\mu_{1,A}(\bX_i)
\right]^2
\\
&+
\frac{1-W_i}{
\{1-\varrho_A(\bX_i)\}^2
}
\left[
\mu_{0,A}(\bS_{i,A},\bX_i)
-
\overline\mu_{0,A}(\bX_i)
\right]^2
\Bigg\}
\Bigg].
\end{aligned}
\]

\subsection{Integer rounding under the expected-budget constraint}
\label{app:budget_rounding}

Because the implemented sample size must be integer-valued, we define the main experimental sample size as
\(n_M(A,\varrho_A)=\left\lfloor b_F/\widehat{\overline c}_A(\varrho_A)
\right\rfloor,\) where \(b_F=(1-\lambda_{P,b})b\) denotes the budget allocated to the main experiment. The floor operation introduces a rounding error in the relation between the implemented sample size and the estimated expected cost. We first characterize this rounding error, and then combine it with Lemma~\ref{lem:fixed-design-cost-consistency} to relate the implemented sample size to the population-level variance criterion. For each candidate design $(A,\varrho_A)$, define the rounding residual
\[
\zeta_{A,b}(\varrho_A)
=
\frac{b_F}
{\widehat{\overline c}_A(\varrho_A)}
-
n_M(A,\varrho_A).
\]
By the definition of the floor operation, \(0\leq \zeta_{A,b}(\varrho_A)<1.\) Hence,
\[
n_M(A,\varrho_A)
=
\frac{b_F}
{\widehat{\overline c}_A(\varrho_A)}
-
\zeta_{A,b}(\varrho_A).
\]
Assume that the estimated costs are uniformly bounded away from zero and infinity with probability tending to one, i.e.,
\[
\eP\left(
\underline c
\leq
\min_{A\in\mathcal A}
\inf_{\varrho_A\in\mathcal R_A}
\widehat{\overline c}_A(\varrho_A)
\leq
\max_{A\in\mathcal A}
\sup_{\varrho_A\in\mathcal R_A}
\widehat{\overline c}_A(\varrho_A)
\leq C
\right)
\to1
\]
for some constants $0<\underline c<C<\infty$. Since $b_F\to\infty$, uniformly over the candidate design class,
\(b_F-\zeta_{A,b}(\varrho_A)\widehat{\overline c}_A(\varrho_A)\geq b_F/2\) with probability tending to one. Therefore,
\[
\begin{aligned}
\frac1{n_M(A,\varrho_A)}
-
\frac{\widehat{\overline c}_A(\varrho_A)}{b_F}
=
\frac{
\zeta_{A,b}(\varrho_A)
\widehat{\overline c}_A^2(\varrho_A)
}{
b_F
\{
b_F-
\zeta_{A,b}(\varrho_A)
\widehat{\overline c}_A(\varrho_A)
\}
}.
\end{aligned}
\]

It follows that
\[
\max_{A\in\mathcal A}
\sup_{\varrho_A\in\mathcal R_A}
\left|
\frac1{n_M(A,\varrho_A)}
-
\frac{\widehat{\overline c}_A(\varrho_A)}{b_F}
\right|
=
O_p(b_F^{-2}).
\]

Consequently,
\[
\begin{aligned}
\max_{A\in\mathcal A}
\sup_{\varrho_A\in\mathcal R_A}
\Bigg|
V_O(A)
+
\frac n{n_M(A,\varrho_A)}
V_E(A,\varrho_A)
-
\left\{
V_O(A)
+
h_n
\widehat{\overline c}_A(\varrho_A)
V_E(A,\varrho_A)
\right\}
\Bigg|
=
O_p(b_F^{-1}),
\end{aligned}
\]
where \(h_n=n/b_F.\) Finally, by the uniform cost consistency result,
\[
\max_{A\in\mathcal A}
\sup_{\varrho_A\in\mathcal R_A}
\left|
\widehat{\overline c}_A(\varrho_A)
-
\overline c_A(\varrho_A)
\right|
=o_p(1),
\]
we obtain
\[
\begin{aligned}
\max_{A\in\mathcal A}
\sup_{\varrho_A\in\mathcal R_A}
\Bigg|
V_O(A)
+
\frac n{n_M(A,\varrho_A)}
V_E(A,\varrho_A)
-
V_n(A,\varrho_A)
\Bigg|
=o_p(1).
\end{aligned}
\]

Together with \(h_n\to h,\) this yields
\[
\begin{aligned}
\max_{A\in\mathcal A}
\sup_{\varrho_A\in\mathcal R_A}
\Bigg|
V_O(A)
+
\frac n{n_M(A,\varrho_A)}
V_E(A,\varrho_A)
-
\sigma_h^2(A,\varrho_A)
\Bigg|
=o_p(1).
\end{aligned}
\]
\section{Simulation details}
\label{app:asr}

This section provides the simulation setup and implementation details, followed by additional simulation results.

\subsection{Simulation setup}
\subsubsection{Data generating process and identification}
\label{app:simulation-dgp}

The candidate secondary-outcome collection is \(\mathcal A=\{\{1\},\{1,2\},\{1,2,3\}\}\), and the pilot measures \(A_P=\{1,2,3\}\), so every candidate set contains the first secondary outcome \(S_1\). For each unit, let                       \(X\sim\mathrm{Bernoulli}(0.5)\), \(U\sim\mathrm{Unif}[-1,1]\), and                    \(V,Z,\varepsilon_0,\varepsilon_1 \stackrel{\mathrm{i.i.d.}}{\sim}\mathcal N(0,1)\), with these variables mutually independent.

For \(w\in\{0,1\}\), define the potential secondary outcomes by
\[
S_1(w)=U+0.5w,\qquad
S_2(w)=V+0.5w,\qquad
S_3(w)=V+0.5w+Z,
\]
and the potential primary outcome by
\[
Y(w)
=
0.9w+0.5X
+a_{w,X}S_1(w)
+b_{w,X}S_2(w)
+\varepsilon_w,
\]
where
\[
(a_{1,x},a_{0,x})
=
\begin{cases}
(2,0.5), & x=0,\\
(0.5,2), & x=1,
\end{cases}
\qquad
(b_{1,x},b_{0,x})
=
\begin{cases}
(1.9,0.9), & x=0,\\
(0.9,1.9), & x=1.
\end{cases}
\]

The three data sources are generated as follows:
\begin{itemize}

    \item 
    \textit{Observational sample.}
    Treatment is generated according to \(W^O\mid X,U\sim\mathrm{Bernoulli}(e_O(U))\), where \(e_O(U)=\operatorname{expit}(2U)\). The observed outcomes are \(Y^O=Y(W^O)\) and \(S_k^O=S_k(W^O)\), \(k=1,2,3\).

    \item 
    \textit{Pilot experiment.}
    The pilot measures \(A_P=\{1,2,3\}\) under balanced randomization,
    \(W\mid X\sim\mathrm{Bernoulli}(1/2)\). Experimental primary outcomes are generated only for validating the data generating process (DGP) and are not supplied to any estimator.

    \item
    \textit{Main experiment.}
    For each \(A\in\mathcal A\), the assignment-rule class is
    \[
    \mathcal R_A
    =
    \left\{
    \varrho_A:
    \varrho_A(x)
    =
    p_{A,0}\mathbf 1\{x=0\}
    +
    p_{A,1}\mathbf 1\{x=1\},
    \;
    (p_{A,0},p_{A,1})\in[0.1,0.9]^2
    \right\}.
    \]
    Conditional on the pilot-stage information \(\mathcal F_{\mathrm{pilot}}\), treatment in the main experiment is assigned according to                          \(\widehat\varrho_{\widehat A}(X)\).

\end{itemize}

The observational sample and pilot experiment are generated independently. Conditional on \(\mathcal F_{\mathrm{pilot}}\), the main experimental observations are independent draws under \(P_{E,\widehat A}^{\widehat\varrho_{\widehat A}}\). In the simulation, the per-unit experimental costs are constant with respect to \(X\). Therefore, the expected cost coincides with the conditional cost, and the cost function is known without estimation. 

All candidate secondary-outcome sets satisfy Assumption~\ref{ass:esc_identification}:
\begin{itemize}

    \item 
    \textit{Experimental unconfoundedness.}
    Treatment is randomized conditional on \(X\) in the pilot and, conditional on      \(\mathcal F_{\mathrm{pilot}}\), in the main experiment.

    \item 
    \textit{Conditional external validity.}
    The observational and experimental regimes share the same structural equations conditional on \(X\), with \(P_O^X=P_E^X\); hence \(r(x)=1\).

    \item 
    \textit{Latent unconfoundedness.}
    Since every \(A\in\mathcal A\) contains \(S_1\) and \(S_1(w)=U+0.5w\), conditioning on \(S_1(w)\) determines the latent variable \(U\). The remaining variation in \(Y(w)\) is independent of observational treatment, yielding
    \[
    W^O\indep Y(w)\mid \bS_A(w),X,G=O
    \]
    for every \(A\in\mathcal A\).

    \item 
    \textit{Overlap.}
    The observational latent propensity lies in
    \[
    [\operatorname{expit}(-2),\operatorname{expit}(2)]
    =
    [0.119,0.881],
    \]
    while all candidate experimental assignment probabilities lie in
    \([0.1,0.9]\).

\end{itemize}

The DGP nevertheless contains nontrivial observational confounding. The unadjusted observational contrast is
\[
\tau_{\mathrm{unadj}}
=
\eE(Y^O\mid W^O=1)
-
\eE(Y^O\mid W^O=0)
=
2.928,
\]
whereas the true ATE is
\[
\tau
=
\eE\{Y(1)-Y(0)\}
=
2.225.
\]

\subsubsection{Oracle benchmarks}
\label{app:simulation-benchmarks}

The DGP yields the following primary-outcome regressions:
\[
\mu_{w,\{1\}}(s_1,x)
=
(0.9+0.5b_{w,x})w
+
0.5x
+
a_{w,x}s_1,
\]
\[
\mu_{w,\{1,2\}}(s_1,s_2,x)
=
0.9w
+
0.5x
+
a_{w,x}s_1
+
b_{w,x}s_2,
\]
\[
\mu_{w,\{1,2,3\}}(s_1,s_2,s_3,x)
=
\mu_{w,\{1,2\}}(s_1,s_2,x).
\]

For every \(A\in\mathcal A\),
\[
\overline\mu_{w,A}(x)
=
0.9w
+
0.5x
+
\frac{w}{2}(a_{w,x}+b_{w,x}).
\]

Writing \(s_1\) for the first component of \(\bs_A\), the observational latent propensity scores are
\[
\rho_{1,A}(\bs_A,x)
=
\operatorname{expit}\{2(s_1-0.5)\},
\qquad
\rho_{0,A}(\bs_A,x)
=
1-\operatorname{expit}(2s_1),
\]
which are the same for all three candidate secondary-outcome sets.

The simulation budget and measurement costs are specified as follows:
\begin{itemize}

    \item 
    \textit{Measurement costs.}
    Costs are invariant across treatment arms and covariate strata:
    \[
    c_1(A,x)
    =
    c_0(A,x)
    =
    c(A)
    =
    0.85
    +
    0.15\sum_{k=1}^{3}\mathbf 1\{k\in A\}
    \]
    Consequently,
    \[
    c(\{1\})=1.00,\qquad
    c(\{1,2\})=1.15,\qquad
    c(\{1,2,3\})=1.30.
    \]

    \item
    \textit{Budget and pilot sample size.}
    The observational sample-size grid is \(n\in\{500,1000,\ldots,10000\}\), with      \(n/b=0.8\). Since the pilot measures \(A_P=\{1,2,3\}\), \(c_P=1.30\) and          \(N_b=b/c_P\). The pilot budget proportion is
    \[
    \lambda_{P,b}
    =
    3N_b^{-1/3},
    \qquad
    n_P
    =
    \lfloor\lambda_{P,b}N_b\rfloor
    =
    \lfloor3N_b^{2/3}\rfloor.
    \]
    This allocation satisfies
    \(\lambda_{P,b}\to0\),
    \(\lambda_{P,b}b\to\infty\), and
    \[
    h_n
    =
    \frac{n}{(1-\lambda_{P,b})b}
    \to0.8.
    \]

    \textit{Main experimental size.}
    For a fixed candidate design,
    \[
    n_M(A,\varrho_A)
    =
    \left\lfloor
    \frac{(1-\lambda_{P,b})b}{c(A)}
    \right\rfloor.
    \]

    \textit{Monte Carlo replications.}
    All reported results use \(5{,}000\) replications.

\end{itemize}

The resulting observational variance components are
\[
V_O(\{1\})=18.453,
\qquad
V_O(\{1,2\})
=
V_O(\{1,2,3\})
=
6.017.
\]

For \(w,x\in\{0,1\}\), define
\[
M_{w,A}(x)
=
\eE\left[
\left\{
\mu_{w,A}\{\bS_A(w),x\}
-
\overline\mu_{w,A}(x)
\right\}^{2}
\mid
X=x,G=E
\right].
\]

The structural equations imply
\[
M_{w,\{1\}}(x)
=
\frac{a_{w,x}^2}{3},
\]
and
\[
M_{w,\{1,2\}}(x)
=
M_{w,\{1,2,3\}}(x)
=
\frac{a_{w,x}^2}{3}
+
b_{w,x}^2.
\]

For an assignment rule with \(\varrho_A(x)=p_{A,x}\), the experimental variance component is
\[
V_E(A,\varrho_A)
=
\frac{1}{2}
\sum_{x\in\{0,1\}}
\left\{
\frac{M_{1,A}(x)}{p_{A,x}}
+
\frac{M_{0,A}(x)}{1-p_{A,x}}
\right\}.
\]

Because measurement costs do not depend on treatment assignment, minimizing            \(\overline c_A(\varrho_A)V_E(A,\varrho_A)\) for a fixed \(A\) is equivalent to minimizing       \(V_E(A,\varrho_A)\). The optimization separates across the two covariate strata, with
\[
p_{A,x}^*
=
\frac{\sqrt{M_{1,A}(x)}}
{\sqrt{M_{1,A}(x)}+\sqrt{M_{0,A}(x)}}.
\]

All resulting probabilities lie in \([0.1,0.9]\), so they are also the minimizers over \(\mathcal R_A\). The optimal assignment probabilities and corresponding experimental variance components are
\[
\begin{array}{c|ccc}
A
&
\varrho_A^*(0)
&
\varrho_A^*(1)
&
V_E(A,\varrho_A^*)
\\
\hline
\{1\}
& 0.800 & 0.200 & 2.083
\\
\{1,2\}
& 0.702 & 0.298 & 10.040
\\
\{1,2,3\}
& 0.702 & 0.298 & 10.040
\end{array}
\]

Since \(h_n\to0.8\), the asymptotic variance relevant for the oracle design is
\[
\sigma_{0.8}^2(A,\varrho_A)
=
V_O(A)
+
0.8c(A)V_E(A,\varrho_A).
\]

Under the optimal treatment-assignment rule for each candidate set, the resulting asymptotic variances are
\[
\begin{array}{c|cccc}
A
&
V_O(A)
&
c(A)
&
V_E(A,\varrho_A^*)
&
\sigma_{0.8}^2(A,\varrho_A^*)
\\
\hline
\{1\}
& 18.453 & 1.000 & 2.083 & 20.120
\\
\{1,2\}
& 6.017 & 1.150 & 10.040 & 15.254
\\
\{1,2,3\}
& 6.017 & 1.300 & 10.040 & 16.459
\end{array}
\]

Thus, the unique oracle design is
\[
A^*=\{1,2\},
\qquad
\left(
\varrho_{A^*}^*(0),
\varrho_{A^*}^*(1)
\right)
=
(0.702,0.298).
\]

The set \(\{1\}\) omits useful prognostic information, whereas \(\{1,2,3\}\) incurs the cost of measuring the redundant outcome \(S_3\). For \(A=\{1,2\}\), balanced assignment gives \(\sigma_{0.8}^2(\{1,2\},1/2)=16.757\), compared with \(15.254\) under the oracle assignment rule.

At a finite budget, the corresponding design criterion is
\[
V_n(A,\varrho_A)
=
V_O(A)
+
h_n c(A)V_E(A,\varrho_A).
\]

Direct evaluation over the full simulation grid confirms that \(A^*=\{1,2\}\) is also the unique minimizer of \(V_n(A,\varrho_A^*)\) for every \(n\in\{500,1000,\ldots,10000\}\).

The main simulation compares eleven methods under a common pilot-budget convention:
\begin{itemize}

    \item 
    six fixed-set designs, obtained by combining each \(A\in\mathcal A\) with either balanced assignment or a pilot-learned adaptive assignment rule;

    \item 
    \textsc{EfficientESC} and \textsc{EfficientESC+}, which learn both the secondary-outcome set and treatment-assignment rule;

    \item 
    the regret-optimal method adapted from \citet{epanomeritakis2025learning};

    \item 
    the oracle-rule benchmarks Oracle and Oracle+, which implement \((A^*,\varrho_{A^*}^*)\).
\end{itemize}

The same pilot expenditure is deducted for all eleven methods, and their main experimental sample sizes are determined from the remaining budget. For the oracle-rule benchmark, only the design is treated as known: the nuisance functions, treatment effect, and standard error are estimated from the realized observational and main experimental samples.

\subsection{Implementation details}
\label{app:sim-imple}

Design learning uses \(K_P=5\) folds, whereas main effect estimation uses \(K_M=2\) folds. For main effect estimation, all nuisance functions are refitted using the observational and main experimental training folds. For \textsc{EfficientESC+}, pilot effect estimation also uses \(K_M=2\) folds, with new observational and pilot fold partitions and all nuisance functions refitted on the corresponding training folds, as detailed in Appendix~\ref{app:plus-implementation}. Each fitted nuisance function is evaluated only on its corresponding held-out fold. The nuisance fits used for design learning are not reused in either effect estimator.

For each treatment arm, \(\mu_{w,A}\) is fitted by ordinary least squares using        \(X\), the outcomes in \(\bS_A\), and interactions between \(X\) and each outcome in   \(\bS_A\). The regression for \(\overline\mu_{w,A}\) regresses the fitted values of    \(\mu_{w,A}\) in the experimental sample on \(X\). The binary nuisance models are fitted by logistic regression. For each arm, the sample-membership regression conditional on \((\bS_A,X)\) includes \(X\), the outcomes in \(\bS_A\), and their interactions with \(X\). The corresponding regression conditional only on \(X\), the observational treatment-probability regression, and the marginal sample-membership regression use \(X\) as the predictor. No regularization or hyperparameter tuning is used. The logistic regressions using $(\bS_A,X)$ to distinguish observational from experimental observations are intentionally misspecified under this DGP, while the outcome regressions are correctly specified. This implementation provides a stress test of the finite-sample robustness of \textsc{EfficientESC} to nuisance-model misspecification.

Sample-membership probabilities entering the ratio representations are clipped to      \([0.01,0.99]\). Estimated observational treatment probabilities and the resulting     \(\rho_{w,A}\) are clipped to \([0.05,0.95]\), the estimated density ratio is restricted to \([0.1,10]\), and candidate treatment-assignment probabilities are restricted to \([0.1,0.9]\). The fixed clipping constants used in the simulations are finite-sample stabilization choices and are distinct from the asymptotic clipping sequence in Appendix~\ref{app:planning-nuisance}.

For each candidate set \(A\), the two stratum-specific assignment probabilities are obtained by minimizing \(\widehat{\overline c}_A(\varrho_A)
\widehat V_E^{\mathrm{pilot}}(A,\varrho_A)\) over \([0.1,0.9]^2\). We use L-BFGS-B, initialized at \((0.5,0.5)\), with a maximum of \(500\) iterations and
\texttt{factr}\(=10^7\). The three candidate secondary-outcome sets are enumerated
directly and compared using \(\widehat V^{\mathrm{pilot}}_n(A,\widehat\varrho_A)\).
Because \(X\) has only two strata in the simulation, this is a two-dimensional numerical optimization. We do not claim that the same optimization is computationally simple for arbitrary assignment-rule class or treatment-dependent costs.

We additionally implement a regret-optimal method following \citet{epanomeritakis2025learning}, adapted to the candidate secondary-outcome sets and treatment-assignment rules considered in our simulation. For each \(A\in\mathcal A\), the observational sample and the balanced pilot are used to estimate the quantities entering the regret criterion, including the observational variance contribution, the experimental precision attainable under the corresponding assignment rule, and the sensitivity of the target estimand to secondary outcomes that are not measured experimentally. No main experimental outcomes are used in this design step. We restrict the shrinkage weights of \citet{epanomeritakis2025learning} to one for experimentally measured secondary outcomes, so that the benchmark differs across candidate sets through which secondary outcomes are learned experimentally and through the resulting treatment allocation.

For each \(A\), let \(\widehat\varrho_A^{\,R}\) denote the sensitivity-weighted treatment-assignment rule, with the main experimental sample size determined by the same remaining budget and measurement cost \(c(A)\) as for the other methods. Let \(\widehat\alpha(A,\widehat\varrho_A^{\,R})\) denote the estimated variance component and \(\widehat\beta(A)\) the estimated worst-case squared-bias
component. We first compute
\[
\widehat\alpha^*
=
\min_{A\in\mathcal A}
\widehat\alpha(A,\widehat\varrho_A^{\,R}),
\qquad
\widehat\beta^*
=
\min_{A\in\mathcal A}
\widehat\beta(A),
\]
and select
\[
\widehat A_R
\in
\arg\min_{A\in\mathcal A}
\max\left\{
\frac{
\widehat\alpha(A,\widehat\varrho_A^{\,R})
}{
\widehat\alpha^*
},
\frac{
\widehat\beta(A)
}{
\widehat\beta^*
}
\right\},
\]
using the convention \(0/0=1\). The resulting main experiment uses \((\widehat A_R,\widehat\varrho_{\widehat A_R}^{\,R})\). Thus, the regret-optimal method balances normalized variance and worst-case bias sensitivity rather than directly minimizing the ESC variance criterion \(\widehat V_n^{\mathrm{pilot}}(A,\varrho_A)\).

All simulations use master seed \(20260823\), with separate deterministic random-number streams for observational sampling, the pilot, pilot-stage cross-fitting folds, main experimental potential outcomes and assignments, and final cross-fitting folds. Random-number generation uses the L'Ecuyer-CMRG generator. 

\subsection{Additional simulation results}
\label{app:add-sim}
This section presents additional simulation results on empirical size and power of our testing procedure, oracle-design recovery, and sensitivity to the pilot budget proportion and observation-to-budget ratio (i.e., the ratio of the observational sample size to the budget). It also compares \textsc{EfficientESC} with the balanced designs that use the full experimental budget without a pilot. Additional experiments examine the robustness of the method when some candidate secondary-outcome sets violate latent unconfoundedness, as well as its behavior when the oracle secondary-outcome set is non-unique. We also investigate alternative cost and budget settings. Finally, we extend the simulation setting to more complex scenarios, including those with four secondary outcomes or a continuous covariate.

\subsubsection{Empirical size and power}
\label{app:sim-empirical}

We examine finite-sample inference for \textsc{EfficientESC}, the oracle-rule benchmark, regret-optimal, and the naive design used in the main comparison. The naive design fixes \(A=\{1,2,3\}\) and \(\varrho(X)=1/2\), while retaining the same pilot-budget deduction as the other methods. It is therefore distinct from the no-pilot full-budget designs considered in Appendix~\ref{app:full-budget-fixed}. For each method and replication, we use its estimated \(95\%\) Wald confidence interval. For \textsc{EfficientESC}, this is given by \eqref{eq:final-confidence-interval}. A two-sided level-\(0.05\) test of \(H_0:\tau=\tau_0\) rejects when \(\tau_0\) lies outside this interval.

Table~\ref{tab:testing-size-power} reports rejection frequencies for
\(n=1000,2000,\ldots,10000\), under the true null \(\tau_0=\tau=2.225\) and the false null values \(\tau_0\in\{2.1,2.0,1.9\}\). The empirical sizes of all four methods remain close to the nominal \(5\%\) level. Power increases with \(n\) and as the false null moves farther from the true effect. The power of \textsc{EfficientESC} closely tracks that of the oracle-rule benchmark and is generally larger than that of both the naive design and the regret-optimal method. Across the non-saturated cases, the regret-optimal method generally achieves power between \textsc{EfficientESC} and the naive design.

\begin{table}[t]
\centering
\scriptsize
\caption{
Empirical sizes and powers of the two-sided Wald tests at $\alpha=5\%$. The true effect is $\tau=2.225$. Naive denotes the balanced design with $A=\{1,2,3\}$ and $\varrho(X)=1/2$, with the common pilot budget proportion. Regret-optimal denotes the comparator based on the minimax proportional-regret design of \citet{epanomeritakis2025learning}. 
}
\vspace{1em}
\label{tab:testing-size-power}

\begingroup
\setlength{\tabcolsep}{3.2pt}
\renewcommand{\arraystretch}{1.06}

\resizebox{\linewidth}{!}{
\begin{tabular}{
    r
    r r r r
    @{\hspace{1.2em}}
    r r r r
}
\hline

&
\multicolumn{4}{c}{Size: $\tau_0=2.225$}
&
\multicolumn{4}{c}{Power: $\tau_0=2.1$}
\\
\cline{2-5}\cline{6-9}
\noalign{\vskip 0.35em}

$n$
& \textsc{EfficientESC}
& Oracle
& Naive
& \shortstack[c]{Regret-\\optimal}
& \textsc{EfficientESC}
& Oracle
& Naive
& \shortstack[c]{Regret-\\optimal}
\\
\hline

1000
& 0.056 & 0.053 & 0.054 & 0.049
& 0.160 & 0.150 & 0.131 & 0.140
\\
2000
& 0.056 & 0.058 & 0.051 & 0.047
& 0.258 & 0.254 & 0.224 & 0.239
\\
3000
& 0.051 & 0.054 & 0.057 & 0.052
& 0.377 & 0.380 & 0.324 & 0.356
\\
4000
& 0.051 & 0.055 & 0.051 & 0.049
& 0.472 & 0.471 & 0.404 & 0.438
\\
5000
& 0.048 & 0.048 & 0.047 & 0.047
& 0.590 & 0.594 & 0.509 & 0.555
\\
6000
& 0.056 & 0.056 & 0.056 & 0.050
& 0.654 & 0.652 & 0.569 & 0.614
\\
7000
& 0.052 & 0.055 & 0.053 & 0.053
& 0.732 & 0.733 & 0.648 & 0.699
\\
8000
& 0.050 & 0.050 & 0.049 & 0.047
& 0.779 & 0.779 & 0.704 & 0.745
\\
9000
& 0.047 & 0.047 & 0.053 & 0.047
& 0.831 & 0.829 & 0.759 & 0.799
\\
10000
& 0.052 & 0.053 & 0.057 & 0.050
& 0.863 & 0.861 & 0.797 & 0.832
\\

\hline
\noalign{\vskip 0.60em}

&
\multicolumn{4}{c}{Power: $\tau_0=2.0$}
&
\multicolumn{4}{c}{Power: $\tau_0=1.9$}
\\
\cline{2-5}\cline{6-9}
\noalign{\vskip 0.35em}

$n$
& \textsc{EfficientESC}
& Oracle
& Naive
& \shortstack[c]{Regret-\\optimal}
& \textsc{EfficientESC}
& Oracle
& Naive
& \shortstack[c]{Regret-\\optimal}
\\
\hline

1000
& 0.371 & 0.359 & 0.300 & 0.344
& 0.635 & 0.621 & 0.530 & 0.608
\\
2000
& 0.643 & 0.643 & 0.561 & 0.620
& 0.920 & 0.913 & 0.861 & 0.908
\\
3000
& 0.824 & 0.821 & 0.740 & 0.800
& 0.988 & 0.989 & 0.967 & 0.982
\\
4000
& 0.928 & 0.925 & 0.874 & 0.905
& 0.999 & 0.999 & 0.992 & 0.998
\\
5000
& 0.971 & 0.976 & 0.940 & 0.962
& 1.000 & 1.000 & 0.999 & 1.000
\\
6000
& 0.986 & 0.987 & 0.970 & 0.984
& 1.000 & 1.000 & 1.000 & 1.000
\\
7000
& 0.995 & 0.996 & 0.987 & 0.994
& 1.000 & 1.000 & 1.000 & 1.000
\\
8000
& 0.999 & 0.999 & 0.995 & 0.998
& 1.000 & 1.000 & 1.000 & 1.000
\\
9000
& 1.000 & 1.000 & 0.998 & 1.000
& 1.000 & 1.000 & 1.000 & 1.000
\\
10000
& 1.000 & 1.000 & 0.999 & 1.000
& 1.000 & 1.000 & 1.000 & 1.000
\\

\hline
\end{tabular}
}

\endgroup
\end{table}

\subsubsection{Sensitivity to the pilot budget proportion}
\label{app:sensi-pilot-alo}
The main simulation uses \(\lambda_{P,b}=3N_b^{-1/3}\). To examine sensitivity to this choice, we repeat the complete \textsc{EfficientESC} method under
\[
\lambda_{P,b}
=
a_PN_b^{-1/3},
\qquad
a_P\in\{1,2,3,4,5\}.
\]
The total experimental budget \(b\) is held fixed at each value of \(n\). Changing \(a_P\) therefore changes only how that budget is divided between the pilot and the main experiment: a larger \(a_P\) provides more data for experimental design but leaves less budget for final effect estimation.

This comparison isolates the finite-sample trade-off between learning the design more accurately and reserving experimental resources for the main experiment.

\begin{figure}[t]
    \centering
    \includegraphics[width=1.0\textwidth]
    {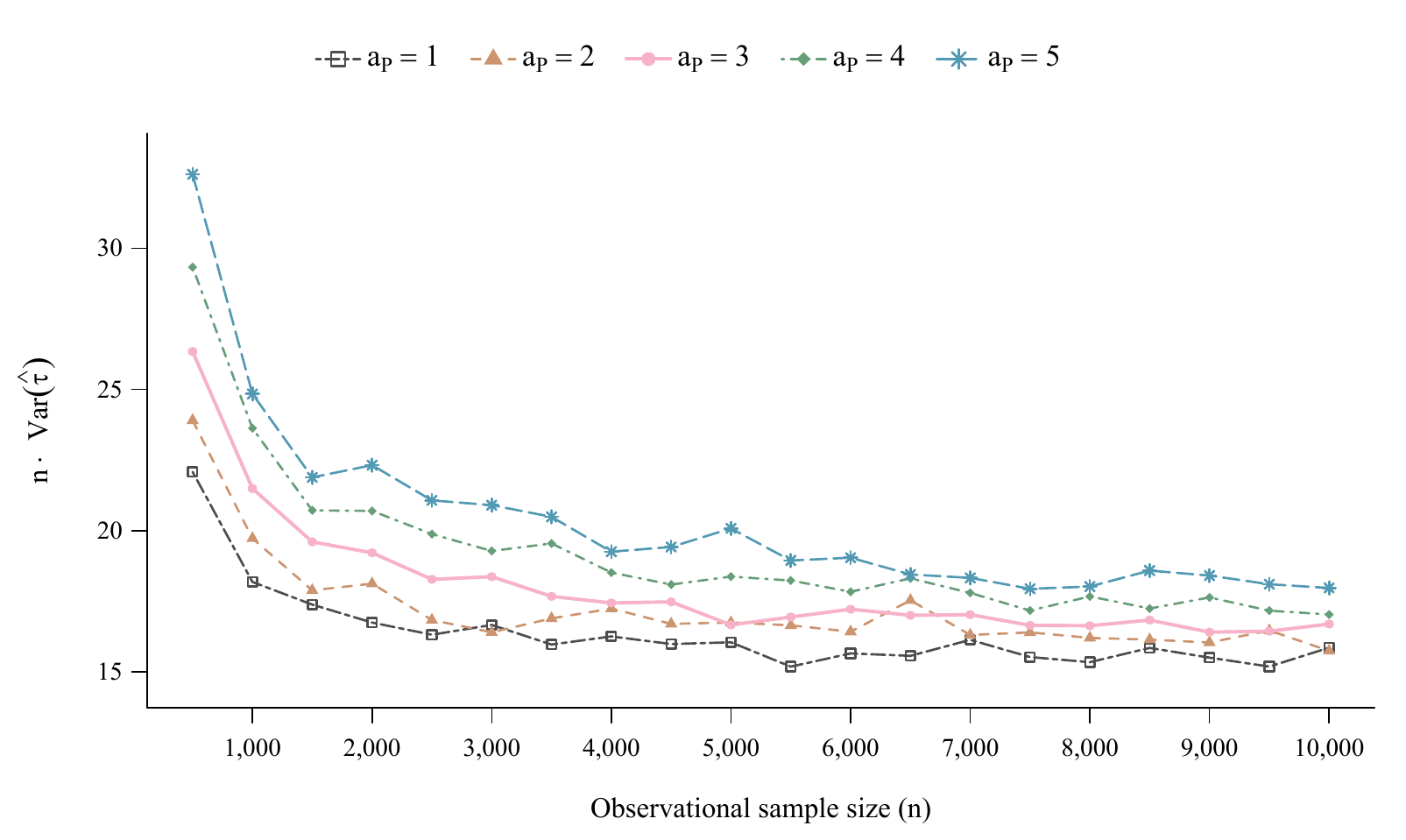}
    \caption{
    Sensitivity of \textsc{EfficientESC} to the pilot budget proportion
    \(\lambda_{P,b}=a_PN_b^{-1/3}\) for \(a_P\in\{1,2,3,4,5\}\). 
    }
    \label{fig:pilot-sensitivity}
\end{figure}

\begin{figure}[t]
    \centering
    \includegraphics[width=1.0\linewidth]
    {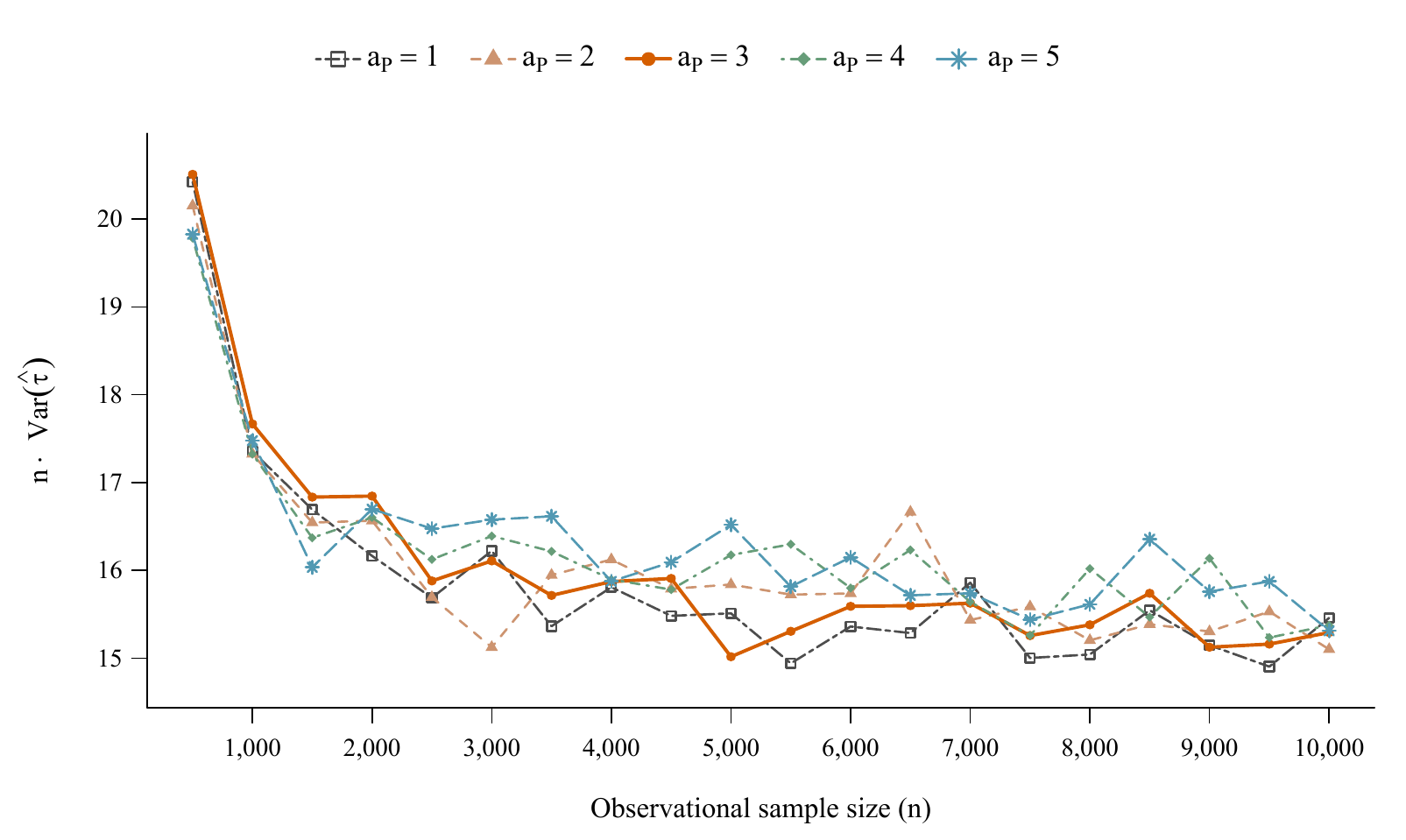}
    \caption{
    Sensitivity of \textsc{EfficientESC+} to the pilot budget proportion
    \(\lambda_{P,b}=a_PN_b^{-1/3}\) for \(a_P\in\{1,2,3,4,5\}\).
    }
    \label{fig:pilot-plus-sensitivity}
\end{figure}

Figure~\ref{fig:pilot-sensitivity} shows that the normalized variance generally decreases as \(a_P\) becomes smaller for a given observational sample size. The differences are most obvious at smaller sample sizes. For all five choices of \(a_P\), the normalized variance decreases and gradually stabilizes with increasing \(n\), consistent with Theorem~\ref{thm:end_to_end}. We repeat this sensitivity analysis for \textsc{EfficientESC+}. Figure~\ref{fig:pilot-plus-sensitivity} shows that \textsc{EfficientESC+} is not sensitive to $a_P$. The variation across different values of $a_P$ gradually diminishes as $n$ increases for the original estimator. \textsc{EfficientESC+} exhibits relatively stable performance across different choices of the constant factor as discussed in Remark~\ref{rem:pilot_allocation_choice}.

\subsubsection{Sensitivity to the observation-to-budget ratio}
\label{app:sensi-stb-rat}

The main simulation fixes the observation-to-budget ratio at \(n/b=0.8\). We vary this ratio to examine how the performance of \textsc{EfficientESC} changes when the amount of observational information and the experimental budget grow at different relative rates. For each prespecified value of \(n/b\), we determine the experimental budget at each \(n\) and recompute \(N_b\), the pilot size, and the remaining main experimental budget using the same pilot budget proportion.

\begin{figure}[t]
\centering
\includegraphics[width=1.0\linewidth]{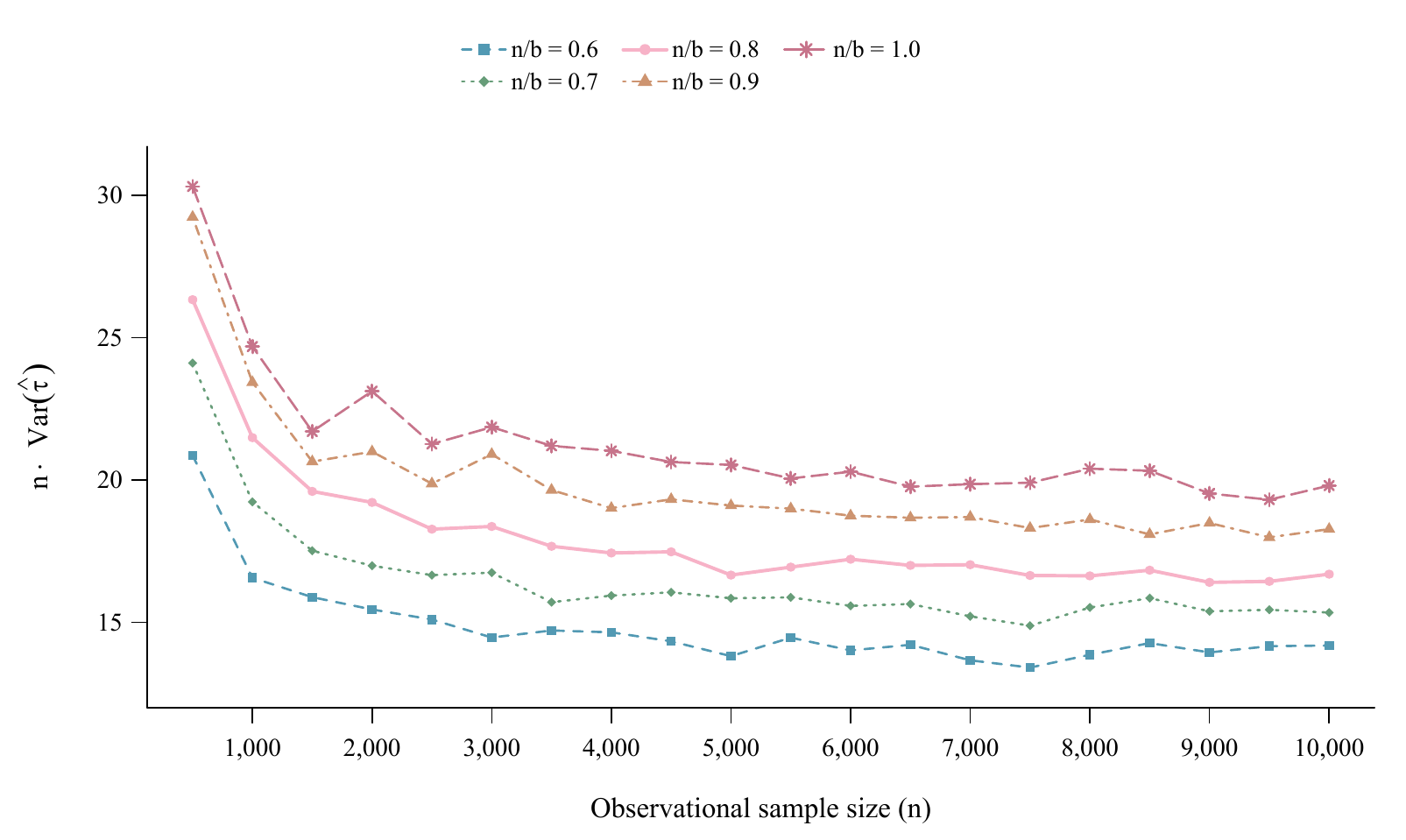}
\caption{Sensitivity of \textsc{EfficientESC} to the observation-to-budget ratio. The figure plots \(n\,\operatorname{Var}(\widehat\tau)\) against the observational sample size \(n\) for \(n/b\in\{0.6,0.7,0.8,0.9,1.0\}\). Smaller values of \(n/b\) correspond to larger experimental budgets at a fixed \(n\).}
\label{fig:sensi-stb-rat}
\end{figure}

Figure~\ref{fig:sensi-stb-rat} shows a clear ordering across the five observation-to-budget ratios. For a fixed observational sample size \(n\), smaller values of \(n/b\), which correspond to larger experimental budgets, lead to smaller normalized variances in the main experiment. Thus, holding the observational information fixed, a larger experimental budget improves the efficiency of the treatment effect estimator. At the same time, all curves stabilize as \(n\) increases, which is consistent with convergence to their respective asymptotic limits.

These results complement the main findings in two ways. First, they show that the relative amount of experimental budget has a direct effect on efficiency through the precision of the main experimental estimator. Second, together with the comparisons in the main simulation, they highlight that secondary outcomes are useful not only for debiasing under selection but also for improving estimation efficiency.

\subsubsection{Full-budget comparison for prespecified designs}
\label{app:full-budget-fixed}
The main simulation uses a common pilot budget proportion for all methods so that their final experiments are conducted with the same post-pilot budget. This provides a comparison of design choices, but it is conservative for the balanced designs: once both the secondary-outcome set and the treatment-assignment rule are fixed in advance, these methods do not require an experimental pilot. We therefore compare seven methods. The three prespecified designs measure $A=\{1\}$, $\{1,2\}$, or $\{1,2,3\}$, use balanced assignment, and devote the full budget to the main experiment.
\textsc{EfficientESC} and \textsc{EfficientESC+}, by contrast, retain their original pilot-main allocation and learn the same design.

\begin{figure}[t]
    \centering
    \includegraphics[width=1.0\linewidth]
    {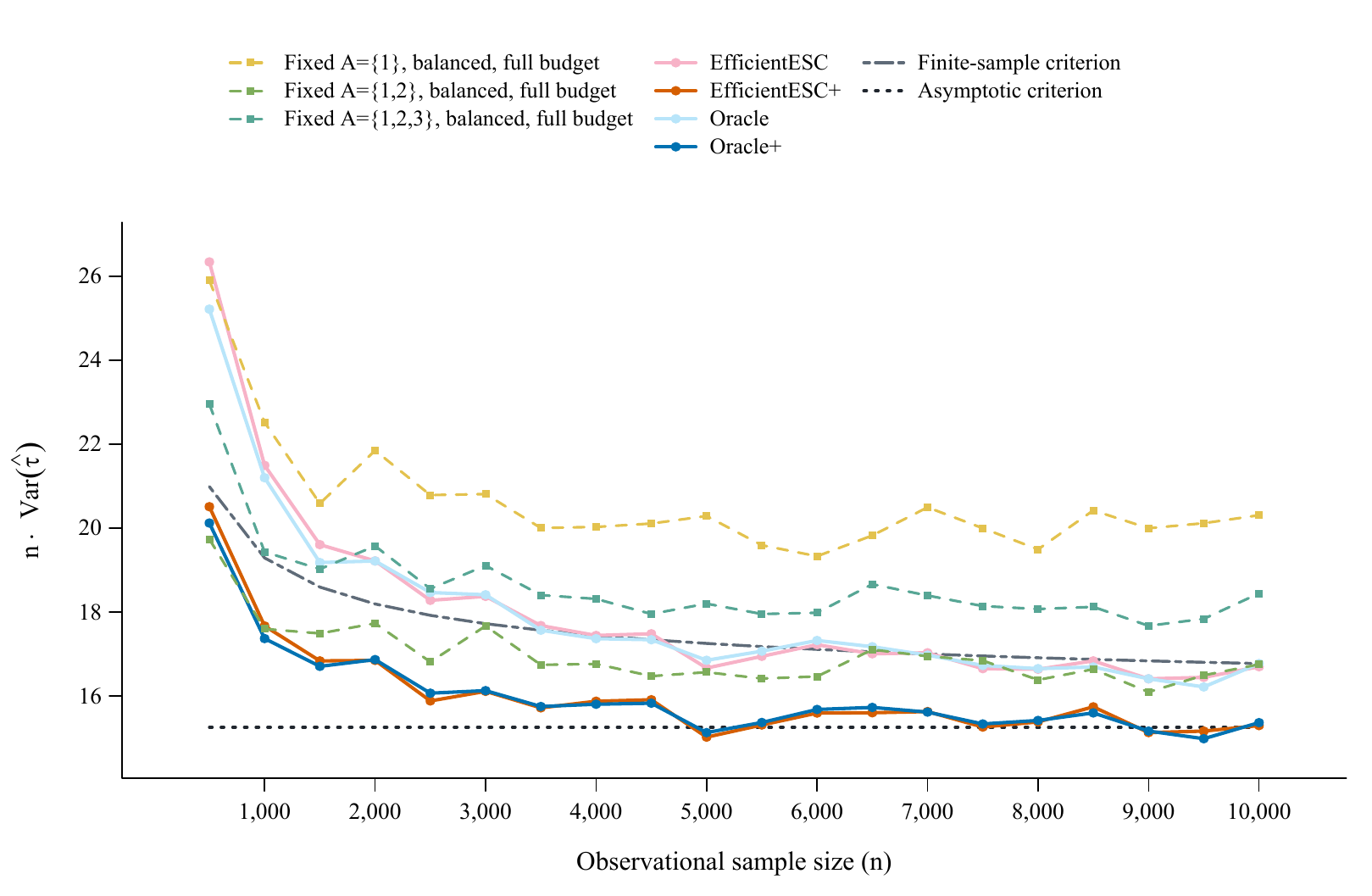}
    \caption{
    Full-budget comparison with seven methods. The three fixed balanced designs use the full budget for the main experiment. 
    }
    \label{fig:full-budget-fixed}
\end{figure}

This comparison is different from the comparison in the main paper. It asks whether the variance reduction achieved by learning the secondary-outcome set and treatment-assignment rule is sufficient to offset the finite-sample experimental budget used for experimental design when the alternative is a fully prespecified design that can devote its entire budget to final estimation.

Figure~\ref{fig:full-budget-fixed} shows that, at smaller sample sizes, the full-budget balanced design with $A=\{1,2\}$ has smaller normalized variance than \textsc{EfficientESC}, while \textsc{EfficientESC+} performs comparably to this optimal full-budget balanced design. As $n$ increases, \textsc{EfficientESC} catches up with the full-budget balanced design with $A=\{1,2\}$ and achieves smaller normalized variance than the designs with $A=\{1\}$ and $A=\{1,2,3\}$. More importantly, \textsc{EfficientESC+} outperforms all three full-budget balanced designs and closely tracks Oracle+ at larger sample sizes. Crucially, these efficiency gains do not require prior knowledge of the oracle secondary-outcome set.

\subsubsection{Violation of the latent unconfoundedness}
\label{app:e1-validity}

\begin{figure}[t]
    \centering
    \includegraphics[width=1.0\linewidth]{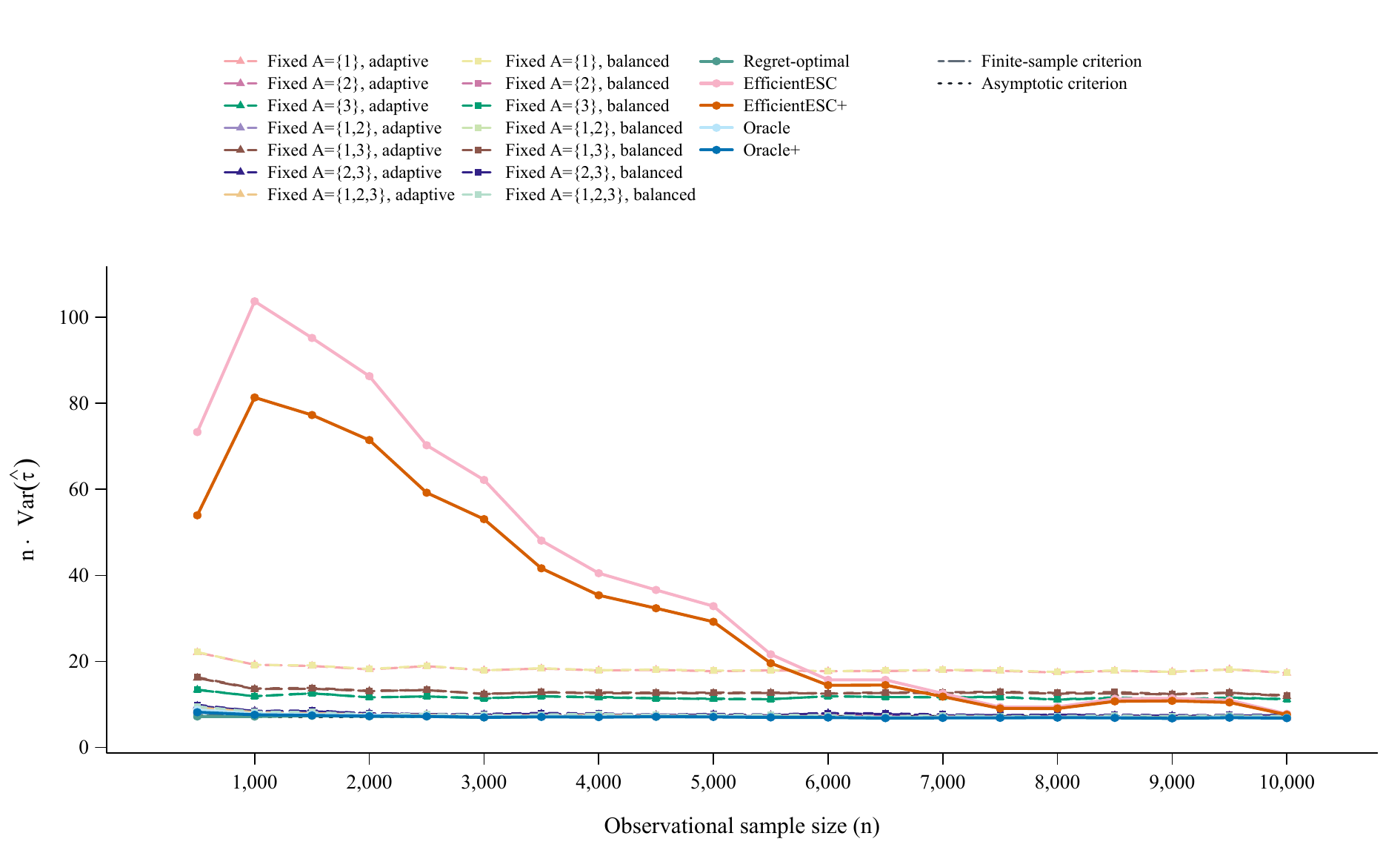}
    \caption{Normalized variance of the competing methods when the candidate collection includes the invalid sets $\{2\}$, $\{3\}$, and $\{2,3\}$.}
    \label{fig:e1-normalized-variance}
\end{figure}

\begin{figure}[t]
    \centering
    \includegraphics[width=0.75\linewidth]{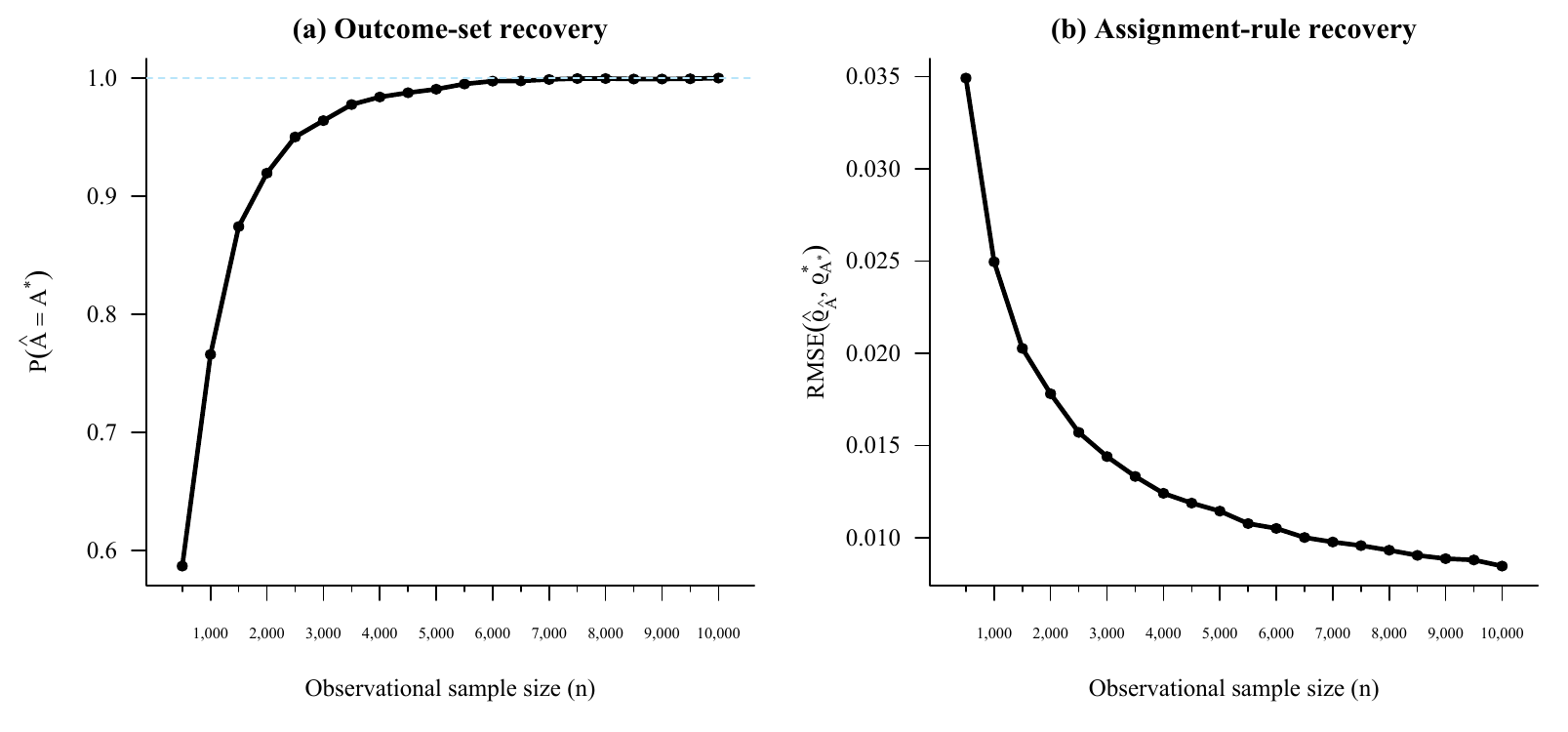}
    \caption{Recovery of the valid oracle design as the observational sample size increases.}
    \label{fig:e1-design-recovery}
\end{figure}

\begin{figure}[t]
    \centering
    \includegraphics[width=0.75\linewidth]{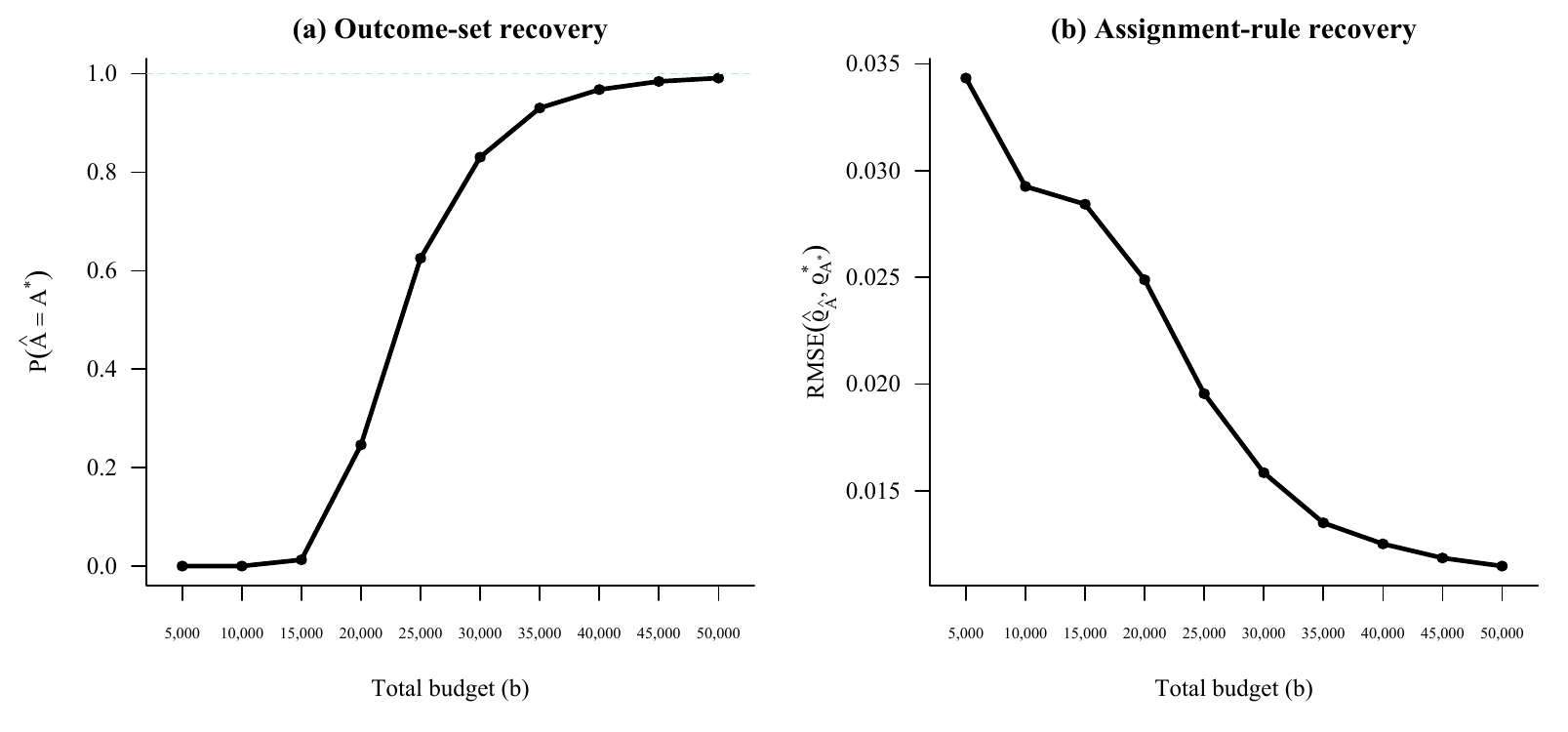}
    \caption{Recovery of the valid oracle design as the budget increases at fixed $n=5000$.}
    \label{fig:e1-budget-design-recovery}
\end{figure}

\begin{figure}[t]
    \centering
    \includegraphics[width=1.0\linewidth]{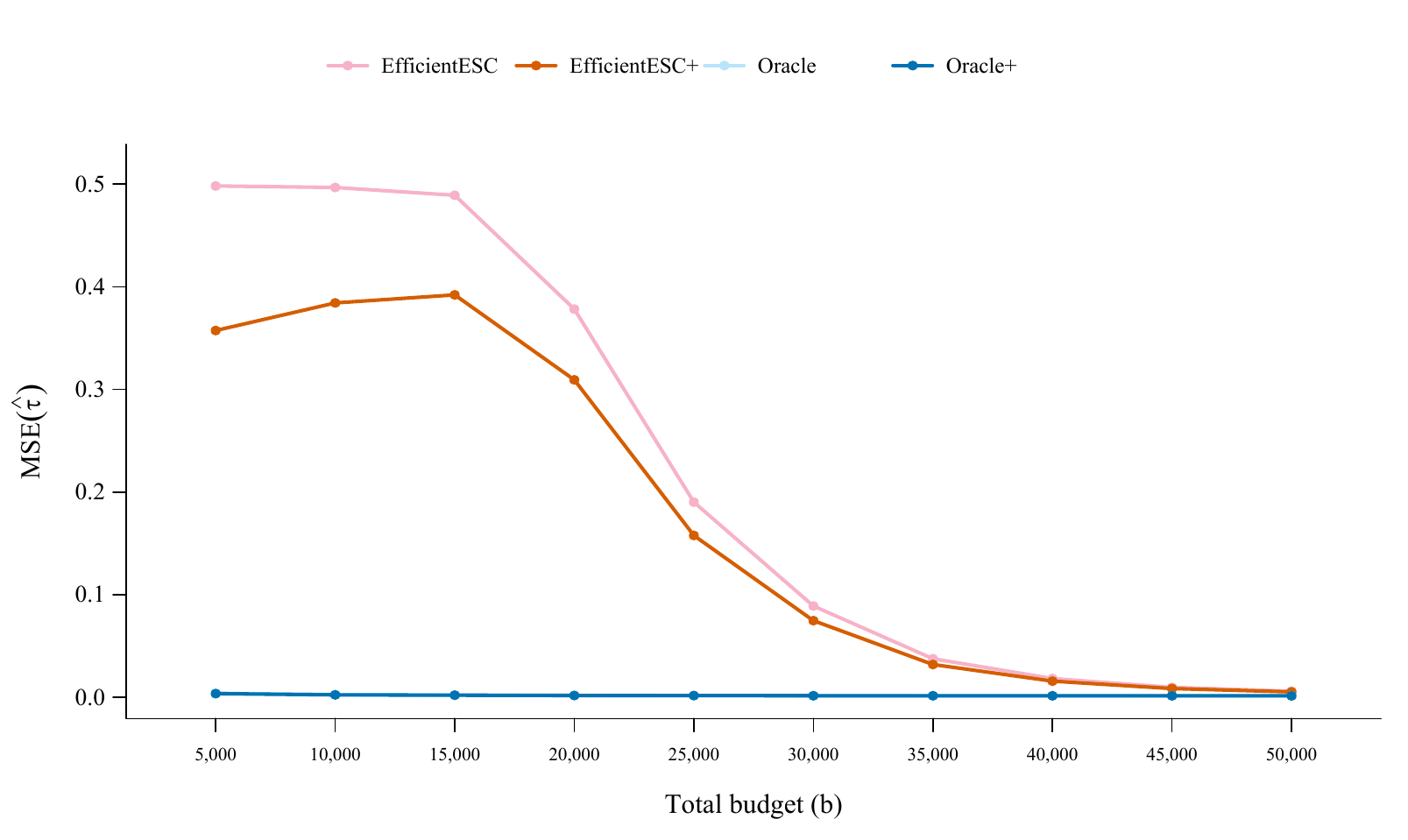}
    \caption{Empirical MSE of the ATE estimators as the experimental budget increases at fixed $n=5000$.}
    \label{fig:e1-budget-mse}
\end{figure}

\begin{figure}[t]
    \centering
    \includegraphics[width=0.75\linewidth]{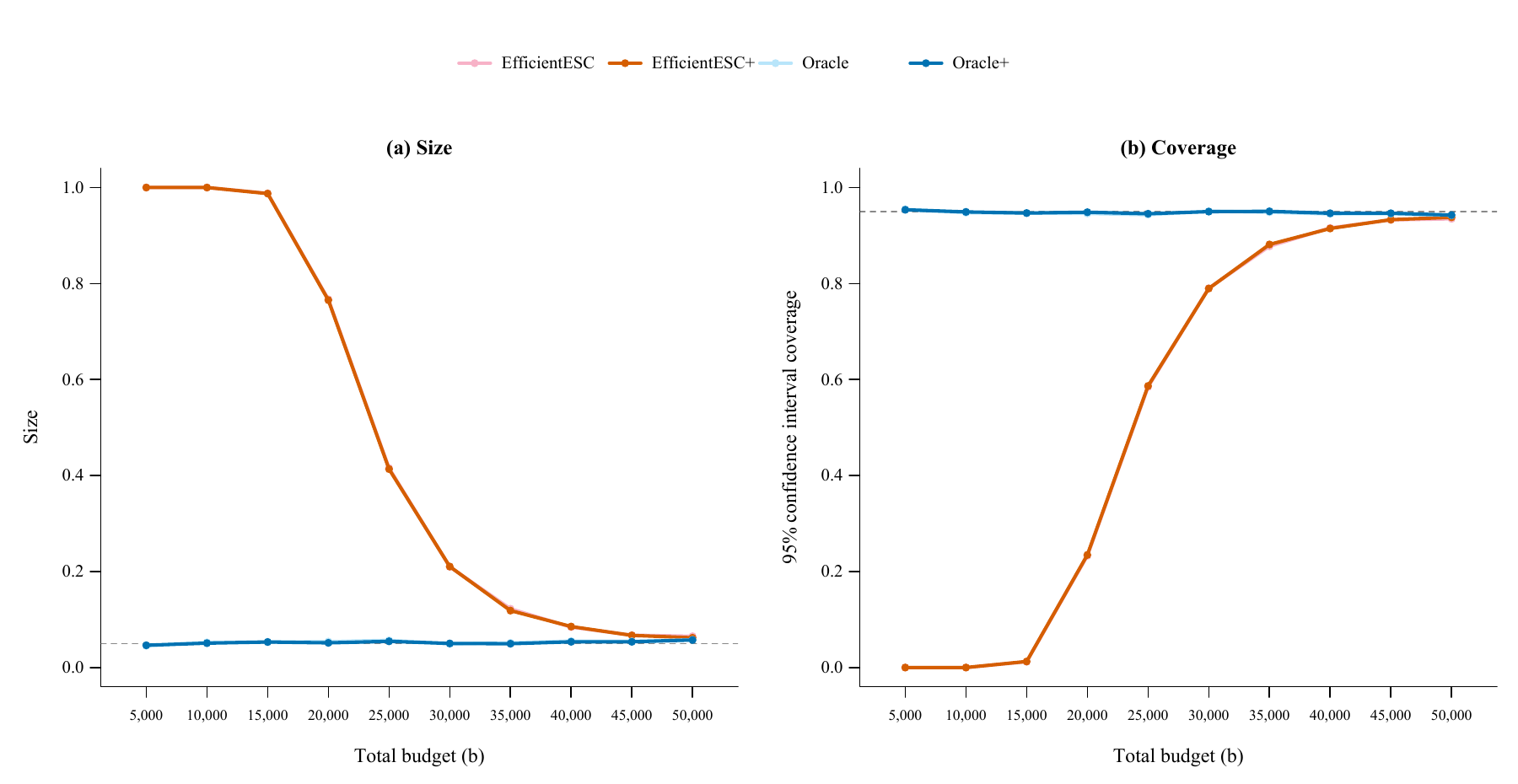}
    \caption{Empirical test size and confidence interval coverage as the experimental budget increases at fixed $n=5000$, with invalid candidate sets included.}
    \label{fig:e1-budget-size-coverage}
\end{figure}

We retain the data generating process (DGP) described in Section~\ref{app:simulation-dgp}, but expand the candidate collection from three prespecified sets to all seven nonempty subsets of $\{1,2,3\}$. The pilot continues to measure all three secondary outcomes, allowing every candidate set to be evaluated using the same pilot sample. Under this DGP, $S_1(w)=U+0.5w$ reveals the latent confounder $U$. Since $S_2$ and $S_3$ depend on variables independent of $U$, define the valid and invalid collections of secondary-outcome sets as 
\(
\mathcal A
=
\{\{1\},\{1,2\},\{1,3\},\{1,2,3\}\},
\,
\mathcal A'
=
\{\{2\},\{3\},\{2,3\}\}.
\)
For every $w\in\{0,1\}$, \(W^O \mathrel{\indep} Y(w)\mid\bS_A(w),X,G=O,\, A\in\mathcal A,\) whereas \(W^O\not\!\indep Y(w)\mid
\bS_A(w),X,G=O,\, A\in\mathcal A'.\) 
We restrict the oracle benchmarks to $\mathcal A$, while allowing the proposed method and fixed-set comparisons to include all seven candidates. We first examine performance as the observational sample size increases with $n/b=0.1$, and then vary the experimental budget while fixing $n=5000$.

Figures~\ref{fig:e1-normalized-variance} and \ref{fig:e1-design-recovery} examine the consequences of including invalid candidate sets as the observational sample size increases. Figure~\ref{fig:e1-normalized-variance} shows that both \textsc{EfficientESC} and \textsc{EfficientESC+} exhibit larger normalized variances at smaller sample sizes than the valid-oracle benchmarks. Their normalized variances decrease as $n$ increases and gradually approach the oracle benchmarks. Notably, some fixed designs based on invalid secondary-outcome sets also exhibit relatively low normalized variances. However, this does not imply better estimation performance, since the corresponding estimators are biased due to violations of latent unconfoundedness. Figure~\ref{fig:e1-design-recovery} further illustrates the improvement in design learning: the probability of selecting the valid oracle set $\{1,2\}$ increases toward one as $n$ grows, while the RMSE of the learned treatment-assignment rule decreases. These results suggest that, despite the inclusion of invalid candidates, the proposed procedure can increasingly distinguish the valid oracle design as more observational information becomes available. 

Figures~\ref{fig:e1-budget-design-recovery}, \ref{fig:e1-budget-mse}, and \ref{fig:e1-budget-size-coverage} further investigate how the experimental budget affects design recovery and subsequent estimation when the observational sample size is fixed. Figure~\ref{fig:e1-budget-design-recovery} shows that increasing the budget improves the recovery of the valid oracle design, with the probability of selecting the oracle set increasing toward one. Meanwhile, the RMSE of the learned treatment-assignment rule steadily decreases, indicating increasingly accurate recovery of the oracle allocation rule. Figure~\ref{fig:e1-budget-mse} demonstrates how these improvements translate into the overall performance of the ATE estimators. The MSE of both proposed methods decreases substantially with the experimental budget, reflecting the combined benefits of more accurate design selection and increased main-experiment sample sizes. Across the budget range, \textsc{EfficientESC+} achieves smaller MSE than \textsc{EfficientESC}, highlighting the finite-sample benefit of reusing the pilot sample. Both methods approach the oracle benchmarks as the budget increases. Finally, Figure~\ref{fig:e1-budget-size-coverage} examines the implications for statistical inference of \textsc{EfficientESC}. At smaller budgets, the empirical test size of the proposed methods deviates substantially from its nominal level, while the coverage of their confidence intervals falls below the nominal level. As the budget increases, the empirical test size approaches its nominal level and confidence interval coverage improves toward the target, closely tracking the oracle benchmarks. 

Taken together, these results demonstrate that including invalid candidate sets can lead to substantial finite-sample estimation bias and unreliable inference. Increasing the experimental budget improves the ability to recover a valid design and, consequently, the reliability of ATE estimation and statistical inference. Reusing the pilot sample further improves finite-sample estimation efficiency, although sufficient experimental resources remain important for reliable design selection.

\subsubsection{Violation of Assumption~\ref{ass:design_learning} (iv)}
\label{app:e3-tie}

\begin{figure}[t]
    \centering
    \includegraphics[width=1\linewidth]{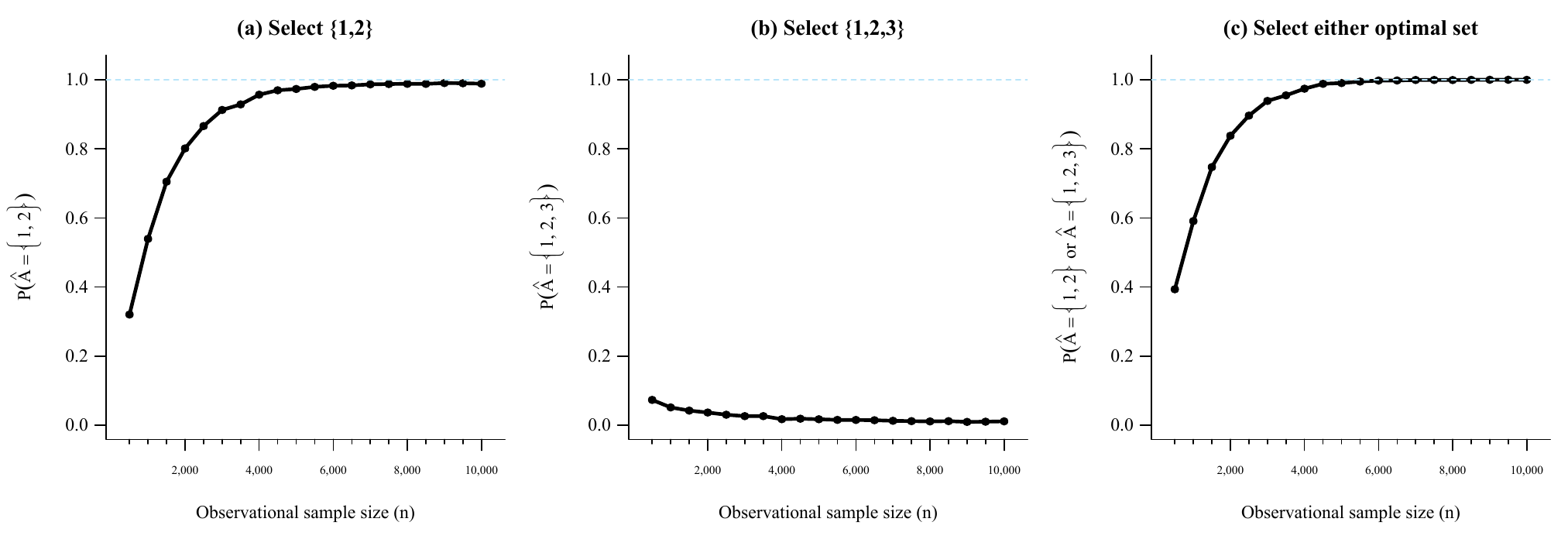}
    \caption{Selection probabilities of the two equally optimal secondary-outcome sets, $\{1,2\}$ and $\{1,2,3\}$, as the observational sample size increases.}
    \label{fig:e3-tie-selection}
\end{figure}

\begin{figure}[t]
    \centering
    \includegraphics[width=1.0\linewidth]{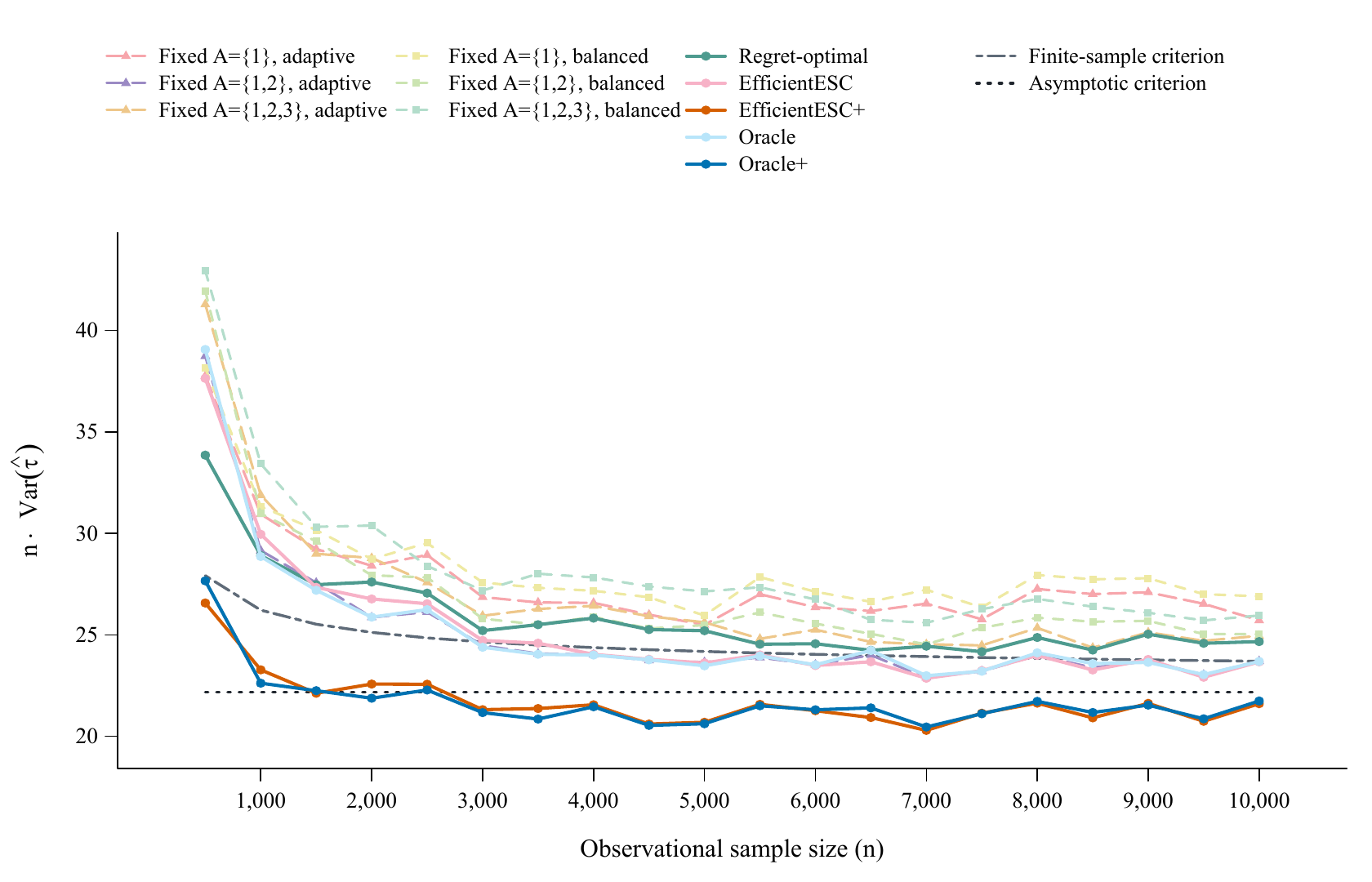}
    \caption{Normalized variances of the competing methods as the
    observational sample size increases when $\{1,2\}$ and $\{1,2,3\}$ attain the same minimum asymptotic variance.}
    \label{fig:e3-tie-variance}
\end{figure}

We construct a tie between the two candidate sets $\{1,2\}$ and $\{1,2,3\}$ by modifying the primary outcome to
\[
Y'(w)
=
Y(w)
+\gamma\{S_3(w)-S_2(w)\},
\qquad
\gamma\approx 1.110.
\]
This modification preserves the individual treatment effects and the true ATE while making $\{1,2\}$ and $\{1,2,3\}$ equally optimal. Thus, the oracle secondary-outcome set is non-unique, with $A^*\in\{\{1,2\},\{1,2,3\}\}$. All candidate sets satisfy the identification assumptions. 

Figure~\ref{fig:e3-tie-selection} shows that the probability of selecting either of the two optimal secondary-outcome sets approaches one as $n$ increases, although finite-budget selection favors $\{1,2\}$. Correspondingly, Figure~\ref{fig:e3-tie-variance} shows that both learned estimators approach their respective oracle variance benchmarks. These results demonstrate that the proposed methods can retain their performance even when Assumption~\ref{ass:design_learning} (iv) is violated.

\subsubsection{Three cost and budget settings}
\label{app:e4-cost-budget}

The cost specifications considered in the literature can be broadly divided into two types. The first assumes known unit costs that are fixed across individuals for each treatment or measurement option. Examples include optimal treatment allocation in sequential multiple assignment randomized trials \citep{morciano2021optimal} and cost-aware predictor selection \citep{brawand2026active}. The second allows unit-level measurement costs to vary across individuals or strata, potentially reflecting observed characteristics \citep{reddy2023constructing}.
Our framework accommodates the latter through the known conditional cost function $c_w(A,\mathbf{x})$, while allowing the marginal expected cost to be estimated from auxiliary or pilot data. 

To examine how cost estimation affects experimental design and subsequent treatment-effect estimation, we introduce a more heterogeneous cost specification than that in Section~\ref{sec:simulation}. While the per-unit cost in Section~\ref{sec:simulation} depends on the selected secondary-outcome set $A$ but is invariant to treatment and covariates, we now allow measurement costs to depend on $A$, treatment $w$, and covariates $x$ through
\[
 c_w(A,x)=(0.85+0.15|A|)\{1+0.15(2x-1)+0.10(2w-1)(2x-1)\}.
\]
We compare three cost and budget settings: (i) known costs with an expected-budget constraint in both stages, (ii) known costs with a strict-budget constraint in both stages, and (iii) a pilot with known costs and a strict-budget constraint followed by a main experiment with estimated costs and an expected-budget constraint. Algorithm~\ref{alg:e4-cost-budget} summarizes these settings.

\begin{algorithm}[t]
\caption{Recruitment under three cost and budget settings}
\label{alg:e4-cost-budget}
\small
\begin{algorithmic}[1]
\Require Observational data $\mathcal D_O$, candidate sets $\mathcal A$,
known costs $c_w(A,x)$, budget $b$, pilot proportion $\lambda_{P,b}$,
and configuration $q\in\{1,2,3\}$.
True average costs are supplied only for $q=1$.

\State Set $b_P=\lambda_{P,b}b$ and $b_M=(1-\lambda_{P,b})b$.
\State Set $A_P=\bigcup_{A\in\mathcal A}A$ and $\varrho_P$=
$\varrho_{\mathrm{pilot}}(x)=1/2$.
\State Define $c_{\max}(A)=\max_{w}\sup_{x}c_w(A,x)$.

\For{$s=P,M$}
    \If{$s=M$}
        \State Learn $(A_M,\varrho_M)=(\widehat A,\widehat\varrho_{\widehat A})$
        from $(\mathcal D_O,\mathcal D_P)$
        using \eqref{eq:learned-design}.
    \EndIf

    \If{$q=1$ or $(s=M \text{ and } q=3)$}
        \If{$q=1$}
            \State Set
            $\widetilde c_s=\overline c_{A_s}(\varrho_s)$.
        \Else
            \State Set
            $\displaystyle
            \widetilde c_M=
            \frac{1}{n_P}\sum_{j\in\mathcal I_P}
            \left[
            c_1(\widehat A,X_j)\widehat\varrho_{\widehat A}(X_j)
            +c_0(\widehat A,X_j)\{1-\widehat\varrho_{\widehat A}(X_j)\}
            \right]$.
        \EndIf
        \State Set $n_s=\lfloor b_s/\widetilde c_s\rfloor$.
        \State Recruit $n_s$ units, assign treatment under
        $\varrho_s$, and measure $\bS_{A_s}$ to obtain
        $\mathcal D_s$.
    \Else
        \State Initialize $\mathcal D_s=\varnothing$
        and remaining budget $R_s=b_s$.
        \While{$R_s\ge c_{\max}(A_s)$}
            \State Recruit a unit with covariates $X_j$
            and draw $W_j\sim\operatorname{Bernoulli}
            \{\varrho_s(X_j)\}$.
            \State Measure $\bS_{j,A_s}$ and append
            $(W_j,X_j,\bS_{j,A_s})$ to $\mathcal D_s$.
            \State Update
            $R_s\gets R_s-c_{W_j}(A_s,X_j)$.
        \EndWhile
        \State Set $n_s=|\mathcal D_s|$.
    \EndIf
\EndFor

\State Compute $\widehat\tau$ and its confidence interval
from $(\mathcal D_O,\mathcal D_M)$ using
\eqref{eq:final-estimator} and
\eqref{eq:final-confidence-interval}.
\State Record total expenditure
$\sum_{s\in\{P,M\}}\sum_{j\in\mathcal I_s}
c_{W_j}(A_s,X_j)$.
\State \Return Learned design, sample sizes,
$\widehat\tau$, confidence interval, and $T = \sum_{s \in \{P,M\}} \sum_{j \in \mathcal{I}_s}
c_{W_j}(A_s, X_j).$
\end{algorithmic}
\end{algorithm}

\begin{figure}[t]
    \centering
    \includegraphics[width=1.0\linewidth]{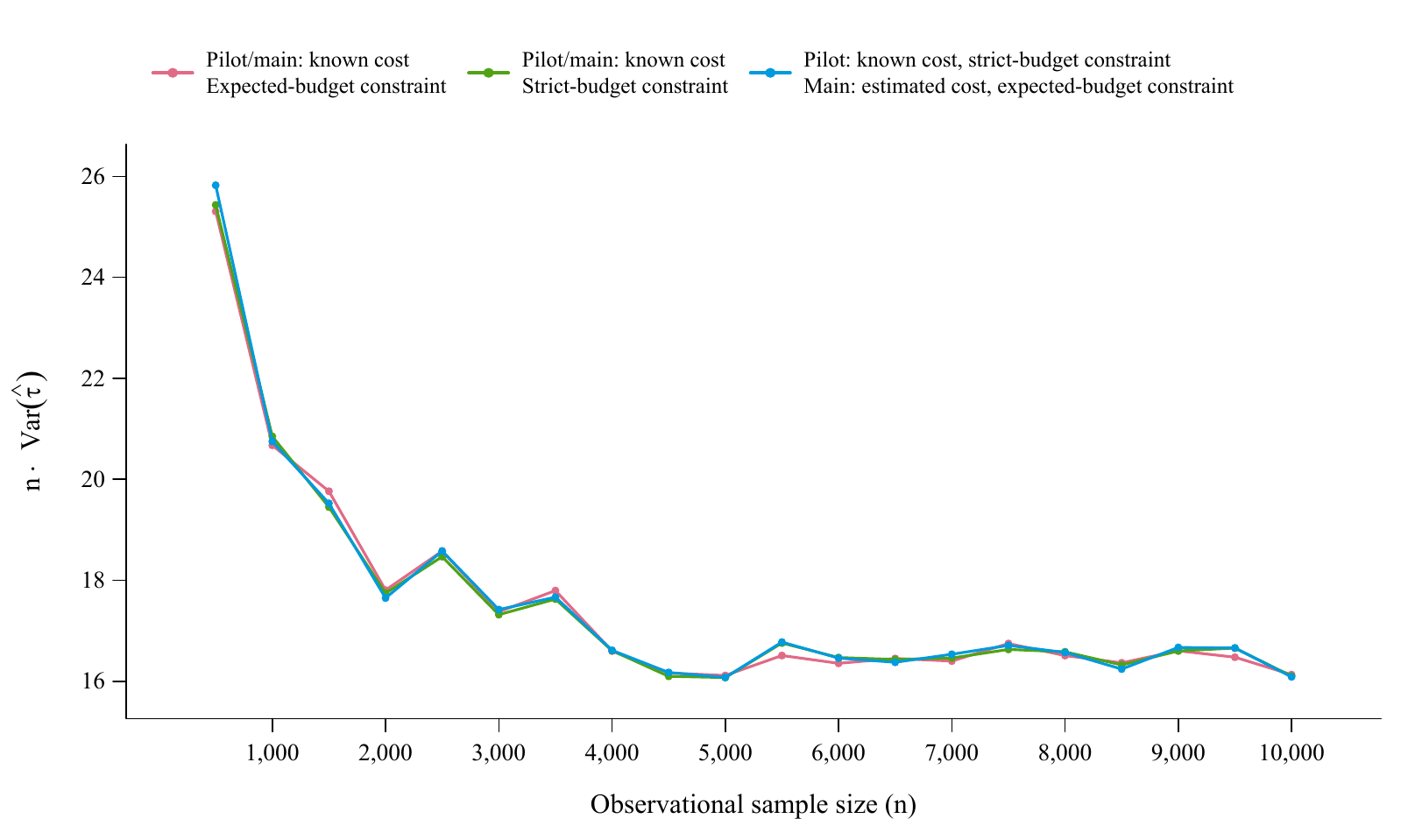}
    \caption{Normalized variance under the three cost and budget settings as $n$ increases.}
    \label{fig:e4-cost3-variance}
\end{figure}

Figure~\ref{fig:e4-cost3-variance} shows that the three specifications yield nearly overlapping normalized-variance curves. First, estimating the marginal expected cost using pilot data produces results close to those obtained when the marginal cost is known, indicating that cost estimation introduces little additional loss in estimation efficiency. Second, the strict-budget and expected-budget specifications also achieve comparable performance. This suggests that the potential budget overruns under the expected-budget constraint have negligible effects on estimation efficiency and statistical inference in our simulation.

\subsubsection{Scenario with four secondary outcomes}
\label{app:e5-four-outcomes}

We add a fourth secondary outcome, $S_4(w)=R+0.5w$ with $R\sim\mathcal N(0,1)$ and
$R\indep(X,U,V,Z,\varepsilon_0,\varepsilon_1)$. We modify the primary outcome as
\(
Y''(w)=Y(w)+d_w(X)S_4(w),\) where
\(d_1(x)=0.8-0.6x\) and \(d_0(x)=0.2+0.6x.\)
The pilot measures $A_P=\{1,2,3,4\}$, and the eight candidate sets are $\mathcal A_4=\{\{1\}\cup B:B\subseteq\{2,3,4\}\}$, each of which satisfies latent unconfoundedness.
We assign $S_4$ an additional measurement cost of $0.15$, giving
\[
c_1(A,x)=c_0(A,x)=c(A)
=0.85+0.15\sum_{k=1}^{4}\mathbf 1\{k\in A\}.
\]
Thus, $c_P=c(A_P)=1.45$ and $N_b=b/1.45$.
We retain $n/b=0.8$ and use
\(
\lambda_{P,b}=3N_b^{-1/3},
\,
n_P=\lfloor\lambda_{P,b}N_b\rfloor
=\lfloor3N_b^{2/3}\rfloor.
\)
We compare fixed-set designs, both learned procedures, regret-optimal, and the oracle benchmarks.

\begin{figure}[t]
    \centering
    \includegraphics[width=1.0\textwidth]{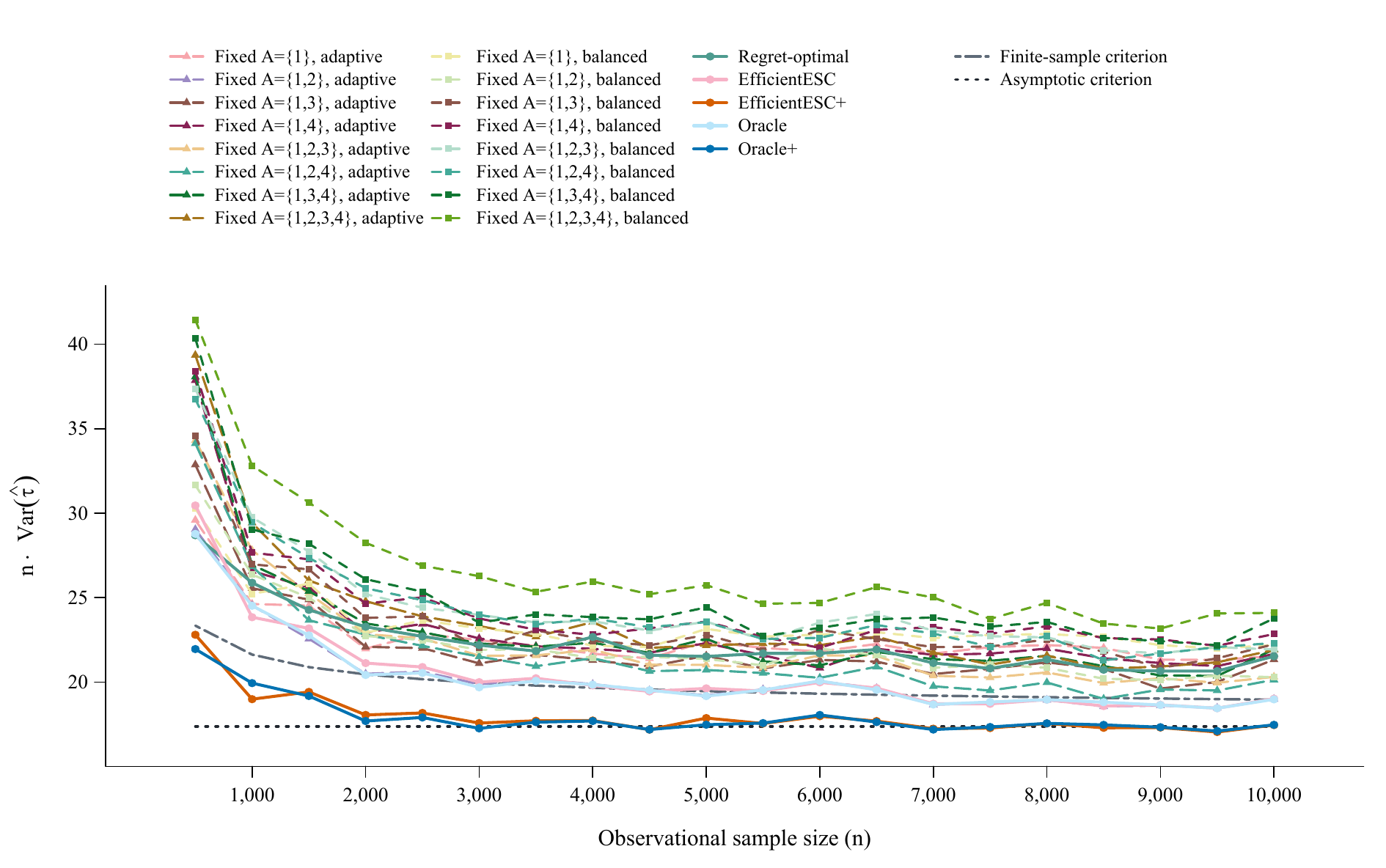}
    \caption{Normalized variances of the competing methods as the observational sample size increases with four secondary outcomes $S_1,S_2,S_3,S_4$.}
    \label{fig:e5-normalized-variance}
\end{figure}

\begin{figure}[t]
    \centering
    \includegraphics[width=0.75\textwidth]{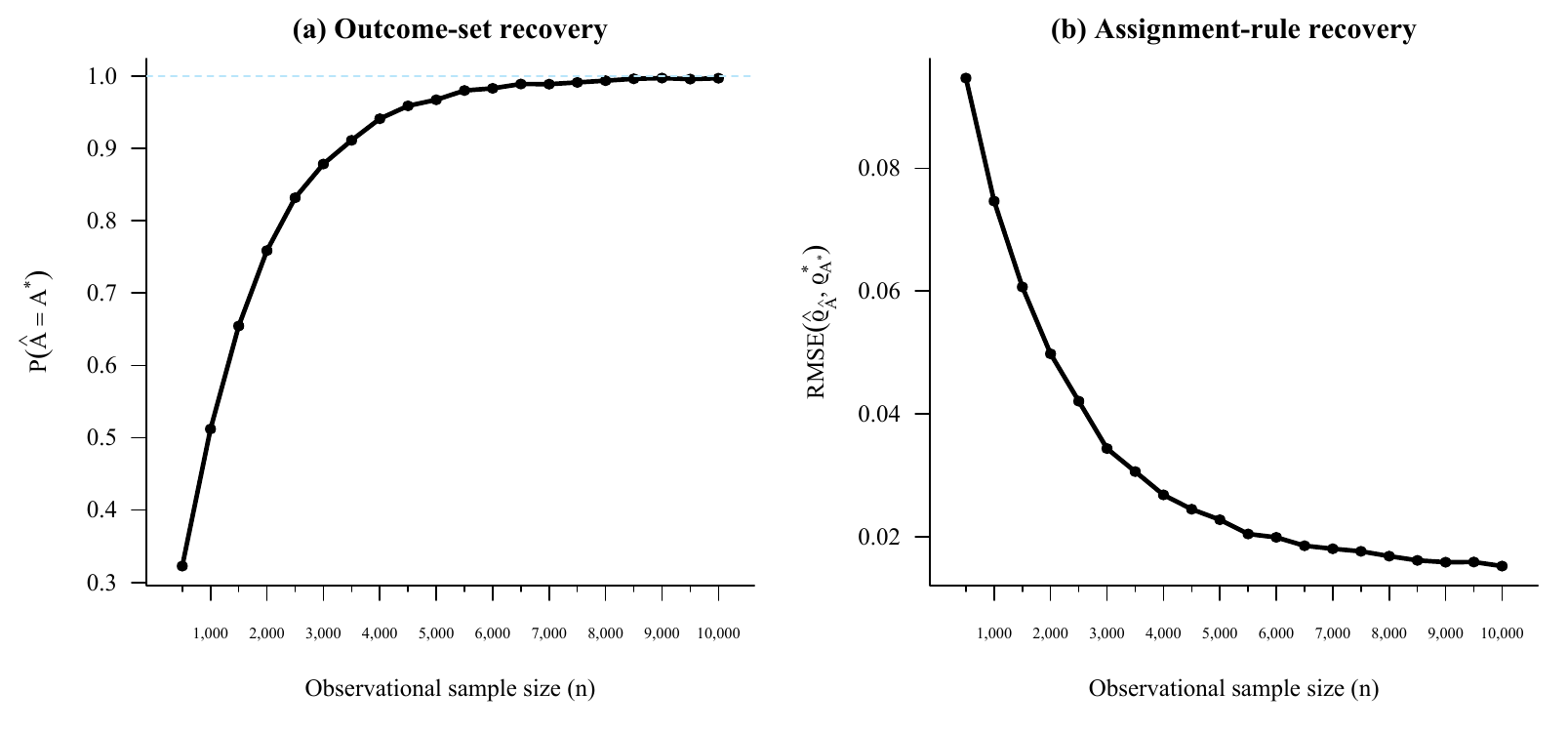}
    \caption{Recovery of the optimal outcome set and assignment rule with four secondary outcomes $S_1,S_2,S_3,S_4$.}
    \label{fig:e5-design-recovery}
\end{figure}

Figure~\ref{fig:e5-normalized-variance} shows that the optimal secondary-outcome set remains $A^*=\{1,2\}$ and that the normalized variances of the learned estimators approach their oracle benchmarks as $n$ increases. This indicates that the additional prognostic information in $S_4$ does not offset its measurement cost and that the proposed methods retain their efficiency in the presence of an additional candidate outcome. Figure~\ref{fig:e5-design-recovery} further shows that the probability of selecting $A^*$ approaches one and the RMSE of the learned treatment-assignment rule decreases with $n$, confirming consistent design recovery with four secondary outcomes.

\subsubsection{Scenario with a continuous covariate}
\label{app:e6-continuous-x}

We replace the binary covariate with $X\sim\mathrm{Unif}[0,1]$ and allow the outcome coefficients of the two informative secondary outcomes to vary with $X$:
\(Y(w)=0.9w+0.5X+a_{w,X}S_1(w)+b_{w,X}S_2(w)+\varepsilon_w,\) where \(a_{1,x}=2-1.5x,a_{0,x}=0.5+1.5x,b_{1,x}=1.9-x,\) and \(b_{0,x}=0.9+x.\) For each $A\in\mathcal A$, we consider the assignment-rule class
\[
\cR_A
:=
\left\{
\varrho_A:\varrho_A(x)=(1-x)p_{A,0}+xp_{A,1}\;
(p_{A,0},p_{A,1})\in[0.1,0.9]^2
\right\}.
\]
Here $p_{A,0}$ and $p_{A,1}$ are the treatment-assignment probabilities at $x=0$ and $x=1$, respectively. We use logistic regression for binary-response nuisance estimates and natural cubic splines with four basis functions for continuous-response nuisance estimates. Regret-optimal is omitted because its available implementation requires binary covariates.

\begin{figure}[t]
    \centering
    \includegraphics[width=1.0\textwidth]{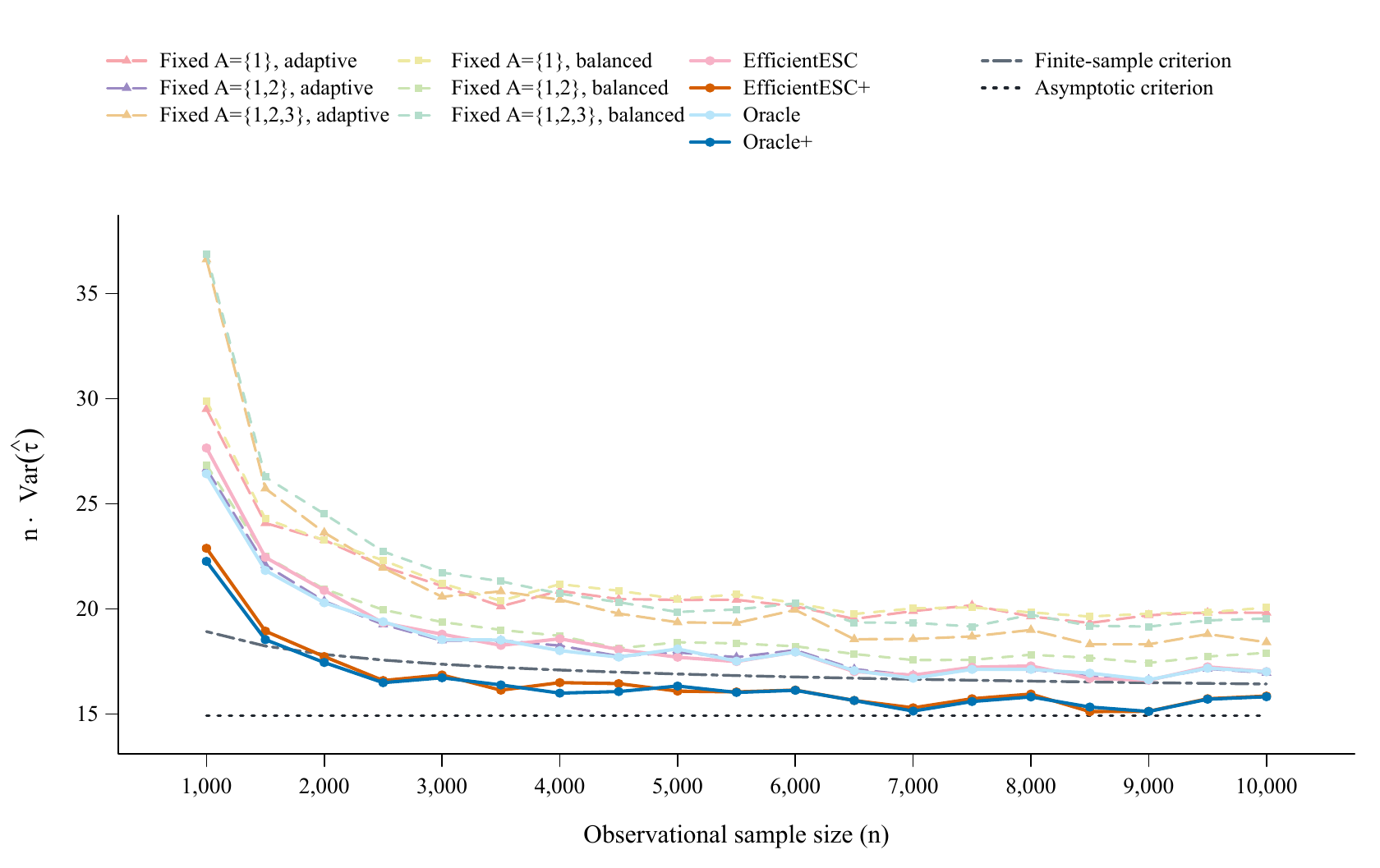}
    \caption{Normalized variances of the competing methods as the observational sample size increases with a continuous covariate $X\sim\mathrm{Unif}[0,1]$.}
    \label{fig:e6-normalized-variance}
\end{figure}

\begin{figure}[t]
    \centering
    \includegraphics[width=0.75\textwidth]{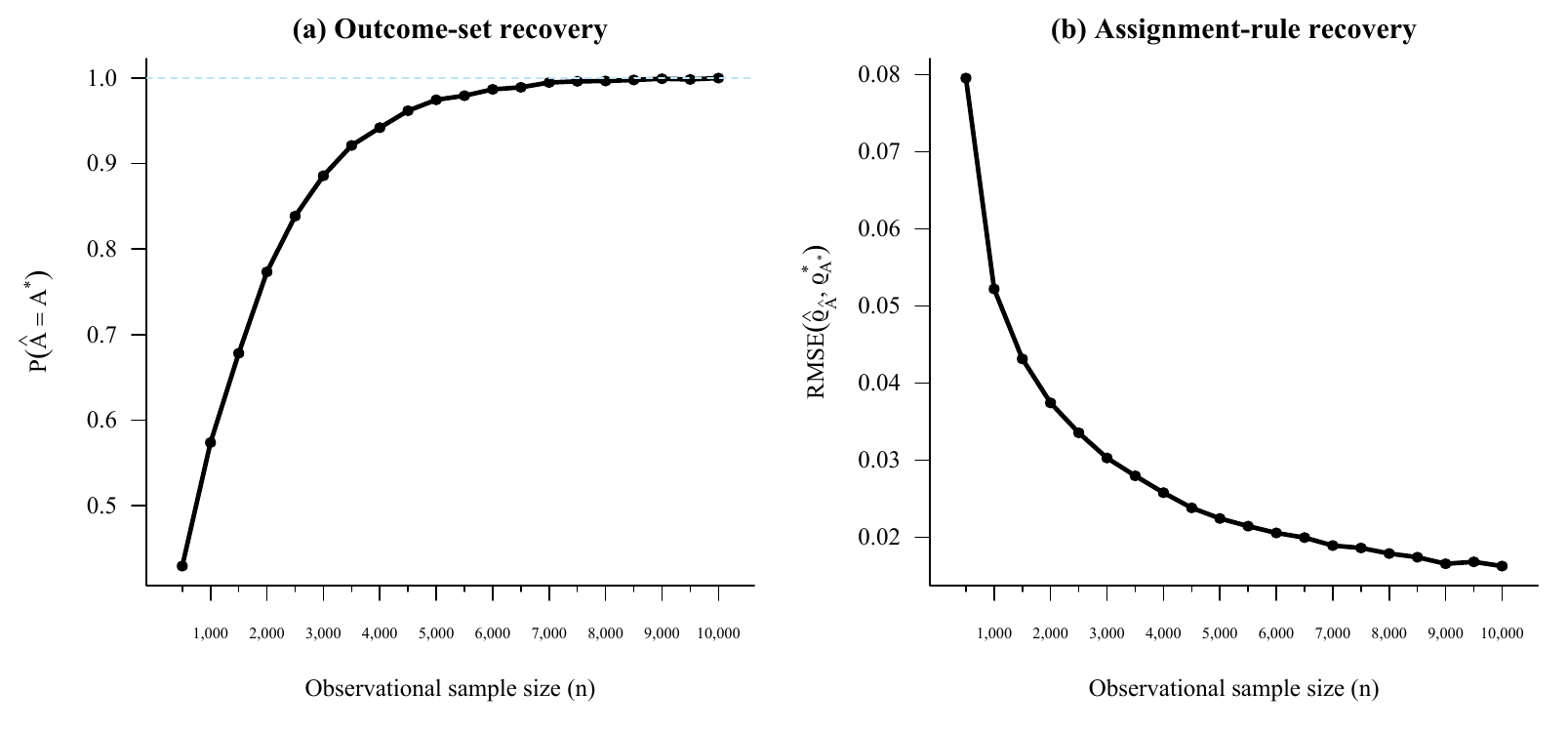}
    \caption{Recovery of the optimal outcome set and assignment rule with a continuous covariate $X\sim\mathrm{Unif}[0,1]$.}
    \label{fig:e6-design-recovery}
\end{figure}

Figure~\ref{fig:e6-design-recovery} shows that the probability of selecting $A^*$ approaches one and the RMSE of the learned treatment-assignment rule decreases as $n$ increases. Figure~\ref{fig:e6-normalized-variance} further shows that the normalized variances of the learned estimators approach their oracle benchmarks, while empirical coverage remains close to the nominal level. These results demonstrate that \textsc{EfficientESC} retains its design-learning and inference performance when the covariate is continuous.

\section{Discussion}
\label{sec:discussion}

This paper develops a novel framework that learns the optimal design for using experimentation to correct selection bias in observational studies. Several limitations suggest directions for future work.

\textit{First}, our theoretical guarantees require each candidate secondary-outcome set to satisfy the latent unconfoundedness in Assumption~\ref{ass:esc_identification} (iii). The simulations in Appendix~\ref{app:e1-validity} indicate that our method is robust to the inclusion of invalid candidate sets, particularly when the experimental budget is large. However, with a small budget, the probability of selecting a valid set remains low, resulting in biased treatment effect estimates. Future research could develop novel sensitivity analysis and partial identification methods as in \cite{xu2026sensitivity,fan2026sensitivity} for the ESC framework under the violation of the identification assumptions, and incorporate the corresponding results into the optimal design selection. Alternatively, our framework could be extended to settings where identification relies on instrumental variables \citep{newey2003instrumental,schennach2007instrumental,darolles2011nonparametric} or additional proxies \citep{hung2026proximal}.

\textit{Second}, our numerical evaluation relies on synthetic data. Existing datasets reveal each participant's secondary outcomes only under the assigned treatment, preventing direct observation of their potential outcomes under alternative treatment assignments. This is why simulation has become a standard practice in the literature for evaluating experimental design methods. For real-world evaluation, one direction is to generate synthetic potential outcomes from models based on real-world application settings \citep[see,][]{epanomeritakis2025learning}, or to use real data to calibrate model parameters and then generate synthetic potential outcomes \citep{athey2024using,wei2025adaptive}. Another direction is to collaborate with firms or social organizations to conduct real field experiments as in \cite{schwartz2017customer,kasy2021adaptive,caria2024adaptive}.

\textit{Third}, although the simulations in Section~\ref{sec:simulation} show that \textsc{EfficientESC+} is substantially more efficient than \textsc{EfficientESC}, our current theory does not establish this improvement, as Theorem~\ref{thm:end_to_end} and Corollary~\ref{cor:pilot-reuse} imply the same asymptotic variance for the two estimators because the pilot budget proportion vanishes as the sample size increases. Notice that the first-order asymptotic equivalence of ATE estimators with and without pilot sample reuse is a standard result in the adaptive experiment literature \citep{hahn2011adaptive,cai2024neyman,xiong2023optimal}. To establish theoretical guarantees for the advantages of \textsc{EfficientESC+}, one direction is to investigate higher-order asymptotic properties along the lines of \citet{li2013two}. Another is to establish finite-sample theoretical guarantees for design selection \citep[see,][]{freidling2026selective}.

The above topics are beyond the scope of the current paper and will be pursued elsewhere.

\end{document}